\documentclass[12pt,letterpaper]{article}
\usepackage[utf8]{inputenc}

\usepackage{graphicx,array}
\usepackage{textcomp}
\usepackage{url}
\usepackage{color}
\usepackage{latexsym}
\usepackage{amsthm}
\usepackage{amsmath}
\usepackage{amssymb}
\usepackage{amsfonts}
\usepackage[numbers,sort&compress]{natbib}
\usepackage{bm}
\usepackage{slashed}
\usepackage{mathrsfs}
\usepackage{enumerate}
\usepackage{tikz}
\usepackage{siunitx}
\usepackage{mdframed}
\usepackage{setspace}  
\usepackage{esvect}
\usepackage{caption}
\usepackage{graphicx}
\usepackage{placeins}
\usepackage{tcolorbox}%

\usepackage{hyperref} %Automatically links \label and \ref commands; Always load last
\hypersetup{
    colorlinks=true,       % false: boxed links; true: colored links
    linkcolor=red,          % color of internal links
    citecolor=blue,        % color of links to bibliography
    filecolor=magenta,      % color of file links
    urlcolor=blue           % color of external links
}
\usepackage[all]{hypcap} %Link navagates to top of figure instead of caption (below fig)
\usepackage{multirow}
\usepackage{multicol}
\usepackage{makecell}

\usepackage{natbib}
\usepackage[normalem]{ulem} %for \sout to strikethrough

\newcommand{\nc}{\newcommand}

\numberwithin{equation}{section}
\allowdisplaybreaks[1]

\nc{\beq}{\begin{equation}}
\nc{\eeq}{\end{equation}}
\nc{\beqa}{\begin{eqnarray}}  
\nc{\eeqa}{\end{eqnarray}}  
\nc{\bit}{\begin{itemize}}  
\nc{\eit}{\end{itemize}}  

\newcommand{\eg}{{\it e.g.}}

\title{\bf Clock--Phase Effective Field Theory for Rolling and Rotating Complex Scalars}
\author{\large Yang Bai$^{\,\star}$, Joshua Berger$^{\,\dagger}$\,, and Zibo Shen$^{\, \star}$}
\date{\small \it 
$^\star$Department of Physics, University of Wisconsin-Madison, Madison, WI 53706, USA\\
$^\dagger$Department of Physics, Colorado State University, Fort Collins, CO 80523, USA \\}

\begin{document}

\maketitle

\setlength{\parskip}{0.2ex}

\begin{abstract} 
Complex scalar fields play an important role in cosmological models of the early universe. A homogeneous complex scalar can roll in the radial direction and rotate in phase. We systematically construct a general clock--phase effective field theory (EFT) for fluctuations about such a background, using the radial amplitude as a local clock. In flat spacetime, the background breaks time translations and internal $U(1)$ symmetry independently while preserving spatial translations and rotations. Using the coset construction and inverse Higgs constraints, we derive the leading interactions of the clock and phase fields for any general $U(1)$-invariant potential. We match the Wilson coefficients to explicit microscopic models and identify the limits that reproduce the superfluid EFT and the EFT of single-field inflation. For a
canonical complex scalar, the matched theory has one gapless branch and one gapped branch at leading order in a local adiabatic expansion. For a background that spontaneously breaks classical conformal symmetry, the general EFT retains a dilaton field after imposing the inverse Higgs constraints. This dilaton field is redundant for microscopic models with a single complex scalar, but can describe a third independent fluctuation when an additional real scalar supplies a separate order parameter. Finally, we couple the EFT to gravity and recover hyperinflation as an example of multifield inflation. We show that varying an independent cubic coupling changes the shape of the curvature bispectrum at fixed tree-level power spectrum.
\end{abstract}

\thispagestyle{empty}  
\newpage   
\setcounter{page}{1}  

\begingroup 
\hypersetup{linkcolor=black,linktocpage}
\tableofcontents
\endgroup

\newpage

\section{Introduction}
\label{sec:intro}
Did the observable universe undergo a period of
inflation~\cite{Starobinsky:1980te,Guth:1980zm,Linde:1981mu,Albrecht:1982wi}? Is the present cosmic acceleration due to a cosmological constant or to a dynamical field~\cite{Ratra:1987rm,Peebles:2002gy}? What is the origin of dark matter~\cite{Bertone:2016nfn}, and how did the observed baryon asymmetry arise~\cite{Sakharov:1967dj,Weinberg:1979bt}?
Many models that address these questions rely on the classical
evolution of a complex scalar field. A homogeneous complex scalar can roll in the radial direction and rotate in phase. In Affleck--Dine baryogenesis, for example, a rotating scalar condensate carries baryon or lepton number~\cite{AffleckDine1985}. In Peccei--Quinn (PQ)
cosmology, rotation of the PQ field can set the axion dark matter
abundance through kinetic misalignment~\cite{Co:2019jts,Chung:2024ctx,Geller:2024upd}.

In this paper, we construct a clock--phase effective field theory
(EFT) that retains both fluctuations and their interactions for a
general $U(1)$-invariant potential. Consider a homogeneous complex
scalar background $\Phi_0(t)=q(t)e^{i\theta_0(t)}/\sqrt{2}$. On an
interval where $q>0$ and $\dot q\ne0$, the radial amplitude provides
a local clock. In flat spacetime, a time translation generated by
$P_0$ changes the radial amplitude, whereas an internal $U(1)$
rotation generated by $Q$ changes only the phase. The background
therefore breaks $P_0$ and $Q$ independently and preserves spatial
translations and rotations. For a superfluid background with constant
$q$ and $\theta_0(t)=\mu t$, the combination $P_0-\mu Q$ remains
unbroken.

Following the EFT of inflation~\cite{Cheung:2007st,Weinberg:2008hq},
we choose time slices of uniform radial amplitude. In this unitary
gauge, the metric encodes the clock fluctuation, while the phase
remains free to fluctuate on each slice. To construct the operators
invariant under spatial diffeomorphisms and constant phase shifts,
we use the Callan--Coleman--Wess--Zumino formalism and its extension
to spacetime symmetries~\cite{Coleman:1969sm,Callan:1969sn,Delacretaz:2014oxa,Brauner:2024juy}.
We obtain the covariant derivatives of the Goldstone fields from the
Maurer--Cartan form and impose inverse Higgs constraints (IHCs) to
eliminate the boost Goldstones. We then restore the clock fluctuation
through a St\"uckelberg transformation and write the clock and the
total phase as $\tau(x)=t+\chi(x)$ and $\theta(x)=\theta_0(\tau(x))+\pi(x)$. Here $\chi$ shifts the field along its background trajectory, while
$\pi$ changes the phase at fixed radial amplitude.

The nonlinearly realized symmetries relate interactions at different
orders in $\chi$ and $\pi$. Below the EFT cutoff, microscopic theories
with the same light fields and symmetry-breaking pattern share a
common operator basis, with their dynamics encoded in the Wilson
coefficients. We recover the EFT of a relativistic superfluid when
the action is independent of the clock and the phase gradient is
timelike~\cite{Delacretaz:2014oxa,Brauner:2024juy}. When the action is independent of the phase, coupling the
remaining clock field to gravity gives the EFT of single-field inflation~\cite{Cheung:2007st,Weinberg:2008hq}.

We identify the independent Goldstone fields by examining how the
broken generators act on the full set of order
parameters~\cite{Low:2001bw,Brauner:2014aha}. Whether the corresponding
modes are gapless is a dynamical question. We illustrate this
distinction by matching the EFT at tree level to a canonical complex
scalar. At leading order in a local adiabatic expansion, the matched
theory admits a stable regime with one gapless branch and one
gapped branch.

We next consider a classically conformal complex scalar with a
quartic potential in four-dimensional flat spacetime. A generic
rolling background also breaks dilatations and the four special
conformal transformations. The IHCs leave three scalar coordinates
corresponding to the clock, the phase, and the dilaton. For a single
complex scalar, the dilaton coordinate is redundant since a local
clock shift and a phase rotation can reproduce its effect on the
background. It can describe a third independent fluctuation when an
additional real scalar supplies a separate order parameter. To match
the canonical Lagrangian density, we also construct a term whose
variation under special conformal transformations reproduces the
total derivative from the radial kinetic term.

Finally, we couple the clock--phase EFT to gravity and apply it to
multifield inflation. We recover hyperinflation~\cite{Brown:2017osf}
for a particular choice of Wilson coefficients. At leading order in
the large-radius regime, the coefficient $J$ of the clock--phase
mixing term scales as $a^{-3}$ and the coefficient $B$ of the phase
kinetic term as $a^{-6}$, where $a$ is the scale factor. Both vary
on a Hubble time even when the Hubble rate varies slowly. For
example, expanding $B(t+\chi)$ in the phase kinetic term gives the
cubic interaction $\frac12\dot B\,\chi\,\partial_\mu\pi\partial^\mu\pi$.
Interactions containing an undifferentiated $\chi$ are suppressed
in the slow-variation regime of the multifield-inflation EFT studied in
Ref.~\cite{Senatore:2010wk}. In hyperinflation, they contribute to
the curvature bispectrum at leading order.

We compute the curvature power spectrum from the coupled quadratic
action. We then vary an independent Wilson coefficient that vanishes
in hyperinflation and first enters the action at cubic order. This
allows us to change the shape of the curvature bispectrum while
keeping the background and the tree-level power spectrum fixed.
For example, tuning this coefficient to cancel the equilateral
bispectrum generally leaves a nonzero bispectrum in the squeezed configuration.

The paper is organized as follows.
Sec.~\ref{sec:coset-method} introduces the coset construction in
unitary gauge, the inverse Higgs constraints, and the
St\"uckelberg restoration.
Sec.~\ref{sec:model:clock-phase} develops the EFT of a complex
scalar with a general time-dependent background, and
Sec.~\ref{sec:reductions} examines two familiar theories to which
this EFT reduces.
Sec.~\ref{sec:conformal} explores the conformal extension, with
particular attention to the number of physical dynamical GBs and
the number of locally gapless modes in the adiabatic limit.
Finally, Sec.~\ref{sec:inflation} presents the inflationary
application of the EFT developed in
Sec.~\ref{sec:model:clock-phase} and examines how its predictions
for non-Gaussianity differ from those of hyperinflation and the
existing EFT of multifield inflation. We conclude our paper in Sec.~\ref{conclusions}. Throughout this paper, we use the metric convention of $\eta_{\mu\nu}=\operatorname{diag}(+,-,-,-)$.

\section{Coset construction and the unitary-gauge formulation}
\label{sec:coset-method}
\subsection{Coset construction and inverse Higgs constraints}
\label{sec:coset-intro}

This section develops the symmetry-based framework used in the subsequent
examples. We first review the coset construction and explain how inverse
Higgs constraints (IHCs) can reduce its field content. We then distinguish
algebraically allowed constraints from physically justified reductions.
Finally, we formulate the construction in unitary coordinates and restore
the translation Goldstones by the St\"uckelberg procedure. The aim is to
identify the independent fields and their covariant building blocks before
specifying an action or matching its Wilson coefficients. 

In this section and in the following parts of the paper, we will use the following conventions. Greek indices label spacetime coordinates, $a,b=0,1,2,3$ label local
orthonormal components, and $i,j=1,2,3$ label spatial frame components. Coordinate indices $\mu,\nu$ are raised and lowered with the spacetime
metric $g_{\mu\nu}$ and its inverse $g^{\mu\nu}$. Four-dimensional orthonormal-frame indices $a,b$ are raised and
lowered with $\eta_{ab}$ and $\eta^{ab}$.
Three-dimensional spatial frame indices $i,j$ are raised and lowered with $\delta_{ij}$, so that $\beta^i = \beta_i$ and repeated spatial indices are summed with $\delta_{ij}$. 

Let $\mathcal G$ (including spacetime and internal symmetries) be the symmetry group and let the background preserve a
subgroup $\mathcal H$. We separate the unbroken generators into two categories: the unbroken translation symmetry generators $\bar{P}_a$ and the remaining unbroken symmetry generators $T_I$, which generate a subgroup $H_0 \subset \mathcal{H}$. Denote all broken generators by $Z_M$.
In the standard setting in which the unbroken translations span the
coordinates on which the effective fields depend, a local representative
is~\cite{Delacretaz:2014oxa}
\beqa
\Omega(x)&=&e^{i x^a\bar P_a} \widetilde{\Omega} =  e^{i x^a\bar P_a}e^{i\zeta^M(x)Z_M} \,,
\label{eq:non-linear-para}
\eeqa
with $\zeta^M(x)$ the candidate Goldstone bosons. Under the total symmetry group, this non-linear parametrized field transforms as
\beqa
g\,\Omega(x,\zeta(x))=\Omega(x',\zeta'(x'))\,h(g,\zeta,x),
 \qquad g \in \mathcal{G},\;\; h\in H_0 .
 \label{eq:standard-coset}
\eeqa
This relation defines the nonlinear transformation of the coset
coordinates $\zeta^M$. The translation factor in Eq.~\eqref{eq:non-linear-para} is included because a
spacetime transformation acts on both the coordinates and the fields.
The generators $\bar P_a$ must be actual unbroken generators; they may be
diagonal combinations of spacetime and internal generators only when the
background preserves those combinations. 

Define the Maurer--Cartan (MC) one-form by 
\begin{align}
 \mathcal W&=-i\,\Omega^{-1} D \, \Omega \,=\,-i\,dx^\mu\, \Omega^{-1}(\partial_\mu + i \tilde{e}_\mu{}^a P_a + \frac{i}{2} \omega_\mu^{ab} J_{ab}) \, \Omega \, 
 \nonumber\\
 &\equiv\, E^a\bar P_a+\vartheta^M Z_M+\mathcal A^I T_I \,,
 \label{eq:ordinary-mc}
\end{align}
 where $P_a$ are the translation operators, $J_{ab}$ are the Lorentz transformation operators, $\tilde{e}_\mu{}^a$ is the gauge field for translations, $\omega_\mu^{ab}$ is the gauge field for Lorentz transformations~\cite{Delacretaz:2014oxa}, $E^a \equiv dx^\mu E_\mu{}^a$ is the coset vielbein, $\vartheta^M$ is the Goldstone covariants,
and $\mathcal A\equiv\mathcal A^I T_I$ is the compensating $H_0$
connection. In matrix
notation the full form transforms as
\begin{equation}
 \mathcal W'=h\,\mathcal W \,h^{-1}-ih\,dh^{-1}.
 \label{eq:mc-transform}
\end{equation}
When $E_\mu{}^a$ is square and invertible, write its inverse as
$E_a{}^\mu$ and define 
\begin{equation}
 d_a{}^M\equiv E_a{}^\mu\vartheta_\mu{}^M,
 \qquad
 \mathcal D_a\Psi\equiv
 E_a{}^\mu\bigl(\partial_\mu+i\mathcal A_\mu{}^I T_I\bigr)\Psi .
 \label{eq:coset-derivatives}
\end{equation}
Here $\Psi$ denotes a field or covariant tensor in an $H_0$ representation,
and the generators act on all its relevant indices. 
These tensors and their repeated covariant derivatives, integrated with
$d^4x\det E$ for a four-dimensional EFT, generate the strictly invariant
local action.

Assigning a coset coordinate to each broken generator can introduce more
fields than are needed to describe the low-energy excitations. About flat space with $ \tilde{e}_\mu{}^a = 0, \, \omega^{ab}_\mu = 0$,
the
algebraic origin of a conventional IHC is a commutator of the form
\begin{equation}
 [\bar P_a,Z_r]\supset i f_{ar}{}^s Z_s,
 \qquad
 d_a{}^s=\partial_a\zeta^s-f_{ar}{}^s\xi^r+\cdots ,
 \label{eq:ihc-algebra}
\end{equation}
where $\xi^r$ denotes the coset coordinates along the candidate eliminated
directions $Z_r$, while $\xi^s$ are the true GBs. The displayed linear term follows by expanding
Eq.~\eqref{eq:ordinary-mc} about the trivial configuration. It allows an
appropriate $H_0$-covariant projection of $d_a{}^s$ to be set to zero and
solved for $\xi^r$ in terms of derivatives of the remaining fields. The
nonzero commutator is a useful diagnostic, but the selected projection must
have sufficient rank. More precisely, for a set of covariant constraints
$C_m=0$, local algebraic elimination requires
\begin{equation}
 C_m(\zeta_{\rm re},\partial\zeta_{\rm re},\xi^r)=0,
 \qquad
 \det\!\left(\frac{\partial C_m}{\partial\xi^r}\right)\ne0,
 \label{eq:ihc-rank}
\end{equation}
where $\zeta_{\rm re}$ denotes the remaining coordinates after IHC, with as many
independent constraints as eliminated fields and no
derivatives of $\xi^r$ in $C_m$. The implicit-function theorem then gives
a local solution on a chosen branch. This establishes a symmetry-compatible
reduction, but deciding whether it describes the intended physics or not requires
additional information.

\subsection{Limitations of inverse Higgs constraints and the order-parameter criterion}
\label{sec:ihc-limits}

An algebraically admissible IHC is not, by itself, a degree-of-freedom
counting theorem. It does not determine whether an eliminated variable is
redundant, auxiliary, or a propagating excitation with a nonzero gap.
This distinction is central to the interpretations developed in
Refs.~\cite{McArthur:2010zm,Brauner:2014aha,Endlich:2013vfa}.
If $\xi^r$ only parametrizes a local redundancy of the order-parameter
description, an IHC can select a representative without removing a
physical mode. If $\xi^r$ instead describes an independent massive mode,
its removal is a dynamical approximation valid below that gap. In the
latter case its equation of motion generally contains additional
covariants and higher derivatives, and need not coincide with the simplest
condition $C_m=0$. Integrating the mode out generates Wilson coefficients
that must be matched; directly imposing an IHC does not calculate them.
For an auxiliary variable, equivalence of its algebraic equation of
motion to the proposed IHC must likewise be checked.
On a time-dependent background, this reduction also requires that the
background variation does not invalidate the expansion in inverse powers
of the gap.

The distinction can be made transparent by replacing $\xi^r$ with the
covariant variables $C_m$ whenever Eq.~\eqref{eq:ihc-rank} is nonsingular.
These variables transform homogeneously under $H_0$, as matter fields do,
and may admit invariant mass terms~\cite{Brauner:2014aha}. This
observation shows that symmetry need not protect an additional gapless
mode in those directions. It does not establish that their actual masses
are large enough to neglect. Conversely, the absence of a convenient
conventional IHC does not establish that every coset coordinate gives an
independent gapless excitation. 

A complementary classical check is to examine whether the broken generators
produce independent fluctuations of the order parameters~\cite{Low:2001bw}.
Let $\bar\varphi$ denote the complete set of background order parameters.
Their linear variation under local symmetry parameters $\epsilon^M(x)$ is
\begin{equation}
    \delta\bar\varphi(x)
    =
    \sum_M R_M[\bar\varphi]\,\epsilon^M(x).
    \label{eq:order_parameter_response}
\end{equation}
Here $R_M[\bar\varphi]$ describes the action of the $M$th broken generator
on the background, including any coordinate dependence and derivatives
acting on the local parameter.
If the local parameters can be varied without changing
$\delta\bar\varphi$, different parameter choices describe the same
fluctuation of the order parameters.
The corresponding Goldstone description is therefore redundant at
linear order.

This check must include all independent components of $\bar\varphi$.
A combination of transformations that leaves one component unchanged
may still change another, in which case it is not a redundant direction.
The criterion therefore depends not only on the symmetry algebra,
but also on how the broken generators act on the background
order parameters.

More precisely, the order-parameter criterion identifies local
parameter choices that produce the same fluctuation, following
Refs.~\cite{Low:2001bw,Endlich:2013vfa}. In the notation of
Eq.~\eqref{eq:order_parameter_response}, a redundant variation of
the Goldstone coordinates satisfies
\begin{equation}
 \sum_M R_M[\bar\varphi]\,\Delta\epsilon^M(x)=0
 \qquad\text{for every component of }\bar\varphi.
 \label{eq:order-parameter-kernel}
\end{equation}
Here $\Delta\epsilon^M(x)$ is the difference between two local
parameter choices. A field redundancy requires solutions containing
arbitrary local functions. It does not require a spacetime-independent
linear combination of generators to annihilate the background. In this sense, this local linear variation test can cover some cases that the IHC fails at.

The above linear test must be distinguished from an exact reduction of the
nonlinear theory. Removing a coordinate as redundant requires
a redundancy of the nonlinear order-parameter parametrization, which means 
changing that coordinate, together with compensating changes of the
others, must leave all physical fields unchanged
\cite{Brauner:2014aha}. A null direction found only at linear order
does not by itself establish this property.

\subsection{Coset construction and the role of inverse Higgs constraints in unitary gauge}
\label{sec:unitary-coset}

We now implement these constructions in a formulation adapted to
independently broken translations. Let
$\mathcal G=ISO(1,3)\times G_{\rm int}$, with an arbitrary breaking
$\mathcal{G}$ to $\mathcal{H}$ for a certain background field. We introduce a
nondynamical vierbein $e_\mu{}^a$, the
associated spacetime metric and volume factor by,
\begin{equation}
 g_{\mu\nu}=\eta_{ab}e_\mu{}^a e_\nu{}^b,
 \qquad \eta_{ab}=\operatorname{diag}(+,-,-,-),
 \qquad e\equiv\det e_\mu{}^a=\sqrt{-g}>0.
 \label{eq:external-geometry}
\end{equation}

The external geometry serves as a non-dynamical background that ensures general covariance without introducing additional physical degrees of freedom to the gravitational sector. The use of unitary gauge followed by St\"uckelberg
restoration is motivated by the local formulation of spacetime symmetry
breaking in Ref.~\cite{Hidaka:2014iba}; the gauged MC construction follows
Ref.~\cite{Delacretaz:2014oxa}.

Assume that the broken translation directions, whose Goldstone fields are $\chi^\alpha$, admit independent
internal-singlet scalar coordinate fields $\Phi^\alpha$. After completing
them with spectator coordinate labels, define the local coordinate map
\begin{equation}
 y^\alpha=\Phi^\alpha(x),
 \qquad \Phi^\alpha(x)=x^\alpha+\chi^\alpha(x),
 \qquad \det(\partial_\mu\Phi^\alpha)>0,
 \label{eq:unitary-map}
\end{equation}
where $x^\alpha$ are the original coordinates.
Only broken directions carry independent $\chi^\alpha$; the other entries
are coordinate labels, not additional fields. Existence of such scalar
coordinates is an assumption about the order parameters, not a consequence
of independent breaking alone. In the $y$ coordinates,
$\Phi^\alpha_{\rm UG}(y)=y^\alpha$, where subscript  ``\verb|UG|" denotes the unitary gauge, while the vierbein becomes 
\begin{equation}
 e^{\rm UG}_\alpha{}^a(y)
 =\frac{\partial x^\mu}{\partial y^\alpha}
   e_\mu{}^a(x(y)).
 \label{eq:unitary-vierbein}
\end{equation}
In unitary gauge, the scalar coordinate fields take their fixed values,
but the translation fluctuations $\chi^\alpha$ still enter the transformed
vierbein through the Jacobian $\partial x^\mu/\partial y^\alpha$.
The fluctuations are therefore still present, now encoded in the
vierbein and metric components. These components must be kept in their
transformed form, setting them back to their original Cartesian values
would in general discard the fluctuations. The remaining coordinate
transformations must preserve the unitary-gauge conditions. If only
the clock is fixed, $\tau=y^0$, they leave $y^0$ unchanged while allowing
arbitrary spatial coordinate transformations
$y^i\to y^{\prime i}(y^0,\mathbf y)$, which may depend on time.

After absorbing the translational compensators into the vierbein, a local representative for the remaining coset is
\begin{equation}
 \widetilde\Omega(y)=e^{i\zeta^M(y)Z_M},\label{eq:remaining-coset}
\end{equation}and we have the following relationship $\Omega(y)=e^{i y^a P_a}\widetilde\Omega(y)$, since $[P_\alpha, P_\beta] = 0$, a representative $e^{i x^a P_a} e^{i \chi^a P_a}  \widetilde\Omega$ equals $e^{i y^a P_\alpha}  \widetilde\Omega$. Here $Z_M$ now labels the remaining broken non-translational directions.
We could factorize $\widetilde\Omega$ as 
$\widetilde\Omega=e^{i\pi^A X_A}e^{i\xi^i K_i}$, where $X_A$ are broken
internal generators and $K_i$ are broken Lorentz generators. We
focus on the case in which the broken Lorentz generators are the boosts  $K_i=J_{0i}$ (we will extend this example to the conformal symmetry breaking case in Sec.~\ref{sec:conformal}).

Suppressing the label UG on the sources and using the commutation relationships $[J_{ab}, P_c] = i(\eta_{ac} P_b-\eta_{bc} P_a)$, the gauged MC form is
\begin{align}
 \mathcal W_{\rm UG}
 &=-i\Omega^{-1} D\,\Omega=-i\Omega^{-1} \, dx^\mu \,(\partial_\mu + i \tilde{e}_\mu{}^a P_a + \frac{i}{2} \omega_\mu^{ab} J_{ab}) \, \Omega
 \nonumber\\
 &=-i\widetilde\Omega^{-1} 
 \left(d+i e^a P_a+\frac{i}{2}\omega^{ab}J_{ab}\right)
 \widetilde\Omega
 \nonumber\\
 &=E^aP_a+\vartheta^M Z_M+\mathcal A^I T_I,
 \label{eq:gauged-mc}
\end{align}
where
\begin{equation}
e^a=dx^\mu e_\mu^a,\quad e_\mu^a = (\tilde{e}_\mu^a + \partial_\mu y^a + \omega_\mu^{ab} y_b), \quad \omega^{ab}=dx^\mu \omega_\mu^{ab}
\label{eq:veirbein}
\end{equation}
Since internal generators commute with Poincar\'e generators, the Lorentz
part $\Lambda$ of $\widetilde\Omega$ gives
\begin{equation}
 \widetilde\Omega^{-1}P_b\widetilde\Omega=\Lambda_b{}^aP_a,
 \qquad E^a=e^b\Lambda_b{}^a,
 \qquad \det E=\det e,
 \label{eq:gauged-frame}
\end{equation}
where
\begin{align}
\Lambda_b{}^a&=
 \begin{pmatrix}
  \cosh\xi & \sinh\xi\,\xi^j/ \xi\\
  \sinh\xi\,\xi_i/\xi
  & \delta_i{}^j+(\cosh\xi-1)\xi_i\xi^j/\xi^2
 \end{pmatrix}
 =
 \begin{pmatrix}
  \gamma & \gamma\beta^j\\
  \gamma\beta_i & S_i{}^j
 \end{pmatrix}, \vspace{3mm}
 \nonumber\\
 S_i{}^j&=\delta_i{}^j+
          \frac{\gamma^2}{\gamma+1}\beta_i\beta^j,\quad
\beta_i = \frac{\tanh \xi}{\xi} \xi_i, \quad \xi^2 = \delta_{ij}\xi^i\xi^j.
\label{eq:Lorentz-boost-formula}
\end{align}
The $P_a$ in Eq.~\eqref{eq:gauged-mc} label
the translation directions, not just for unbroken generators.
For a frame scalar $f$, define $\mathcal{D}_af=E_a{}^\alpha\partial_\alpha f$.
The broken covariants and $\mathcal{H}_0$-covariant derivatives are then obtained
from Eq.~\eqref{eq:coset-derivatives} using the gauged forms. In a general
non-Abelian internal coset, $\vartheta^M$ is nonlinear in $\pi^A$ and
$d\pi^A$ and must not be replaced by $d\pi^A$.

When time translation is broken, write its scalar coordinate as
$\tau=x^0+\chi$ and assume that $\partial_\mu\tau$ is future-directed
and timelike. Consider the case in which boost breaking is entirely
due to the time dependence of scalar order parameters. A boost of
such a background produces a spatially dependent shift of its time
argument, which is already described by $\chi$. The boost Goldstones
therefore need not be introduced as independent fields. In unitary
coordinates, where $\tau=y^0$, we impose the inverse Higgs constraint
\begin{equation}
 \mathcal{D}_i y^0=E_i{}^\alpha\partial_\alpha y^0=0,
 \qquad \mathcal{D}_0y^0=E_0{}^\alpha\partial_\alpha y^0 \neq 0.
 \label{eq:clock-ihc-ug}
\end{equation}
At linear order about flat space this is the constraint Eq.~\eqref{eq:ihc-algebra} 
with $Z_s = P_0$: the commutator $[P_i, K_j] \propto \delta_{ij} P_0$ places the 
undifferentiated boost coordinate in the $P_0$ component of the frame, 
$\mathcal{D}_i y^0 \simeq \partial_i \chi - \beta_i$. Physically, this condition selects the local frame in which the
scalar has no spatial gradient. Although $\partial_i y^0=0$ in
unitary coordinates, $\mathcal{D}_i y^0$ is not automatically zero: the
covariant derivative contains the boost-dependent inverse vierbein.
Equation~\eqref{eq:clock-ihc-ug} therefore determines the boost fields.

To solve the constraint, define
$t_a\equiv e_a{}^\alpha\partial_\alpha y^0=e_a{}^0$.
Using the boost convention above gives
\begin{equation}
 \mathcal{D}_i y^0=S_i{}^j t_j-\gamma\beta_i t_0=0,
 \qquad
 \gamma=(1-\beta_j\beta_j)^{-1/2}.
\end{equation}
These three equations contain no derivatives of the boost fields
and can be solved algebraically:
\begin{equation}
 \beta_i=\frac{t_i}{t_0}
        =\frac{e_i{}^0}{e_0{}^0},
 \qquad
 t_0>0,
 \qquad
 t_0^2>t_jt_j.
 \label{eq:clock-boost-solution}
\end{equation}
Thus, in unitary gauge the boost fields are fixed by the transformed
vierbein, which contains the dependence on the time-translation
Goldstone.

After restoring $\tau=y^0=x^0+\chi$ via the  St\"uckelberg restoration, the same constraint reads
$\mathcal{D}_i\tau=0$. In flat Cartesian coordinates, its solution becomes
\begin{equation}
 \beta_i=\frac{\partial_i\chi}{1+\partial_0\chi}.
 \label{eq:clock-boost-flat}
\end{equation}
This relation makes the physical content explicit: the boost
fluctuations are determined by derivatives of $\chi$. The IHC
eliminates the redundant boost variables without imposing an
equation of motion on $\chi$, and the internal Goldstones $\pi^A$
remain independent fields.

This use of the IHC assumes that there are no additional independent
boost fluctuations. If, for example, a vector order parameter carries
its own orientation fluctuations, their elimination requires a
separate physical justification, as discussed in
Sec.~\ref{sec:ihc-limits}. Under the scalar-background assumption
above, imposing the IHC on the gauged covariant derivatives gives a
direct way to remove the redundant boost fields before constructing
the effective action.

\subsection{Building blocks and St\"uckelberg recovery}
\label{sec:blocks-restoration}

We now use the covariant derivatives constructed in the preceding
subsection to write the effective action. Once the admissible IHCs have
been solved, their solutions are substituted into the frame, the broken
MC components, and the connection. In unitary coordinates, the relevant
quantities are
\begin{align}
 v_a{}^\alpha&\equiv \mathcal{D}_a y^\alpha= E_a{}^\alpha \quad \text{for the broken directions } \alpha,
 \nonumber\\
 d_a{}^M&\equiv E_a{}^\beta\vartheta_\beta{}^M,
 \qquad
 \mathcal D_a\Psi
 =E_a{}^\beta
  \bigl(\partial_\beta+i\mathcal A_\beta{}^I T_I\bigr)\Psi,
 \label{eq:ug-building-blocks}
\end{align}
with the notation of Eq.~\eqref{eq:coset-derivatives}. Here $\Psi$ may
itself be one of the covariant tensors, and the connection acts on all
its $H_0$ indices. Only the preferred broken coordinate directions enter
$v_a{}^\alpha$, the extra labels used to fill out the coordinate map carry no additional
physical information.

The quantities $v_a{}^\alpha$ and $d_a{}^M$ transform covariantly under
the compensating transformation $h\in H_0$. To obtain a scalar term in
the Lagrangian, we combine them and contract their indices. The result is then invariant under $\mathcal{G}$. These invariant combinations are the building blocks
of the action. For example, with one clock, unbroken spatial rotations,
and a broken internal $U(1)$, the internal MC coefficient is
$d_a=\mathcal{D}_a\pi$. After the clock IHC, scalar building blocks constructed from first derivatives of the fields
\begin{equation}
 v_0{}^0=\mathcal{D}_0y^0= \sqrt{ g^{\text{UG}\,00}}
,
 \qquad
 d_0=\mathcal{D}_0\pi,
 \qquad
 \delta^{ij}d_i d_j.
 \label{eq:ug-scalar-blocks}
\end{equation}
The temporal components are scalars under the remaining rotations,
whereas the spatial components $d_i$ form a vector and enter through
rotationally invariant contractions. For a general internal coset,
the internal indices must also be contracted with its allowed invariant
tensors. Higher-derivative operators are obtained by applying
$\mathcal D_a$ to the covariants and contracting the resulting indices
in the same way. The connection is needed inside these derivatives
because the compensating transformation can depend on position.
Eliminating a coset field does not set all its MC components to zero,
the components left after the IHC can contain derivatives of the
remaining fields and must still be included.

A unitary-gauge action constructed in this way takes the form
\begin{equation}
 S_{\rm UG}
 =\int d^4y\,e_{\rm UG}
   \sum_n c_n(y)\,
   \mathcal O_n[v,d,\mathcal D v,\mathcal D d,\ldots],
 \label{eq:ug-action}
\end{equation}
where each $\mathcal O_n$ is an invariant scalar, $e_{\rm UG}=\det e^{\rm UG}_\alpha{}^a$, and all IHC solutions
are understood to have been inserted. Eq.~\eqref{eq:ug-action} is the strictly invariant sector, while Lagrangians invariant only 
up to a total derivative are classified separately.
 The coefficient functions may
depend on the preferred broken coordinates, subject to the residual
symmetries. In the homogeneous clock-only case, this means
$c_n=c_n(y^0)$ (the action is invariant under the time-translation symmetry). The symmetries determine the allowed operators; their
coefficients must be fixed by matching or by additional physical input.

The St\"uckelberg procedure makes the translation fluctuations explicit
again. In Sec.~\ref{sec:unitary-coset}, the coordinate choice
$y^\alpha=\Phi^\alpha(x)$ fixed the scalar coordinate fields to their
unitary values and transferred their fluctuations to the metric fluctuations. We now undo that choice and write the action in original
coordinates $x^\alpha$, with
$\Phi^\alpha(x)=x^\alpha+\chi^\alpha(x)$ kept as scalar fields in the
broken directions. Thus the restored fields describe fluctuations
already present in the unitary-gauge formulation.

Concretely, the preferred coordinate labels and their differentials
are replaced by the corresponding scalar fields and their differentials:
\begin{equation}
 y^\alpha\longrightarrow\Phi^\alpha(x),
 \qquad
 dy^\alpha\longrightarrow d\Phi^\alpha,
 \qquad
 c_n(y)\longrightarrow c_n(\Phi).
 \label{eq:stueckelberg-rules}
\end{equation}
Tensor components are transformed with the same coordinate map. In
particular, a contravariant metric component carrying preferred
coordinate indices becomes
\begin{equation}
 g_{\rm UG}^{\alpha\beta}
 \longrightarrow
 g^{\mu\nu}\partial_\mu\Phi^\alpha
              \partial_\nu\Phi^\beta.
 \label{eq:stueckelberg-metric}
\end{equation}
The internal fields are carried along as spacetime scalars,
$\pi^A(x)=\pi^A_{\rm UG}(\Phi(x))$. Their MC forms and the frame
transform as one-forms: 
\begin{align}
 \vartheta_\mu{}^M(x)
 &=\partial_\mu\Phi^\alpha\,
   \vartheta_\alpha^{{\rm UG},M}(\Phi(x)),
 \nonumber\\
 E_\mu{}^a(x)
 &=\partial_\mu\Phi^\alpha\,
   E_\alpha^{{\rm UG},a}(\Phi(x)).
 \label{eq:pullback-frame}
\end{align}
The same coordinate transformation is applied to the connection inside
$\mathcal D_a$. These rules apply throughout an operator, including
inside further covariant derivatives. The volume element transforms as
$d^4y\,e_{\rm UG}=d^4x\sqrt{-g}$, so the restored measure already
contains the coordinate Jacobian. 

With the nondynamical background sources transformed together with
the fields, the restored action is invariant under diffeomorphisms.
For $x^{\prime\mu}=x^\mu+\epsilon^\mu(x)$, the fields
$\Phi^\alpha$ and $\pi^A$ transform as spacetime scalars.
Their infinitesimal variations at fixed $x$ are therefore
\begin{align}
 \delta_\epsilon\Phi^\alpha
 &=-\epsilon^\mu\partial_\mu\Phi^\alpha,
 \qquad
 \delta_\epsilon\pi^A
 =-\epsilon^\mu\partial_\mu\pi^A,
\qquad
 \delta_\epsilon\chi^\alpha
 =-\epsilon^\alpha
   -\epsilon^\mu\partial_\mu\chi^\alpha,
 \label{eq:restored-diffeomorphisms}
\end{align}
where $\epsilon^\alpha\equiv
\epsilon^\mu\partial_\mu x^\alpha$ and $\alpha$ labels the
preferred broken scalar-coordinate directions.
The background metric transforms at the same time,
\begin{equation}
 \delta_\epsilon g_{\mu\nu}
 =-\mathcal L_\epsilon g_{\mu\nu}
 =-\nabla_\mu\epsilon_\nu-\nabla_\nu\epsilon_\mu.
 \label{eq:background-diffeomorphism}
\end{equation}
The global internal group acts independently on $\pi^A$ and
leaves the fields $\Phi^\alpha$ unchanged.
Since the geometry is nondynamical, the diffeomorphism invariance
here expresses the coordinate covariance of the fields and
background sources together; it is not a local gauge freedom
acting on the Goldstones while the background components
are held fixed.

On a patch where the scalar coordinate map is invertible,
unitary gauge is the choice $\Phi^\alpha=x^\alpha$, or
$\chi^\alpha=0$, in the broken directions.
For a single clock, its residual coordinate transformations
satisfy $\epsilon^0=0$ and allow arbitrary
$\epsilon^i=\epsilon^i(t,\mathbf x)$.
The St\"uckelberg procedure restores the coordinate freedom
fixed by this choice and makes the translation fluctuations
explicit again. It introduces no additional physical degrees
of freedom relative to the unitary-gauge description with the
transformed geometry retained. Conversely, setting
$\chi^\alpha=0$ recovers the unitary-gauge action, provided
that the sources are expressed in the same coordinates.
This coordinate redundancy does not by itself imply any
redundancy between the translation and internal fluctuations.

Now we have introduced the construction used below. The coset supplies the
covariant derivatives, while the physical criteria discussed in
Sec.~\ref{sec:ihc-limits} determine which coset fields may be eliminated.
Invariant contractions then give the allowed operators, and the
St\"uckelberg procedure expresses them in terms of explicit translation
and internal fluctuations. In the next section we apply these steps to
a complex scalar with evolving radial and angular backgrounds. On a
patch where the radial background defines an independent clock, the
remaining variables are $\tau=t+\chi$ and the internal phase $\pi$.
We will construct their action, organize its fluctuation expansion, and
compare it with the microscopic theory. Their propagating modes will
then follow from the quadratic dynamics.

\section{A complex scalar with independently broken time-translation and internal $U(1)$ symmetries} 
\label{sec:model:clock-phase}

\subsection{The microscopic model and its time-dependent background}
\label{subsec:model:background}

We now apply the preceding construction to a complex scalar whose radial and
angular backgrounds both evolve. Such configurations provide a simple setting
in which a physical clock and an internal phase are independent coordinates.
They also arise in cosmological models of rotating charged condensates,
including Peccei--Quinn fields with a displaced radial component
\cite{Chung:2024ctx}. Our purpose here is to isolate their symmetry
structure and local fluctuation dynamics. We work in Minkowski spacetime;
gravity is not dynamical, and the potential is left unspecified in this section.

For a complex scalar $\Phi$ that is charged under a global $U(1)$ symmetry, write
\begin{equation}
 \Phi=\frac{\rho}{\sqrt2}e^{i\theta},\qquad
 \mathcal L_{\rm UV}
 =\frac12\partial_\mu\rho\partial^\mu\rho
 +\frac12\rho^2\partial_\mu\theta\partial^\mu\theta-V(\rho).
 \label{eq:model:uv}
\end{equation}
In this section, we consider the case where $V(\rho)$ lacks conformal symmetry, and the exceptional case will be analyzed in Sec.~\ref{sec:conformal}. Consider a time-dependent homogeneous solution
\begin{equation}
 \rho_0(t)=q(t)>0,\qquad \theta_0(t),\qquad
 v(t)\equiv\dot q(t),\qquad \omega(t)\equiv\dot\theta_0(t).
 \label{eq:model:background-data}
\end{equation}
Its equations of motion and conserved $U(1)$ charge density are
\begin{equation}
 \ddot q-q\omega^2+V'(q)=0,\qquad
 \frac{d}{dt}(q^2\omega)=0,\qquad
 j^0=q^2\omega.
 \label{eq:model:background-eom}
\end{equation}
The conserved energy density is
$\mathcal E_0=\frac12v^2+\frac12q^2\omega^2+V(q)$.
The angular motion contributes a centrifugal term to the radial equation,
and the same motion will mix the radial and phase fluctuations.

With the convention that a time translation acts on the background as
$t\to t+\varepsilon$, its combination with an internal rotation gives
\begin{equation}
 \delta q=\varepsilon\,v,\qquad
 \delta\theta_0=\varepsilon\,\omega+\alpha.
 \label{eq:model:breaking-test}
\end{equation}
On a patch where $v\neq0$, invariance requires first $\varepsilon=0$ and
then $\alpha=0$. Thus $P_0$ and $Q$ are independently broken. Spatial
translations and rotations remain unbroken, while boosts change the
homogeneous time-dependent configuration. The pattern is
\begin{equation}
 \text{unbroken: }\{P_i,J_{ij}\},\qquad
 \text{broken: }\{P_0,Q,K_i\}.
 \label{eq:model:generators}
\end{equation}
In terms of notation around \eqref{eq:non-linear-para}, one has $P_i$ belong to $\bar{P}_a$, $J_{ij}$, which represents the purely spatial components of the spacetime angular momentum tensor $J_{ab}$ , belong to $H_0$, and all broken generators belong to $Z_M$.
The number of broken generators does not by itself determine the number of propagating or locally gapless modes.

Since $v\neq0$, we could introduce the following local
parametrization
\begin{equation}
 \rho(x)=q(\tau(x)),\qquad
 \theta(x)=\theta_0(\tau(x))+\pi(x),\qquad
 \tau=t+\chi,
 \label{eq:model:clock-phase-map}
\end{equation}
and we have $\tau=q^{-1}(\rho)$ and $\pi=\theta-\theta_0(\tau)$ on the chosen
patch, which is an invertible change of variables. The clock is an internal singlet, whereas
$\pi\to\pi+\alpha$. We keep the mass dimensions $[\chi]=-1$ and $[\pi]=0$ throughout; their normalizations to one dimension will be introduced explicitly in
Sec.~\ref{subsec:model:cutoff}. The chart fails at a radial turning point
$v=0$. A rotating configuration with constant radius can also have a different,
diagonal unbroken generator and must be treated in a regular parametrization
when such a limit is studied.

\subsection{Unitary-gauge coset construction and inverse Higgs constraints}
\label{subsec:model:unitary}

Introduce a nondynamical vierbein $e_\mu{}^a$ with its torsion-free spin
connection $\omega_\mu{}^{ab}$, and write
$g_{\mu\nu}=\eta_{ab}e_\mu{}^a e_\nu{}^b$ and
$e=\det e_\mu{}^a=\sqrt{-g}$. The coordinate
information is encoded in the vierbein while the clock fluctuation is hidden. On the future-directed
timelike branch, we adopt the following coordinates
\begin{equation}
 y^0=\tau(x),\qquad y^i=x^i,\qquad
 e^{\rm UG}_\alpha{}^a(y)
 =\frac{\partial x^\mu}{\partial y^\alpha}e_\mu{}^a(x(y)).
 \label{eq:model:unitary-map}
\end{equation}
 In particular, an initially Cartesian metric becomes
$g_{\rm UG}^{00}=(\partial\tau)^2$ and
$g_{\rm UG}^{0i}=-\partial_i\chi$. The clock fluctuation has therefore been
transferred to the metric components. We rename $y^\mu$ as $x^\mu$, set
$\tau=t$, and keep general metric components during the remaining coset calculation.

After the translational compensators have been absorbed into the vierbein,
the remaining representative for the coset space is
\begin{equation}
 \widetilde\Omega=e^{i\pi Q}U_\xi,\qquad
 U_\xi=e^{i\xi^iK_i}.
 \label{eq:model:coset}
\end{equation}
This is the gauged-Poincar\'e organization described in the preceding section
\cite{Delacretaz:2014oxa,Hidaka:2014iba}. It does not treat the physically
broken $P_0$ as an unbroken generator.
Since $Q$ commutes with the Poincar\'e generators, the gauged Maurer--Cartan
form is 
\begin{align}
 -i\widetilde\Omega^{-1}
 \left(\partial_\mu+ie_\mu{}^aP_a+
 \frac{i}{2}\omega_\mu{}^{ab}J_{ab}\right)\widetilde\Omega
 ={}&E_\mu{}^aP_a+(\partial_\mu\pi)Q +\omega_{K\mu}{}^iK_i+
 \frac12\omega_{J\mu}{}^{ij}J_{ij},
 \label{eq:model:mc}
\end{align}
with $E_\mu{}^a=e_\mu{}^b\Lambda_b{}^a$. Here $U_\xi^{-1}P_bU_\xi=\Lambda_b{}^aP_a$ and $\det\Lambda=1$.
Consequently $E_\mu{}^a$ is an invertible four-dimensional frame with
$\det E=e$. Its inverse defines
\begin{equation} \mathcal{D}_a\pi=E_a{}^\mu\partial_\mu \pi,
 \qquad E_a{}^\mu=(\Lambda^{-1})_a{}^b e_b{}^\mu.
 \label{eq:model:frame-derivative}
\end{equation}

For the Lorentz boost, we use the same parametrization as in \eqref{eq:Lorentz-boost-formula}.
For $t_a=e_a{}^\mu\partial_\mu t$, the clock-frame inverse Higgs condition is
\begin{equation}
 \mathcal{D}_i t=S_i{}^jt_j-\gamma\beta_i t_0=0.
 \label{eq:model:ihc}
\end{equation}
The complex scalar carries no independent local orientation field; the boost
coordinates only specify the frame relative to its clock. Thus this constraint
removes inessential orientation variables rather than a radial or phase
excitation. On $t_0>0$ and $t_0^2-t_it_i>0$, its exact solution is the same as \eqref{eq:clock-boost-flat}.

\subsection{Covariant building blocks and the leading-order effective action}
\label{subsec:model:restoration}

We now identify the lowest-order covariant derivatives that remain after
imposing the clock-frame IHC. In clock-unitary gauge, the clock fluctuation
is encoded in the vierbein rather than in an explicit Goldstone field.
Its first-derivative information is carried by $\mathcal D_0 t$, while
$\mathcal D_i t=0$ is the imposed constraint. The internal Goldstone enters
through $\mathcal D_a\pi$. Using
Eq.~\eqref{eq:clock-boost-flat}, these quantities are
\begin{align}
  \mathcal D_0 t
  &=\sqrt{g^{00}}=\sqrt{(\partial\tau)^2},
  \qquad
  \mathcal D_i t=0,
  \nonumber\\
 \mathcal D_0\pi
  &=\frac{g^{0\mu}\partial_\mu\pi}{\sqrt{g^{00}}},
  \nonumber\\
  \mathcal D_i\pi
  &=E_i{}^\mu\partial_\mu\pi
   =\left(S_i{}^j e_j{}^\mu
     -\gamma\beta_i e_0{}^\mu\right)\partial_\mu\pi,
  \label{eq:model:lowest-covariants}
\end{align}
where the boost parameters are fixed by
$\beta_i=t_i/t_0$ as in Eq.~\eqref{eq:clock-boost-flat}.
Under the remaining local spatial rotations,
$\mathcal D_0t$ and $\mathcal D_0\pi$ are scalars, whereas $\mathcal D_i\pi$ is a spatial vector.

The building blocks of the invariant action are scalar combinations
of these covariant derivatives. Since $\mathcal D_i\pi$ is the only spatial vector
at this order, its rotationally invariant dependence is through
$\delta^{ij}\mathcal D_i\pi\mathcal D_j\pi$. We may therefore use
$\mathcal D_0t$, $\mathcal D_0\pi$, and $\delta^{ij}\mathcal D_i\pi\mathcal D_j\pi$ as the three scalar
arguments, and the general strictly
invariant action constructed from these building blocks is
\begin{equation}
  S_{\rm LO}^{\rm UG}
  =\int d^4x\sqrt{-g}\,
  F_{\rm UG}(t, \mathcal D_0 t, \mathcal D_0\pi,\delta^{ij}\mathcal D_i\pi\mathcal D_j\pi),
  \label{eq:model:ug-action}
\end{equation}
where $F_{\rm UG}$ is an arbitrary function and $\sqrt{-g}=\det E$.

St\"uckelberg restoration makes the clock Goldstone explicit again.
We promote the fixed clock label to the scalar field
$\tau(x)=t+\chi(x)$ by making the replacements
\begin{equation}
  t\longrightarrow\tau(x),
  \qquad
  \partial_\mu t\longrightarrow\partial_\mu\tau(x)
  \label{eq:model:stueckelberg-replacements}
\end{equation}
in every coefficient function and every preferred-time tensor (for example, after St\"uckelberg restoration $\mathcal D_0 t=\sqrt{g^{00}}=\sqrt{(\partial\tau)^2}$ ).
The restored action is therefore
\begin{equation}
  S_{\rm LO}
  =\int d^4x\sqrt{-g}\,F(\tau, \mathcal D_0 \tau, \mathcal D_0\pi,\delta^{ij}\mathcal D_i\pi\mathcal D_j\pi).
  \label{eq:model:general-F}
\end{equation}
Here $F$ is the same coefficient function as $F_{\rm UG}$, with its clock
argument and building blocks restored. Setting $\chi=0$ recovers the
unitary-gauge action. The metric remains a nondynamical source and may be
set to $\eta_{\mu\nu}$ after restoration to return to the original
Minkowski description.

Here LO denotes the sector built from the first-order covariant
derivatives in Eq.~\eqref{eq:model:lowest-covariants}, without higher
covariant derivatives acting on them. The arbitrary function $F$
includes all powers of the corresponding scalar building blocks;
it is not a truncation at a fixed power of the fluctuations.
In the following subsections, we expand this invariant action,
estimate the EFT cutoff, and analyze the local quadratic modes.

\subsection{Derivative expansion through third order}
\label{subsec:model:derivative-expansion}

We now expand the restored EFT lagrangian in ordinary derivatives, assigning
$\partial_t$ and $\partial_i$ the same order for a relativistic system. This power counting will
be checked against the local quadratic dispersion relations after UV
matching, in the adiabatic regime above the gaps of the retained modes.
We set $g_{\mu\nu}=\eta_{\mu\nu}$ after St\"uckelberg restoration and
retain the full $\tau=t+\chi$ dependence of every Wilson coefficient.
The expansion therefore keeps arbitrary field order. Derivative order
counts derivatives acting on the fluctuations; the background value
$\partial_0t=1$ is of order zero. Throughout this subsection, we retain
total derivatives and do not use the fluctuation equations of motion.

Equation~\eqref{eq:model:general-F} resums the operators constructed from
first covariant derivatives. Higher covariant derivatives can contribute
at the same ordinary derivative order and must also be included. Their
construction uses the rotation connection in the Maurer--Cartan form:
\begin{equation}
 \kappa_{ai}\equiv E_a{}^\mu\omega_{K\mu i},\qquad
 \mathcal D_a V_i
 =E_a{}^\mu\partial_\mu V_i+\Gamma_{ai}{}^jV_j,
 \qquad
 \Gamma_{ai}{}^j\equiv E_a{}^\mu\omega_{J\mu i}{}^j,
 \label{eq:model:higher-covariants}
\end{equation}
where
\begin{align}
\kappa_{0i} &= \partial_i \dot{\chi} - \dot{\chi} \partial_i \dot{\chi} - (\partial_i \chi) \ddot{\chi} - (\partial_j \chi) \partial_j \partial_i \chi + \mathcal{O}(\partial^4), \\
\kappa_{ij} &= \partial_i \partial_j \chi - \dot{\chi} \partial_i \partial_j \chi - (\partial_i \chi) \partial_j \dot{\chi} - (\partial_j \chi) \partial_i \dot{\chi} + \mathcal{O}(\partial^4).
\end{align}

Here $\mathcal D_a$ acts on all spatial tensor indices, including
derivative indices, while a time index is a rotation singlet. The IHC
fixes the boost frame through
$\beta_i=\partial_i\chi/(1+\dot\chi)$. Its spacetime variation is
encoded in $\kappa_{ai}$, which survives as a composite of the clock
field even though the boost Goldstone is no longer independent. Since
$\beta_i=\mathcal O(\partial)$, the frame and its connections obey
\begin{equation}
 E_a{}^\mu=\delta_a{}^\mu+\mathcal O(\partial),\qquad
 \kappa_{ai}=\mathcal O(\partial^2),\qquad
 \Gamma_{aij}=\mathcal O(\partial^3).
 \label{eq:model:frame-counting}
\end{equation}
The constant part of $\mathcal D_0\tau$ drops out upon differentiation,
and $\mathcal D_i\tau=0$ identically. The second clock and phase
covariants therefore start at two ordinary derivatives. Each additional
covariant derivative raises the lowest order by at least one, giving
\begin{align}
 &\mathcal D_{a_1}\cdots\mathcal D_{a_n}\tau,
 \qquad\qquad\mathcal D_{a_1}\cdots\mathcal D_{a_n}\pi
 =\mathcal O(\partial^n),\quad n\geq2,
\nonumber \\ 
& \mathcal D_{a_1}\cdots\mathcal D_{a_m}\kappa_{bi} =\mathcal O(\partial^{m+2}),\quad m\geq0.
 \label{eq:model:covariant-order-bound}
\end{align}
Thus fourth covariant derivatives of $\tau$ or $\pi$ first contribute
at ordinary order four, and fourth covariant derivatives of the boost
Goldstone at order five. Through ordinary order three, it is sufficient
to keep clock and phase covariants up to third order, together with
$\kappa_{ai}$ and $\mathcal D_a\kappa_{bi}$. These statements assume a
local derivative expansion regular at $\partial\chi=\partial\pi=0$.
Derivatives acting on prescribed functions of $\tau$ are reduced by the
chain rule and absorbed into the Wilson coefficients of the same
operator basis.

A convenient covariant parametrization of the EFT at this order is
\begin{equation}
 \mathcal L_{\leq3}=c_0(\tau)+\mathcal G_{(1)}+\mathcal G_{(2)}+\mathcal G_{(3)},
 \label{eq:model:covariant-density-three}
\end{equation}
where the subscript on $\mathcal G_{(n)}$ denotes its lowest ordinary
derivative order. The scalar operators allowed by the unbroken rotations give 
\begin{align}
 \mathcal G_{(1)}={}&
 a_1(\mathcal D_0\tau-1)+a_2\mathcal D_0\pi,
 \label{eq:model:covariant-density-one}\\
 \mathcal G_{(2)}={}&
 \frac{b_1}{2}(\mathcal D_0\tau-1)^2
 +b_2(\mathcal D_0\tau-1)\mathcal D_0\pi
 +\frac{b_3}{2}(\mathcal D_0\pi)^2
 +\frac{b_4}{2}\mathcal D_i\pi\,\mathcal D_i\pi
 \nonumber\\
 &+g_1\mathcal D_0\mathcal D_0\tau+g_2\kappa_{ii}
 +g_3\mathcal D_0\mathcal D_0\pi+g_4\mathcal D_i\mathcal D_i\pi,
 \label{eq:model:covariant-density-two}\\
 \mathcal G_{(3)}={}&
 \frac{c_1}{6}(\mathcal D_0\tau-1)^3
 +\frac{c_2}{2}(\mathcal D_0\tau-1)^2\mathcal D_0\pi
+\frac{c_3}{2}(\mathcal D_0\tau-1)(\mathcal D_0\pi)^2
 +\frac{c_4}{6}(\mathcal D_0\pi)^3 
 \nonumber\\
 &+\frac{c_5}{2}(\mathcal D_0\tau-1)\mathcal D_i\pi\,\mathcal D_i\pi
 +\frac{c_6}{2}\mathcal D_0\pi\,\mathcal D_i\pi\,\mathcal D_i\pi
 \nonumber\\
 &+\big[p_1(\mathcal D_0\tau-1)+q_1\mathcal D_0\pi\big]
      \mathcal D_0\mathcal D_0\tau
+\big[p_2(\mathcal D_0\tau-1)+q_2\mathcal D_0\pi\big]\kappa_{ii}
 \nonumber\\
 &+\big[p_3(\mathcal D_0\tau-1)+q_3\mathcal D_0\pi\big]
      \mathcal D_0\mathcal D_0\pi
+\big[p_4(\mathcal D_0\tau-1)+q_4\mathcal D_0\pi\big]
      \mathcal D_i\mathcal D_i\pi
 \nonumber\\
 &+\ell_\chi\mathcal D_i\pi\,\mathcal D_i\mathcal D_0\tau
 +\ell_\pi\mathcal D_i\pi\,\mathcal D_i\mathcal D_0\pi
+h_1\mathcal D_0\mathcal D_0\mathcal D_0\tau
 +h_2\mathcal D_0\kappa_{ii}
+h_3\mathcal D_0\mathcal D_0\mathcal D_0\pi
 +h_4\mathcal D_0\mathcal D_i\mathcal D_i\pi.
 \label{eq:model:covariant-density-cubic}
\end{align}
All coefficients are functions of $\tau$, and spatial indices are
contracted with $\delta_{ij}$. The coefficients $c_0,a_r,b_r,c_r$
parametrize the expansion of $F$ in its covariant arguments about
$\mathcal D_0\tau=1$ and $\mathcal D_a\pi=0$. The coefficients
$g_r,p_r,q_r,\ell_\chi,\ell_\pi,h_r$ multiply the additional operators
containing higher covariant derivatives. There are 2, 8, 20 operators for $\mathcal G_{(1)}$, $\mathcal G_{(2)}$ and $\mathcal G_{(3)}$, respectively, in the chosen local representation at the three derivative orders. 

Expanding the covariants about the homogeneous clock configuration gives
\begin{equation}
 \mathcal L_{\rm EFT}
 =c_0(\tau)+\mathcal L_{[1]}+\mathcal L_{[2]}+\mathcal L_{[3]}
 +\mathcal O(\partial^4),
 \label{eq:model:ordinary-density-three}
\end{equation}
with $\mathcal L_{[n]}$ containing exactly $n$ ordinary derivatives.
The one- and two-derivative terms are
\begin{align}
 \mathcal L_{[1]}={}&a_1\dot\chi+a_2\dot\pi,
 \label{eq:model:ordinary-one}\\
 \mathcal L_{[2]}={}&
 \frac{b_1}{2}\dot\chi^2+b_2\dot\chi\dot\pi
 +\frac{b_3}{2}\dot\pi^2
 -\frac{a_1}{2}(\boldsymbol\nabla\chi)^2
 -a_2\boldsymbol\nabla\chi\cdot\boldsymbol\nabla\pi
 +\frac{b_4}{2}(\boldsymbol\nabla\pi)^2
 \nonumber\\
 &+g_1\ddot\chi+g_2\boldsymbol\nabla^2\chi
 +g_3\ddot\pi+g_4\boldsymbol\nabla^2\pi.
 \label{eq:model:ordinary-two}
\end{align}
At third order, the three possible distributions of derivatives give
\begin{equation}
 \mathcal L_{[3]}=\mathcal L_{111}+\mathcal L_{12}+\mathcal L_3,
 \label{eq:model:ordinary-three-split}
\end{equation}
This expression represents the third-order Lagrangian density \(\mathcal{L}_{[3]}\), which is decomposed into terms containing three first derivatives \(\mathcal{L}_{111}\), one first and one second derivative \(\mathcal{L}_{12}\), and three derivatives acting on a single field \(\mathcal{L}_{3}\).

The terms containing three first derivatives are
\begin{align}
 \mathcal L_{111}={}&
 \frac{c_1}{6}\dot\chi^3
 +\frac{c_2}{2}\dot\chi^2\dot\pi
 +\frac{c_3}{2}\dot\chi\dot\pi^2
 +\frac{c_4}{6}\dot\pi^3
+\frac{a_1-b_1}{2}\dot\chi(\boldsymbol\nabla\chi)^2
 +\frac{a_2-b_2}{2}\dot\pi(\boldsymbol\nabla\chi)^2
 \nonumber\\
 &+(a_2-b_2)\dot\chi\,
      \boldsymbol\nabla\chi\cdot\boldsymbol\nabla\pi
 -(b_3+b_4)\dot\pi\,
      \boldsymbol\nabla\chi\cdot\boldsymbol\nabla\pi
 +\frac{c_5}{2}\dot\chi(\boldsymbol\nabla\pi)^2
 +\frac{c_6}{2}\dot\pi(\boldsymbol\nabla\pi)^2.
 \label{eq:model:ordinary-three-first}
\end{align}
The terms with one first and one second derivative are
\begin{align}
 \mathcal L_{12}={}&
 p_1\dot\chi\ddot\chi+q_1\dot\pi\ddot\chi
 +(p_2-g_2)\dot\chi\,\boldsymbol\nabla^2\chi
 +(q_2-g_4)\dot\pi\,\boldsymbol\nabla^2\chi
+p_3\dot\chi\ddot\pi+q_3\dot\pi\ddot\pi
 +p_4\dot\chi\,\boldsymbol\nabla^2\pi
 +q_4\dot\pi\,\boldsymbol\nabla^2\pi
 \nonumber\\
 &-2(g_1+g_2)\boldsymbol\nabla\chi\cdot\boldsymbol\nabla\dot\chi
 -2(g_3+g_4)\boldsymbol\nabla\chi\cdot\boldsymbol\nabla\dot\pi
+(\ell_\chi-g_3)\boldsymbol\nabla\pi\cdot\boldsymbol\nabla\dot\chi
 +\ell_\pi\boldsymbol\nabla\pi\cdot\boldsymbol\nabla\dot\pi,
 \label{eq:model:ordinary-three-mixed}
\end{align}
and the terms with three derivatives acting on a single field are
\begin{equation}
 \mathcal L_3
 =h_1\partial_t^3\chi+h_2\partial_t\boldsymbol\nabla^2\chi
 +h_3\partial_t^3\pi+h_4\partial_t\boldsymbol\nabla^2\pi.
 \label{eq:model:ordinary-three-single}
\end{equation}
All coefficients in these expressions are evaluated at $\tau=t+\chi$.
The terms proportional to $a_r,b_r,g_r$ at third order arise from the
nonlinear completion of the lower-order covariants. Their coefficients
are consequently fixed by the same Wilson functions that enter
$\mathcal L_{[1]}$ and $\mathcal L_{[2]}$. 

The Wilson coefficients are further constrained by requiring
$\chi=\pi=0$ to be a background solution. For the action expanded up to three derivatives, the tadpole terms are given by
\begin{equation}
\mathcal L_{\rm EFT}^{\rm tad}={}
 \dot c_0\chi+a_1\dot\chi+a_2\dot\pi
 +g_1\ddot\chi+g_2\boldsymbol\nabla^2\chi
 +g_3\ddot\pi+g_4\boldsymbol\nabla^2\pi+ h_1 \partial_t^3 \chi + h_2 \partial_t \nabla^2 \chi + h_3 \partial_t^3 \pi + h_4 \partial_t \nabla^2 \pi.
 \end{equation}
  Imposing the condition that these tadpole terms vanish, we obtain
\begin{equation}
 \dot c_0-\dot a_1+\ddot g_1-\dddot h_1=0,
 \qquad
 -\dot a_2+\ddot g_3-\dddot h_3=0, \qquad\quad \mbox{(vanishing tadpole condition)}.
 \label{eq:model:tadpole-conditions}
\end{equation}
Here all coefficients are evaluated at $\tau=t$, and dots denote
derivatives with respect to $t$. These are the clock and phase
background equations, respectively. The linear terms proportional
to $g_2,g_4,h_2,h_4$ are spatial divergences, since their coefficients
are spatially homogeneous on the background, and therefore do not
enter these conditions. Tadpole cancellation thus constrains
combinations of Wilson coefficients rather than requiring each
linear operator to vanish separately. 

For the quadratic matching and mode analysis in Sec.~\ref{subsec:model:matching} and Sec.~\ref{subsec:model:local-modes}, we also expand
the two-derivative truncation, where $\mathcal L_{\rm EFT}=c_0(\tau)+\mathcal L_{[1]}+\mathcal L_{[2]}$, to second order in the
fluctuations $ \mathcal L_{\rm EFT}^{(0)}+ \mathcal L_{\rm EFT}^{(1)}+\mathcal L_{\rm EFT}^{(2)}$. Taylor expanding each Wilson coefficient about
$\tau=t$ gives its zeroth and linear
terms are 
\begin{align}
 \mathcal L_{\rm EFT}^{(0)}={}&c_0,
 \nonumber\\
 \mathcal L_{\rm EFT}^{(1)}={}&
 \dot c_0\chi+a_1\dot\chi+a_2\dot\pi
 +g_1\ddot\chi+g_2\boldsymbol\nabla^2\chi
 +g_3\ddot\pi+g_4\boldsymbol\nabla^2\pi,
 \label{eq:model:eft-linear-matching}
\end{align}
and the quadratic density
\begin{align}
 \mathcal L_{\rm EFT}^{(2)}
 ={}&
 \frac{b_1}{2}\dot\chi^2
 +b_2\dot\chi\dot\pi
 +\frac{b_3}{2}\dot\pi^2
 -\frac{a_1}{2}(\boldsymbol\nabla\chi)^2
 -a_2\boldsymbol\nabla\chi\cdot\boldsymbol\nabla\pi
 +\frac{b_4}{2}(\boldsymbol\nabla\pi)^2
 \nonumber\\
 &+\dot a_1\chi\dot\chi
 +\dot a_2\chi\dot\pi
 +\frac12\ddot c_0\chi^2
+\dot g_1\chi\ddot\chi
 +\dot g_2\chi\boldsymbol\nabla^2\chi
 +\dot g_3\chi\ddot\pi
 +\dot g_4\chi\boldsymbol\nabla^2\pi .
 \label{eq:model:quadratic-field-expansion}
\end{align}
Here the superscript $(0), (1), (2)$ denotes field order. All Wilson
coefficients in this expression are evaluated at $\tau=t$ and
are therefore functions of $t$, with dots denoting their time
derivatives. Their time dependence is keeped exactly at this
stage, and no integration by parts or use of the fluctuation
equations of motion has been made. This quadratic density will
be used for the tree-level matching in
Sec.~\ref{subsec:model:matching} and, after matching, for the
local quadratic mode analysis in
Sec.~\ref{subsec:model:local-modes}, where the adiabatic
approximation will be introduced. The spacetime and internal symmetries of the clock--phase EFT allow the Wilson coefficients to depend on $\tau=t+\chi$. Expanding these coefficients in $\chi$ generates interactions in which the clock fluctuation appears without derivatives.

For the self-interaction estimates in the next subsection, the cubic
field terms in $\mathcal L_{111}$ are obtained by evaluating their
coefficients at $\tau=t$. In the pure clock and pure phase sectors,
respectively, they are
\begin{align}
 \mathcal L_{111}^{\chi^3}
 &=\frac{c_1(t)}{6}\dot\chi^3
   +\frac{a_1(t)-b_1(t)}{2}\dot\chi(\boldsymbol\nabla\chi)^2,
 \nonumber\\
 \mathcal L_{111}^{\pi^3}
 &=\frac{c_4(t)}{6}\dot\pi^3
   +\frac{c_6(t)}{2}\dot\pi(\boldsymbol\nabla\pi)^2.
 \label{eq:model:cubic-self-interactions}
\end{align}
Their canonically normalized couplings enter the strong-coupling
estimates in Sec.~\ref{subsec:model:cutoff}. We keep these couplings
general in those estimates; matching to the microscopic model in
Sec.~\ref{subsec:model:matching} will determine which of these vertices
are present and whether cancellations modify the inferred cutoff.

\subsection{Cutoff estimates and EFT validity}
\label{subsec:model:cutoff}

The Goldstone self-interactions generally become strongly coupled above
a characteristic energy, limiting the perturbative validity of the EFT.
We quote local estimates assuming positive kinetic terms, sound speeds
of order one, and energies above the masses of the retained modes.
With canonical normalizations $\chi_c=f_\chi^2\chi$ and
$\pi_c=f_\pi\pi$, where $f_\chi$ and $f_\pi$ are dimension one, natural nonzero cubic interactions
and strong naive dimensional analysis (NDA), with characteristic
couplings $g_{\chi *}=g_{\pi *}=4\pi$, give the following prediction of cutoff energy scale
\cite{Luty:1997fk,Cohen:1997rt} 
\begin{equation}
 \begin{aligned}
 f_\chi\gg f_\pi,\quad \pi=0:
 &\qquad \Lambda_\chi^{(3)}\sim\sqrt{4\pi}\,f_\chi,\\
 f_\pi\gg f_\chi,\quad \chi=0:
 &\qquad \Lambda_\pi^{(3)}\sim4\pi f_\pi.
 \end{aligned}
 \label{eq:model:hierarchical-cutoffs}
\end{equation}
These are estimates based on when the loop corrections from the indicated
interactions become compatible to the tree-level strengths. Here, we focus exclusively on the two hierarchies, \(f_\chi \gg f_\pi\) and \(f_\pi \gg f_\chi\). In each case, we only consider the cubic self-interactions of the high-scale fields.

The EFT energy scale $E$ of interest satisfies
\begin{equation}
 \Omega_{\rm var}\ll E\ll
 \Lambda^{(3)},
 \label{eq:model:validity-window}
\end{equation}
where $\Omega_{\rm var}$ characterizes how fast the background changes.
Here $\Lambda^{(3)}$ denotes the appropriate estimate in
Eq.~\eqref{eq:model:hierarchical-cutoffs}.
Independent quartic interactions or mixed-field channels may lower
the perturbative cutoff, while matching relations that eliminate
interactions or enforce cancellations in scattering amplitudes
can invalidate the cubic estimates.
In particular, the UV matching in
Sec.~\ref{subsec:model:matching}, which leads to a specific case of our general EFT model, sets the pure-field cubic couplings to zero. Therefore, its cutoff must be assessed from the surviving interactions.
If a gapped mode is integrated out, its gap also bounds the validity
of the resulting one-field EFT, but is not automatically a
strong-coupling scale.

\subsection{Tree-level matching to an explicit UV model}
\label{subsec:model:matching}

The cutoff estimates above depend on which interactions are present in
the EFT. We now determine the Wilson coefficients for the microscopic
model in Eq.~\eqref{eq:model:uv}, keeping terms through second order
in ordinary derivatives and in the fluctuations. Both physical fields
are retained, so the tree-level matching amounts to expressing the UV
action in the clock and phase coordinates of
Eq.~\eqref{eq:model:clock-phase-map}. We match the Lagrangian densities
without integrations by parts or use of the fluctuation equations of
motion. 

It is useful to introduce the background functions
\begin{equation}
 K=v^2+q^2\omega^2,\qquad J=q^2\omega,\qquad
 \mathcal L_0=\frac12K-V(q).
 \label{eq:model:matching-background-functions}
\end{equation}
Substituting $\rho=q(\tau)$ and $\theta=\theta_0(\tau)+\pi$ into
the UV density gives the exact expression
\begin{align}
 \mathcal L_{\rm UV}={}&
 \frac{K(\tau)}2
 \left[(1+\dot\chi)^2-(\boldsymbol\nabla\chi)^2\right]
 -V(q(\tau))
 \nonumber\\
 &+J(\tau)\left[(1+\dot\chi)\dot\pi
       -\boldsymbol\nabla\chi\cdot\boldsymbol\nabla\pi\right]
 +\frac{q^2(\tau)}2
       \left[\dot\pi^2-(\boldsymbol\nabla\pi)^2\right].
 \label{eq:model:uv-clock-density}
\end{align}
The coefficient functions must also be expanded when truncating in
field order. Writing
$\mathcal L=\mathcal L^{(0)}+\mathcal L^{(1)}+
\mathcal L^{(2)}+\mathcal O((\chi,\pi)^3)$, one obtains
\begin{align}
 \mathcal L_{\rm UV}^{(0)}={}&\mathcal L_0,
 \nonumber\\
 \mathcal L_{\rm UV}^{(1)}={}&
 \dot{\mathcal L}_0\chi+K\dot\chi+J\dot\pi,
 \label{eq:model:uv-linear-matching}\\
 \mathcal L_{\rm UV}^{(2)}={}&
 \frac K2\left[\dot\chi^2-(\boldsymbol\nabla\chi)^2\right]
 +J\left[\dot\chi\dot\pi
       -\boldsymbol\nabla\chi\cdot\boldsymbol\nabla\pi\right]
 \nonumber\\
 &+\frac{q^2}2\left[\dot\pi^2-(\boldsymbol\nabla\pi)^2\right]
 +\dot K\chi\dot\chi+\dot J\chi\dot\pi
 +\frac12\ddot{\mathcal L}_0\chi^2,
 \label{eq:model:uv-quadratic-matching}
\end{align}
where the tadpole term $\mathcal L_{\rm UV}^{(1)}$ automatically vanishes (up to a boundary term) under the background field equations of motion.
Here and below, coefficients in a field expansion are evaluated at
$t$. In particular, the last three terms in
Eq.~\eqref{eq:model:uv-quadratic-matching} are part of the quadratic
density even though they contain fewer than two derivatives on the
fluctuations.

On the EFT side, the required truncation is
$c_0+\mathcal L_{[1]}+\mathcal L_{[2]}$ from
Sec.~\ref{subsec:model:derivative-expansion}. Using \eqref{eq:model:eft-linear-matching} and \eqref{eq:model:quadratic-field-expansion} and equating the coefficients of these local monomials fixes the Wilson
functions to 
\begin{align}
 c_0(\tau)&=\frac12K(\tau)-V(q(\tau)),
 \nonumber\\
 a_1(\tau)=b_1(\tau)&=K(\tau),\qquad
 a_2(\tau)=b_2(\tau)=J(\tau),
 \nonumber\\
 b_3(\tau)&=q^2(\tau),\qquad b_4(\tau)=-q^2(\tau),
 \nonumber\\
 g_1(\tau)=g_2(\tau)&=g_3(\tau)=g_4(\tau)=0.
 \label{eq:model:tree-matched-coefficients}
\end{align}
The coefficients of $\chi\dot\chi$, $\chi\dot\pi$, and $\chi^2$
then agree by differentiation of the same functions. Thus the matching
holds at each field order,
\begin{equation}
 \mathcal L_{\rm EFT}^{(n)}=\mathcal L_{\rm UV}^{(n)},
 \qquad n=0,1,2,
 \label{eq:model:tree-density-equality}
\end{equation}
without imposing the background equations. Matching the zeroth and
linear densities also fixes the affine part of $c_0$ and the constant
parts of $g_r$, which the quadratic comparison alone would leave
undetermined in this truncation.

\subsection{Local adiabatic dynamics and dispersion relations}
\label{subsec:model:local-modes}

We now study the local quadratic dynamics of the matched EFT using an
adiabatic expansion about an exact time-dependent background. The
background equations are imposed before making this approximation.
In particular,
\begin{equation}
 \ddot q-q\omega^2+V'(q)=0,
 \qquad
 \dot J=\frac{d}{dt}(q^2\omega)
       =2qv\omega+q^2\dot\omega=0,
 \qquad v=\dot q.
 \label{eq:model:adiabatic-background-equations}
\end{equation}
Adiabaticity will refer to the evolution of the canonically normalized
fluctuation operator and its modes.

Our starting point is Eq.~\eqref{eq:model:uv-quadratic-matching}, with
the Wilson functions fixed by
Eq.~\eqref{eq:model:tree-matched-coefficients}:
\begin{align}
 \mathcal L_{\rm matched}^{(2)}={}&
 \frac K2\partial_\mu\chi\partial^\mu\chi
 +J\partial_\mu\chi\partial^\mu\pi
 +\frac{q^2}{2}\partial_\mu\pi\partial^\mu\pi
% \nonumber\\&
 +\dot K\chi\dot\chi+\dot J\chi\dot\pi
 +\frac12\ddot{\mathcal L}_0\chi^2,
 \label{eq:model:local-matched-starting-density}
\end{align}
where $K=v^2+q^2\omega^2$, $J=q^2\omega$, and
$\mathcal L_0=K/2-V(q)$. The coefficient derivatives are
\begin{align}
 \dot K={}&2v\dot v+2qv\omega^2+2q^2\omega\dot\omega,
 \qquad
 \dot J=2qv\omega+q^2\dot\omega,
 \nonumber\\
 \ddot{\mathcal L}_0={}&
 v^2\bigl[\omega^2-V''(q)\bigr]
 +\dot v^2+v\ddot v
 +\bigl[q\omega^2-V'(q)\bigr]\dot v
% \nonumber\\&
 +4qv\omega\dot\omega
 +q^2\bigl(\dot\omega^2+\omega\ddot\omega\bigr).
 \label{eq:model:expanded-background-coefficients}
\end{align}
On the exact background, these expressions satisfy
\begin{equation}
 \dot J=0,
 \qquad \dot{\mathcal L}_0=\dot K,
 \qquad \ddot{\mathcal L}_0=\ddot K.
 \label{eq:model:on-shell-coefficient-identities}
\end{equation}
Consequently,
\begin{equation}
 \dot K\chi\dot\chi
 +\frac12\ddot{\mathcal L}_0\chi^2
 =\frac12\frac{d}{dt}\bigl(\dot K\chi^2\bigr).
 \label{eq:model:quadratic-boundary-term}
\end{equation}
This is a boundary term, but the remaining kinetic coefficients are
still time dependent. Their derivatives must be included when changing
to canonically normalized variables.

On the clock patch $q>0$, $v\neq0$, introduce the linear variables
\begin{equation}
 r=v\chi,
 \qquad
 s=q(\pi+\omega\chi).
 \label{eq:model:canonical-fluctuations}
\end{equation}
These are the radial and tangential Cartesian fluctuations in a basis
rotating with the background. Keeping the time dependence of this
transformation and using the exact background equations gives, up to
a total derivative,
\begin{align}
 \mathcal L_{\rm can}^{(2)}={}&
 \frac12\partial_\mu r\partial^\mu r
 +\frac12\partial_\mu s\partial^\mu s
 +\omega(r\dot s-s\dot r)
 -\frac12m^2r^2-\frac12m_\theta^2s^2,
 \label{eq:model:canonical-quadratic-density}
\\
 m^2\equiv{}&V''(q)-\omega^2,
 \qquad
 m_\theta^2\equiv\frac{V'(q)}q-\omega^2
                 =-\frac{\ddot q}{q}.
 \label{eq:model:canonical-mass-coefficients}
\end{align}
The coefficient $m_\theta^2$ is not an explicit breaking of the internal
symmetry or, by itself, a physical mode gap. The exact equations are
\begin{align}
 (\Box+m^2)r-2\omega\dot s-\dot\omega s&=0,
 \nonumber\\
 (\Box+m_\theta^2)s+2\omega\dot r+\dot\omega r&=0,
 \qquad \Box=\partial_t^2-\boldsymbol\nabla^2.
 \label{eq:model:exact-canonical-equations}
\end{align}

For a stable oscillatory branch, an adiabatic solution has the form
\begin{equation}
 \begin{pmatrix}r_{\mathbf k}(t)\\s_{\mathbf k}(t)\end{pmatrix}
 =\mathbf a_\alpha(t,k)
 \exp\!\left[-i\int_{t_*}^{t}E_\alpha(t',k)\,dt'\right],
 \qquad \alpha=\pm,
 \label{eq:model:adiabatic-mode-ansatz}
\end{equation}
where the amplitude and instantaneous polarization evolve slowly
enough for their derivative corrections to be controlled. A local
constant-coefficient approximation requires an interval
\begin{equation}
 E_\alpha^{-1}\ll\Delta t\ll\Omega_{\rm var}^{-1}.
 \label{eq:model:local-adiabatic-ordering}
\end{equation}
Here $\Omega_{\rm var}$ characterizes the relevant variation rates of
the canonical coefficients and mode polarizations, rather than the
angular velocity $\omega$ itself. This ordering is shorthand for
mode-dependent bounds: frequency derivatives such as
$|\dot E_\alpha|/E_\alpha^2$ must be small, higher derivative corrections
must be controlled, and transitions between instantaneous modes must
be suppressed. The explicit $\dot\omega$ terms in
Eq.~\eqref{eq:model:exact-canonical-equations} must also be subleading
at the accuracy claimed. A large frequency alone need not suppress
mixing between nearly degenerate modes.

At leading adiabatic order, we evaluate the coefficients of the
canonical action at $t_*$ and hold these values constant:
\begin{equation}
 C(t)\longmapsto C(t_*),
 \qquad C\in\{\omega,m^2,m_\theta^2\}.
 \label{eq:model:background-freezing}
\end{equation}
The values on the right-hand side are calculated from the exact
background. In particular, $m_\theta^2(t_*)=-\ddot q(t_*)/q(t_*)$
is retained at this stage. We suppress
stars on local coefficient values below.

For local modes proportional to
$e^{-iE(t-t_*)+i\mathbf k\cdot\mathbf x}$, the general leading-order
characteristic equation is
\begin{equation}
 (E^2-k^2-m^2)(E^2-k^2-m_\theta^2)-4\omega^2E^2=0,
 \qquad k=|\mathbf k|.
 \label{eq:model:general-local-characteristic-equation}
\end{equation}
Thus an acoustic branch is not obtained by coefficient freezing alone.
To recover the simpler expressions below, we additionally restrict
attention to modes for which the effect of $m_\theta^2$ is negligible,
as well as the nonadiabatic corrections already specified. For the
stable small-momentum acoustic branch, $|m_\theta^2|\ll k^2$ is a
sufficient condition on this mass coefficient. Smallness relative to
the heavy scale alone would not justify neglecting it in the light
branch. If this additional approximation fails,
Eq.~\eqref{eq:model:general-local-characteristic-equation}, or the full
time-dependent equations, must be used.

To express this local problem in the clock and phase variables, define
\emph{local amplitudes} by the constant transformation
\begin{equation}
 r=v_*\widehat\chi,
 \qquad
 s=q_*(\widehat\pi+\omega_*\widehat\chi).
 \label{eq:model:local-clock-amplitudes}
\end{equation}
They coincide with the original fields at $t=t_*$, but their evolution
in the local model must be distinguished from the exact
time-dependent transformation in
Eq.~\eqref{eq:model:canonical-fluctuations}. With $m_\theta^2$
neglected, a boundary-equivalent form of the local density is
\begin{align}
 \mathcal L_{\rm loc}^{(2)}={}&
 \frac{v^2+q^2\omega^2}{2}
      \partial_\mu\widehat\chi\partial^\mu\widehat\chi
 +q^2\omega\,
      \partial_\mu\widehat\chi\partial^\mu\widehat\pi
 +\frac{q^2}{2}
      \partial_\mu\widehat\pi\partial^\mu\widehat\pi
+2qv\omega^2\widehat\chi\dot{\widehat\chi}
 +2qv\omega\widehat\chi\dot{\widehat\pi}
 -\frac12v^2m^2\widehat\chi^2.
 \label{eq:model:frozen-chi-pi-density}
\end{align}
All coefficients in this local density are constant. The term
$2qv\omega^2\widehat\chi\dot{\widehat\chi}$ is a total derivative
and may be omitted. The first-order mixing follows from the canonical
term $\omega(r\dot s-s\dot r)$; it is not a nonzero approximation to
the exactly vanishing quantity $\dot J$. Varying the density gives
\begin{align}
 K\Box\widehat\chi+J\Box\widehat\pi
 -2qv\omega\dot{\widehat\pi}+v^2m^2\widehat\chi&=0,
 \nonumber\\
 J\Box\widehat\chi+q^2\Box\widehat\pi
 +2qv\omega\dot{\widehat\chi}&=0.
 \label{eq:model:frozen-chi-pi-equations}
\end{align}
The local Fourier kernel is therefore
\begin{equation}
 \begin{pmatrix}
 K(k^2-E^2)+v^2m^2
   &J(k^2-E^2)+2iqv\omega E\\
 J(k^2-E^2)-2iqv\omega E
   &q^2(k^2-E^2)
 \end{pmatrix}
 \begin{pmatrix}\widehat\chi_{\mathbf k}\\
                 \widehat\pi_{\mathbf k}\end{pmatrix}=0.
 \label{eq:model:local-mode-kernel}
\end{equation}
Using $Kq^2-J^2=q^2v^2$, its determinant reduces to
\begin{equation}
 q^2v^2\left[
 (E^2-k^2)(E^2-k^2-m^2)-4\omega^2E^2
 \right]=0.
 \label{eq:model:local-characteristic-equation}
\end{equation}
Defining
\begin{equation}
 M^2\equiv m^2+4\omega^2=V''(q)+3\omega^2,
 \label{eq:model:local-gap}
\end{equation}
we obtain the two local dispersion branches
\begin{equation}
 E_\pm^2(k)=k^2+\frac{M^2}{2}
       \pm\frac12\sqrt{M^4+16\omega^2k^2}.
 \label{eq:model:local-dispersion-relations}
\end{equation}
These are instantaneous frequencies in the rotating canonical basis;
they are not generally conserved laboratory-frame energies. As a
check, for an exact circular background, $q$ and $\omega$ are constant
and $V'(q)=q\omega^2$, so $m_\theta^2=0$ and this dispersion is exact
in the regular variables $r,s$. That limit lies outside the
$v\neq0$ clock chart and has a different symmetry-breaking pattern.

For $m^2>0$, the leading local theory has two stable branches, with
$E_-^2(0)=0$ and $E_+^2(0)=M^2$. At $k=0$, its zero-frequency
solution has $\widehat\chi_{\mathbf k}=0$ and an arbitrary constant
phase amplitude. At finite momentum the eigenmodes are generally
mixtures of $\widehat\chi$ and $\widehat\pi$. Their small-momentum
expansions are
\begin{align}
 E_-^2(k)&=c_s^2k^2
       +\frac{(1-c_s^2)^2}{M^2}k^4
       +\mathcal O(k^6/M^4),
 \nonumber\\
 E_+^2(k)&=M^2+(2-c_s^2)k^2
       -\frac{(1-c_s^2)^2}{M^2}k^4
       +\mathcal O(k^6/M^4),
 \nonumber\\
 c_s^2&\equiv\frac{m^2}{M^2}
       =\frac{V''(q)-\omega^2}{V''(q)+3\omega^2}.
 \label{eq:model:local-small-momentum}
\end{align}
Thus $0<c_s^2\leq1$ in the stable acoustic regime. Application to a
rolling solution requires a nonempty momentum range satisfying the
adiabatic conditions for the light branch itself. In particular, an
acoustic WKB regime requires
\begin{equation}
 \Omega_{\rm var}\ll E_-\simeq c_s k\ll M,
 \qquad k\ll M,
 \qquad
 \frac{(1-c_s^2)^2k^2}{M^2}\ll c_s^2,
 \label{eq:model:light-adiabatic-window}
\end{equation}
together with the stated bound on $m_\theta^2$ and control of mode
mixing and higher derivatives. The last inequality ensures that the
$k^2$ term dominates the $k^4$ correction; it is relevant when $c_s$
is small. The formal $k\to0$ limit of the local dispersion need not
lie in this window for a time-dependent background.

The distinction between a low-energy EFT and a WKB approximation for
its light solutions can also be seen directly. Restore the time
dependence of all coefficients and define the linear polar
fluctuations $\sigma=v\chi$ and $\varphi=\pi+\omega\chi$.
The exact quadratic action is, up to a total derivative,
\begin{equation}
 \mathcal L_{\rm polar}^{(2)}=
 \frac12(\partial\sigma)^2-\frac12m^2\sigma^2
 +\frac{q^2}{2}(\partial\varphi)^2
 +2q\omega\sigma\dot\varphi.
 \label{eq:model:polar-quadratic-density}
\end{equation}
For $m^2>0$, if the derivative expansion of $(\Box+m^2)^{-1}$ is
controlled and independent heavy excitations are excluded, the radial
equation gives
\begin{equation}
 (\Box+m^2)\sigma=2q\omega\dot\varphi,
 \qquad
 \sigma\simeq\frac{2q\omega}{m^2}\dot\varphi.
 \label{eq:model:adiabatic-radial-elimination}
\end{equation}
A sufficient regime for this local expansion has frequencies,
momenta, and coefficient-variation scales well below $m$, with the
corresponding higher-derivative bounds. Substitution yields
\begin{equation}
 \mathcal L_{\rm light}^{(2)}\simeq
 \frac{q^2(t)}{2c_s^2(t)}
 \left[\dot\varphi^2-c_s^2(t)(\boldsymbol\nabla\varphi)^2\right],
 \label{eq:model:adiabatic-light-action}
\end{equation}
where $c_s^2(t)$ has the instantaneous value in
Eq.~\eqref{eq:model:local-small-momentum}. With $z=q/c_s$ and
$u=z\varphi$, its mode equation is
\begin{equation}
 \ddot u_{\mathbf k}
 +\left[c_s^2(t)k^2-\frac{\ddot z}{z}\right]
 u_{\mathbf k}=0,
 \label{eq:model:canonical-light-equation}
\end{equation}
up to the corrections omitted in the radial derivative expansion.
The acoustic WKB approximation additionally requires
\begin{equation}
 \left|\frac{\ddot z}{z}\right|\ll c_s^2k^2,
 \qquad
 \frac{|\dot c_s|}{c_s^2k}\ll1,
 \label{eq:model:light-wkb-conditions}
\end{equation}
as well as control of higher time derivatives. The time-dependent
light-field EFT can therefore remain applicable even when an
oscillatory WKB description of its solutions fails.

The other parameter regimes of
Eq.~\eqref{eq:model:local-dispersion-relations} retain their algebraic
interpretation within the local theory. If $m^2<0$ while $M^2>0$,
the lower branch is unstable for $0<k^2<-m^2$; if $M^2<0$, a
homogeneous mode is already unstable. Inferring growth on a rolling
background additionally requires that the omitted corrections be
small and that the local operator vary slowly over the growth time.
At $m^2=0$ with $\omega\neq0$, the leading light-mode dispersion is
\begin{equation}
 E_-^2(k)=\frac{k^4}{4\omega^2}
              +\mathcal O(k^6/\omega^4).
 \label{eq:model:local-quadratic-dispersion}
\end{equation}
The $k^2$ term has then vanished, so the low-energy counting becomes
$E\sim k^2/|\omega|$ rather than $E\sim k$. The expansion leading
to Eq.~\eqref{eq:model:adiabatic-light-action} cannot be used at
$m^2=0$. For a rolling background, the quartic dispersion applies
only where the neglected terms remain small at this lower frequency;
the adiabatic hierarchy must be checked again.

At $k\gg M$ in the stable regime described by
Eq.~\eqref{eq:model:local-dispersion-relations}, both local branches
satisfy
\begin{equation}
 E_\pm(k)=k\pm|\omega|+\mathcal O(M^2/k),
 \qquad \frac{E_\pm(k)}{k}\longrightarrow1.
 \label{eq:model:local-high-momentum}
\end{equation}
More generally, the exact canonical action has the Minkowski
principal kinetic operator, independently of whether $m_\theta^2$
can be neglected. In the parameter regime considered above,
temporal and spatial derivatives therefore have the same parametric
size in the two-field window
\begin{equation}
 \max(\Omega_{\rm var},M)\ll E\simeq k\ll\Lambda_{\rm EFT},
 \label{eq:model:two-field-dispersion-window}
\end{equation}
whenever this window exists. For derivative counting in the original
$\chi,\pi$ variables, the time dependence of the transformation in
Eq.~\eqref{eq:model:canonical-fluctuations} must also be slow on the
scale $E^{-1}$, and the clock chart must remain nonsingular.
Here $\Lambda_{\rm EFT}$ is the cutoff set by the surviving
interactions discussed in Sec.~\ref{subsec:model:cutoff}.
This is the regime relevant to the common time and space derivative
counting used in Sec.~\ref{subsec:model:derivative-expansion}.

The construction keeps two physical fields after the boost IHC, and
tree-level matching fixes their exact quadratic kinetic and mixing
terms. An acoustic branch and a gapped branch provide a controlled
local description only when the additional hierarchies above are
satisfied. Their existence must be checked for the chosen rolling
solution. For example, differentiating the background equations gives
$\ddot v+[V''(q)+3\omega^2]v=0$, so small radial oscillations near a
stable circular orbit generally vary on the scale $M$; small amplitude
alone does not establish a slow derivative expansion. When the
required hierarchy is absent, the time-dependent fluctuation
equations, or a Floquet analysis for periodic coefficients, must be
used to determine the light-mode dynamics and stability.

\section{Superfluid and inflationary limits of the EFT}
\label{sec:reductions}

The theory constructed in Sec.~\ref{sec:model:clock-phase} contains an independent clock
$\tau=t+\chi$ and an internal phase $\pi$. We now identify the choices
of operators and coefficients that reproduce two familiar effective
theories. An action that no longer depends on the independent clock
can describe a relativistic superfluid when the phase has a finite
timelike gradient. An action containing only the clock, coupled to
dynamical gravity, has the building blocks of the EFT of inflation.
The comparison concerns the complete local operator expansion,
before a derivative truncation or the microscopic matching
of Sec.~\ref{sec:model:clock-phase}. 

After solving the clock inverse Higgs constraint, the first covariant
derivatives are
\begin{equation}
 \mathcal{D}_i\tau=0,\qquad
 \mathcal{D}_0\tau=\sqrt{g^{\mu\nu}\partial_\mu\tau\partial_\nu\tau}>0,
 \qquad \mathcal{D}_0\pi,\qquad \mathcal{D}_i\pi.
 \label{eq:4invariants}
\end{equation} The timelike basis vector
is $E_0{}^\mu=\partial^\mu\tau/(D_0\tau)$, so the decomposition of a
phase gradient into $\mathcal{D}_0\pi$ and $\mathcal{D}_i\pi$ depends on the clock.
 For a spacetime scalar $f$, the second spacetime covariant
derivative $\nabla_\mu\partial_\nu f$ can be projected along
$E_a{}^\mu$ and $E_b{}^\nu$. The resulting components are
related to the coset derivatives $\mathcal D_a(\mathcal D_b f)$
and the boost covariants $\kappa_{ai}$ by 
\begin{equation}
 \begin{aligned}
 E_a{}^\mu E_0{}^\nu\nabla_\mu\partial_\nu f
 &=
 \mathcal D_a(\mathcal D_0 f)
 +\delta^{ij}\kappa_{ai}\mathcal D_j f,
 \\
 E_a{}^\mu E_i{}^\nu\nabla_\mu\partial_\nu f
 &=
 \mathcal D_a(\mathcal D_i f)
 +\kappa_{ai}\mathcal D_0 f.
 \end{aligned}
 \label{eq:4full-derivative}
\end{equation}
Here $\nabla_\mu$ is the Levi--Civita derivative.
The terms involving
$\kappa_{ai}=E_a{}^\mu\omega_{K\mu i}$
supply the boost components of the Lorentz connection needed
to reconstruct the spacetime Hessian.
These identities relate the coset building blocks to the
geometric quantities used below, where we compare local,
strictly invariant operators.

\subsection{Reduction to the superfluid EFT}
\label{sec:4superfluid}

A superfluid has one phase field, whose background gradient itself
specifies a preferred time direction. To obtain this description from
the clock--phase theory, we require the action to be independent
of $\tau$ at fixed phase and metric. Such an action satisfies
\begin{equation}
 \left.\frac{\delta S}{\delta\tau(x)}\right|_{\pi,g}\equiv0.
 \label{eq:4clockindependent}
\end{equation}
This condition holds for arbitrary field configurations.
Setting $\chi=0$ only imposes $\tau=t$ and does not establish
clock independence. For a general metric, the covariant
derivatives in this gauge are
\begin{equation}
 \left.\mathcal D_0\tau\right|_{\tau=t}
 =\sqrt{g^{00}},
 \qquad
 \left.\mathcal D_0\pi\right|_{\tau=t}
 =\frac{g^{0\mu}\partial_\mu\pi}{\sqrt{g^{00}}}.
 \label{eq:4unitary-clock-components}
\end{equation}
The action can therefore still depend on the clock through
its normalization, the decomposition of the phase gradient,
and coefficient functions evaluated at $\tau=t$.

Consider first the part of the action containing only first
derivatives,
\begin{equation}
 S_{\rm first}=\int d^4x\,e\,
 F\!\left(\tau,\mathcal{D}_0\tau,\mathcal{D}_0\pi,
               \delta^{ij}\mathcal{D}_i\pi \mathcal{D}_j\pi\right).
 \label{eq:4first-action}
\end{equation}
Clock independence removes the separate dependence on $\tau$ and
$\mathcal{D}_0\tau$. It also constrains the last two arguments. A change of
the clock gradient changes the timelike vector $E_0{}^\mu$ and hence
mixes the temporal and spatial components of the same phase
gradient. At a point, this change is a Lorentz boost of the
orthonormal basis. The restricted action must be independent of
that choice of basis. Since $\partial_\mu\pi$ is the only available
vector at this derivative order, its components can enter only
through their Lorentz contraction,
\begin{equation}
 (\mathcal{D}_0\pi)^2-\delta^{ij}\mathcal{D}_i\pi \mathcal{D}_j\pi
 =g^{\mu\nu}\partial_\mu\pi\partial_\nu\pi.
 \label{eq:4clockcancel}
\end{equation}
For example, under an infinitesimal change of the timelike basis
vector, the variations can be written as
$\delta(\mathcal{D}_0\pi)=\lambda^i\mathcal{D}_i\pi$ and
$\delta(\mathcal{D}_i\pi)=\lambda_i\mathcal{D}_0\pi$. Invariance of $F$ then gives 
\begin{equation}
 \frac{\partial F}{\partial(\mathcal{D}_0\pi)}
 +2\mathcal{D}_0\pi\,
 \frac{\partial F}{\partial[\delta^{ij}\mathcal{D}_i\pi \mathcal{D}_j\pi]}=0.
 \label{eq:4boost-condition}
\end{equation}
Its local solution is an arbitrary function of the combination in
Eq.~\eqref{eq:4clockcancel}. Thus the first-derivative action reduces
to
\begin{equation}
 S_{0,\rm LO}=\int d^4x\,e\,
 P\!\left((\mathcal{D}_0\pi)^2-\delta^{ij}\mathcal{D}_i\pi \mathcal{D}_j\pi\right)=\int d^4x\,e\,
P\!\left(g^{\mu\nu}\partial_\mu\pi\partial_\nu\pi\right).
 \label{eq:4phase-leading}
\end{equation}
Equation~\eqref{eq:4phase-leading} determines the invariant
form of the phase action. A superfluid state is specified
by choosing a background with a nonzero timelike phase
gradient. For this expansion, we denote the full phase
appearing in Eq.~\eqref{eq:4phase-leading} by $\psi$ and
use $\pi$ for its fluctuation. On Minkowski spacetime,
we choose the homogeneous background
\begin{equation}
 \psi=\mu\,t+\pi,
 \qquad \mu>0,
 \label{eq:4superfluid-background}
\end{equation}
where $\mu$ is the constant chemical potential. The
leading action is therefore
\begin{equation}
 S_{\rm sf,LO}
 =\int d^4x\,e\,
 P\!\left(g^{\mu\nu}
   \partial_\mu\psi\,\partial_\nu\psi\right).
 \label{eq:4superfluid-leading}
\end{equation}
On the Minkowski background, the argument of $P$ becomes
$(\mu+\dot\pi)^2-\delta^{ij}\partial_i\pi\partial_j\pi$. On a stable timelike branch,
this is the leading EFT of a zero-temperature relativistic
superfluid \cite{Delacretaz:2014oxa}.
 The same reduction extends to higher derivative orders. Clock
independence must now be imposed on the complete covariant operators,
including the connection terms that enter when the phase covariant
derivatives are differentiated. The resulting operators can be
written entirely as covariant contractions of phase derivatives,
with no dependence on $\tau$ or its derivatives. Curvature tensors
may also appear when the metric is general. The superfluid coset
gives the same operators after its inverse Higgs constraints express
the boost Goldstones in terms of the phase gradient. The two
constructions therefore describe the same local derivative
expansion, provided the same geometric terms are included in both.
Once the phase is expanded about a timelike background, its gradient
determines the local chemical potential and superfluid velocity,
while higher derivatives describe their variation in spacetime.

\subsection{The EFT of single-field inflation and its cutoff}
\label{sec:4inflationintro}
Now, we introduce the EFT of inflation, and in the next subsection, we show how our model from Sec.~\ref{sec:model:clock-phase} reduces to it.
The EFT of single-field inflation describes fluctuations about an expanding
background with a single physical clock
\cite{Cheung:2007st}. We consider the spatially flat
background 
\begin{equation}
 ds^2=dt^2-a^2(t)dx^i dx^i,\qquad
 H(t)=\frac{\dot a(t)}{a(t)},\qquad
 \epsilon=-\frac{\dot H}{H^2}\ll1,
 \label{eq:4frw}
\end{equation}
where $a(t)$ is the scale factor, $H(t)$ is the Hubble parameter, and
$\epsilon$ measures its fractional change during one Hubble time.
Unlike the external metric used in Sec.~\ref{sec:model:clock-phase},
the metric is now dynamical. In clock-unitary gauge, $\tau=t$, the
scalar fluctuation is encoded in the metric. The residual coordinate
transformations are time-dependent spatial diffeomorphisms.

The invariant action can depend on $g^{00}$ and on the geometry of the
constant-time slices. With our metric signature, their future-directed
unit normal and extrinsic curvature are 
\begin{equation}
 n_\mu=\frac{\delta_\mu^0}{\sqrt{g^{00}}},\qquad
 K_{\mu\nu}=h_\mu{}^\rho h_\nu{}^\sigma
             \nabla_\rho n_\sigma,
 \label{eq:4geometry}
\end{equation}
where $h_{\mu\nu}=g_{\mu\nu}-n_\mu n_\nu.$ On the background,
$K_{\mu\nu}=Hh_{\mu\nu}$ and $K^\mu{}_{\mu}=3H$. We therefore define
\begin{equation}
 \delta g^{00}=g^{00}-1,\qquad
 \delta K_{\mu\nu}=K_{\mu\nu}-H(t)h_{\mu\nu},\qquad
 \delta K=g^{\mu\nu}\delta K_{\mu\nu}.
 \label{eq:4subtractions}
\end{equation}
These quantities vanish on the homogeneous background and organize
the action by fluctuation order.

A commonly used set of terms is
\begin{align}
 S_{\rm inf}^{\rm UG}=\int d^4x\,e\,\bigg[&
 -\frac{M_{\rm Pl}^2}{2}R+c(t)g^{00}-\mathcal U(t)
 +\frac{M_2^4(t)}{2}(\delta g^{00})^2
 -\frac{M_3^4(t)}{6}(\delta g^{00})^3
 \nonumber\\
 &+\frac{\bar M_1^3(t)}{2}\delta g^{00}\delta K
 -\frac{\bar M_2^2(t)}{2}(\delta K)^2
 -\frac{\bar M_3^2(t)}{2}
       \delta K^\mu{}_{\nu}\delta K^\nu{}_{\mu}
 +\cdots\bigg].
 \label{eq:4infUG}
\end{align}
Here $M_{\rm Pl}$ is the reduced Planck mass. The functions $c$,
$\mathcal U$, $M_2^4$, and $M_3^4$ have mass dimension four;
$\bar M_1^3$ has dimension three, and $\bar M_2^2$ and $\bar M_3^2$
have dimension two. The powers in their names specify dimensions
and do not impose positivity. Equation~\eqref{eq:4infUG} defines
their sign convention. The curvature convention is
$[\nabla_\mu,\nabla_\nu]w^\rho
=R^\rho{}_{\sigma\mu\nu}w^\sigma$ for any vector $w^\rho$, with
$R=g^{\mu\nu}R^\rho{}_{\mu\rho\nu}$; this gives the displayed
Einstein--Hilbert sign for the $(+---)$ metric. The omitted terms
include further powers and covariant derivatives of these building
blocks, as well as independent spacetime-curvature operators.

We work with a metric variable for which the
Einstein--Hilbert coefficient is constant. Starting from
a time-dependent coefficient of $R$, this choice requires
a metric redefinition that is nonsingular in the region
considered; the induced terms are included in the other
Wilson coefficients. The background quantities $a$ and
$H$ refer to this metric.

After this choice, the background and linear contributions
of the remaining operators are absorbed into $c(t)$ and
$\mathcal U(t)$ by exact integrations by parts. Derivatives
of coefficient functions generated in this step are
included before any slow-variation approximation.
The remaining operators then begin at quadratic order
in perturbations, and the background Einstein equations fix
\begin{equation}
 c(t)=-M_{\rm Pl}^2\dot H(t),\qquad
 \mathcal U(t)=M_{\rm Pl}^2\bigl[3H^2(t)+\dot H(t)\bigr].
 \label{eq:4tadpoles}
\end{equation}
These relations cancel the tadpoles about the chosen expansion
history. The remaining Wilson coefficients determine the dynamics
of fluctuations and are not fixed by $H(t)$.

St\"uckelberg restoration replaces t by $\tau=t+\chi$ in every
coefficient function and preferred-time tensor. The inflationary
Goldstone is therefore $\chi$ in our notation; $\pi$ continues to
denote the internal phase. In particular,
\begin{equation}
 \delta g^{00}\longrightarrow
 (\mathcal D_0\tau)^2-1
 =2\dot\chi+\dot\chi^2
   -\frac{(\boldsymbol\nabla\chi)^2}{a^2}
 \label{eq:4frw-restoration}
\end{equation}
on the fixed FRW metric. The spatial derivatives here and below are
comoving Cartesian derivatives.

For local energies large compared with the expansion and
coefficient-variation rates, metric mixing can be neglected if the
energy is also above its mixing scale. Suppose further that the
extrinsic-curvature and other higher-derivative operators give
subleading contributions at the energies of interest. Expanding
Eq.~\eqref{eq:4infUG} then gives the leading quadratic and cubic
Goldstone terms,
\begin{align}
 S_\chi=\int dt\,d^3x\,a^3\bigg[&
 \frac{c}{c_s^2}\dot\chi^2
 -c\frac{(\boldsymbol\nabla\chi)^2}{a^2}
 +\left(2M_2^4-\frac43M_3^4\right)\dot\chi^3
% \nonumber\\ &
 -2M_2^4\dot\chi
       \frac{(\boldsymbol\nabla\chi)^2}{a^2}
 +\cdots\bigg] \,,
 \label{eq:4goldstone}
\end{align}
with $c_s^2=c/(c+2M_2^4)$. All coefficients in this fluctuation expansion are evaluated at
$t$. The omitted terms include higher field orders and corrections
from coefficient variation, expansion, and metric mixing. The
background conditions in Eq.~\eqref{eq:4tadpoles} are imposed before
making this local approximation. Positive time and spatial kinetic
terms require $c+2M_2^4>0$ and $c>0$. With the normalization used in
Sec.~\ref{subsec:model:cutoff},
\begin{equation}
 \chi_c=f_\chi^2\chi,\qquad
 f_\chi^4=\frac{2c}{c_s^2}=2(c+2M_2^4).
 \label{eq:4clock-normalization}
\end{equation}
Here $c_s$ is the sound speed of the inflationary scalar and is fixed
by the inflationary coefficients, independently of the microscopic
matching in Sec.~\ref{subsec:model:matching}.

For $0<c_s<1$, the interactions generated by the $M_2^4$ operator
give the parametric strong-coupling energy
\cite{Cheung:2007st}
\begin{equation}
 \Lambda_{\rm sc}^{\,4}
 \sim16\pi^2M_2^4\frac{c_s^7}{(1-c_s^2)^2}
 \sim16\pi^2M_{\rm Pl}^2|\dot H|
                  \frac{c_s^5}{1-c_s^2}.
 \label{eq:4cutoff}
\end{equation}
This estimate assumes the linear dispersion
$E\simeq c_s k_{\rm phys}$, where $k_{\rm phys}=|\mathbf k|/a$
is the physical momentum associated with the comoving wavevector
$\mathbf k$. It includes the cubic and quartic interactions of the
$M_2^4$ operator, with numerical factors of order one suppressed.
The sound-speed factors arise from the normalization and phase
space of these modes. They are essential when $c_s\ll1$, outside
the order-one-sound-speed counting of
Sec.~\ref{subsec:model:cutoff}.

A large independent interaction, such as the one controlled by
$M_3^4$, can lower the strong-coupling scale, and additional fields
can enter below it. The physical cutoff $\Lambda_{\rm EFT}$ is
therefore bounded by both perturbative strong coupling and the
thresholds of omitted states. Inflationary predictions require
$H\ll\Lambda_{\rm EFT}$. The formal divergence of
Eq.~\eqref{eq:4cutoff} as $c_s\to1$ only removes the bound from the
$M_2^4$ operator. If higher-derivative terms change the dispersion,
the cutoff must instead be estimated with the corresponding
energy and momentum scaling.

We now relate this single-clock description to the clock--phase
EFT of Sec.~\ref{sec:model:clock-phase}. This requires a choice
of Wilson coefficients for which the action becomes independent
of the internal phase. In the next subsection, we impose this
condition on the covariant action and recover the quadratic
and cubic Goldstone terms in Eq.~\eqref{eq:4goldstone}.
We then explain how the same construction supplies the
higher-derivative operators of the inflationary EFT.

\subsection{Reduction of the clock--phase theory to the EFT of inflation}
\label{sec:4clockinflation}

For the inflationary reduction, we require the action to be
independent of the internal phase at fixed clock and metric:
\begin{equation}
 \left.\frac{\delta S}{\delta\pi(x)}\right|_{\tau,g}\equiv0.
 \label{eq:4phaseindependent}
\end{equation}
This condition holds for arbitrary field configurations, with the
same treatment of boundary terms as in the superfluid reduction.
We impose it on the general covariant EFT of
Sec.~\ref{sec:model:clock-phase}, before the microscopic matching,
and couple the surviving clock sector to dynamical gravity.

For the first-derivative action in
Eq.~\eqref{eq:4first-action}, phase independence removes both
phase arguments:
\begin{equation}
 \frac{\partial F}{\partial(\mathcal D_0\pi)}=0,
 \qquad
 \frac{\partial F}
 {\partial[\delta^{ij}\mathcal D_i\pi\,\mathcal D_j\pi]}=0.
 \label{eq:4phase-first-constraints}
\end{equation}
The remaining function depends only on $\tau$ and
$u\equiv\mathcal D_0\tau$. Including the Einstein--Hilbert term
with the conventions of the preceding subsection gives
\begin{equation}
 S_{\rm C,first}
 =\int d^4x\,e\,
 \left[-\frac{M_{\rm Pl}^2}{2}R+F_{\rm C}(\tau,u)\right],
 \qquad
 u=\sqrt{g^{\mu\nu}\partial_\mu\tau\partial_\nu\tau}>0.
 \label{eq:4clock-first-action}
\end{equation}
On the homogeneous background $\tau=t$, we have $u=1$.
Expanding the clock function about this value, we write
\begin{equation}
 \begin{aligned}
 F_{\rm C}(\tau,u)
 &=\sum_{n=0}^{3}\frac{F_n(\tau)}{n!}(u-1)^n
   +\mathcal O\!\left((u-1)^4\right),
 \\
 F_n(\tau)
 &\equiv
 \left.\frac{\partial^n F_{\rm C}(\tau,u)}{\partial u^n}
 \right|_{u=1}.
 \end{aligned}
 \label{eq:4clock-taylor}
\end{equation}
The functions $F_n$ are the Taylor coefficients of the restricted
clock action.

For this action, the pressure and energy density on the FRW
background are $p(t)=F_0(t)$ and
$\rho(t)=F_1(t)-F_0(t)$. The background Einstein equations
therefore fix
\begin{equation}
 F_1(t)=-2M_{\rm Pl}^2\dot H(t),
 \qquad
 F_0(t)=-M_{\rm Pl}^2
 \bigl[3H^2(t)+2\dot H(t)\bigr].
 \label{eq:4clock-taylor-background}
\end{equation}
The higher Taylor coefficients remain independent.
These background conditions are imposed on the full
time-dependent action before making a slow-variation
approximation, so that the terms linear in fluctuations
cancel in the action.

We now expand the clock fluctuation on the FRW metric in the
regime described in Sec.~\ref{sec:4inflationintro}.
We assume that metric mixing is negligible and that corrections
from coefficient variation and higher-derivative operators are
subleading. With $\tau=t+\chi$, the clock covariant becomes
\begin{equation}
 \begin{aligned}
 u
 &=\sqrt{(1+\dot\chi)^2
       -\frac{(\boldsymbol\nabla\chi)^2}{a^2}}
=1+\dot\chi
   -\frac{(\boldsymbol\nabla\chi)^2}{2a^2}
   +\frac{\dot\chi(\boldsymbol\nabla\chi)^2}{2a^2}
   +\mathcal O(\chi^4),
 \end{aligned}
 \label{eq:4clock-field-expansion}
\end{equation}
where spatial derivatives are with respect to comoving
coordinates, and $\mathcal O(\chi^4)$ denotes fourth and
higher orders in the fluctuation. Substituting into
Eq.~\eqref{eq:4clock-taylor} gives the leading quadratic
and cubic Lagrangians,
\begin{equation}
 \begin{aligned}
 \mathcal L_\chi^{(2)}
 &=\frac{F_2}{2}\dot\chi^2
   -\frac{F_1}{2}
       \frac{(\boldsymbol\nabla\chi)^2}{a^2},
 \\
 \mathcal L_\chi^{(3)}
 &=\frac{F_3}{6}\dot\chi^3
   +\frac{F_1-F_2}{2}\,
       \dot\chi\frac{(\boldsymbol\nabla\chi)^2}{a^2}.
 \end{aligned}
 \label{eq:4clock-direct-goldstone}
\end{equation}
All coefficients in this fluctuation expansion are evaluated
at $t$. Terms generated by expanding $F_n(t+\chi)$ beyond
$F_n(t)$ are included among the slow-variation corrections.

To compare these expressions with the coefficients used in the
preceding subsection, note that $u^2=g^{00}$ in clock-unitary
gauge. Expanding $F_{\rm C}(t,\sqrt{g^{00}})$ about $g^{00}=1$
and comparing with Eq.~\eqref{eq:4infUG} gives
\begin{equation}
 \begin{aligned}
 c&=\frac{F_1}{2},
 \qquad
 \mathcal U&=\frac{F_1}{2}-F_0,
 \qquad 
 M_2^4 =\frac{F_2-F_1}{4}, \qquad M_3^4=\frac{3(F_2-F_1)-F_3}{8}.
 \end{aligned}
 \label{eq:4clock-coefficient-map}
\end{equation}
The background conditions in
Eq.~\eqref{eq:4clock-taylor-background} then reproduce
Eq.~\eqref{eq:4tadpoles}. Using the remaining identifications
in Eq.~\eqref{eq:4clock-direct-goldstone}, the Goldstone
action becomes
\begin{equation}
 \begin{split}
 S_\chi=\int dt\,d^3x\,a^3\bigg\{&
 -M_{\rm Pl}^2\dot H
 \left[\dot\chi^2
       -\frac{(\boldsymbol\nabla\chi)^2}{a^2}\right]
%\\&
 +2M_2^4
 \left[\dot\chi^2+\dot\chi^3
       -\dot\chi\frac{(\boldsymbol\nabla\chi)^2}{a^2}\right]
 -\frac{4}{3}M_3^4\dot\chi^3
 +\cdots\bigg\}.
 \end{split}
 \label{eq:4clock-inflation-goldstone}
\end{equation}
Together with the Einstein--Hilbert term in
Eq.~\eqref{eq:4clock-first-action}, this reproduces
Eq.~(28) of Ref.~\cite{Cheung:2007st},
with the inflationary Goldstone of that reference identified
with $\chi$ and the gravitational sign translated to our
$(+---)$ convention. The omitted terms include higher field
orders and the corrections excluded in taking the decoupling
and slow-variation limits. In particular, the same combination
$F_2-F_1$ determines both the change in the time kinetic term
relative to the spatial kinetic term and the coefficient of
$\dot\chi(\boldsymbol\nabla\chi)^2$.

The construction also extends to higher orders. Higher powers
of $u-1$ supply the higher powers of $\delta g^{00}$ and their
Goldstone interactions. Operators with more derivatives are
obtained from the remaining phase-independent covariants.
The clock fixes the unit normal
$n_\mu=\partial_\mu\tau/u$ to the constant-$\tau$ hypersurfaces.
By Eq.~\eqref{eq:4full-derivative}, $\kappa_{ij}$ gives the
spatial components of their extrinsic curvature, while
$\kappa_{0i}$ describes the acceleration of the normal.
Products and covariant derivatives of these quantities,
together with independent curvature operators, give the
extrinsic-curvature and higher-derivative terms of the
inflationary action. Conversely, restoring $\tau$ in a local
unitary-gauge inflationary operator expresses it in terms of
the same clock and geometric quantities. Thus, with the
complete local operator expansion and the same treatment
of boundary terms, the phase-independent clock theory
reproduces the EFT of inflation beyond the orders displayed
above.

\section{Conformal extension of the clock–phase EFT}
\label{sec:conformal}

\subsection{The model and its symmetry-breaking background}
\label{subsec:conf:background}

The preceding sections developed the clock--phase EFT and its
reductions to the EFT of superfluids and inflation. We now extend
the construction to the case with an initial scale-invariant or conformal symmetry model (\eg, having a scalar potential with only quartic couplings) and examine whether the
additional broken generators require an independent scalar excitation.

Consider a complex scalar with a quartic potential,
\begin{equation}
 \Phi=\frac{\rho}{\sqrt2}e^{i\theta},
 \qquad \qquad
 \mathcal L_{\rm UV}
 =\frac12\partial_\mu\rho\,\partial^\mu\rho
  +\frac12\rho^2\partial_\mu\theta\,\partial^\mu\theta
  -\frac{\lambda}{4}\rho^4.
 \label{eq:conf:model}
\end{equation}
In four-dimensional Minkowski spacetime, this theory has classical
$\operatorname{SO}(4,2)\times U(1)$ symmetry.~\footnote{At quantum level, the classical scale invariance is broken by the running of the coupling $\lambda$. This effect is small for a weak coupling and will be ignored here.} 
Using the same notation of Sec.~\ref{subsec:model:background}, the background equations are
\begin{equation}
 \ddot q-q\omega^2+V'(q)=0,\qquad
 \frac{d}{dt}(q^2\omega)=0,
 \label{eq:conf:background-eom}
\end{equation}
but here $V(\rho)=\frac{\lambda}{4}\rho^4$.
We consider a branch with $v = \dot{\rho}\neq0$ and the spatial translations and rotations remain unbroken. Denoting boosts by $K_i=J_{0i}$, dilatation by $D$, and special conformal generators by
$C_a$, the breaking pattern is $SO(4,2) \times U(1) \longrightarrow ISO(3) = \mathbb{R}^3 \rtimes SO(3)$, where $\rtimes$ denotes the semidirect product, and the unbroken and broken generators are

\begin{equation}
 \begin{aligned}
 &\text{unbroken}\qquad \{P_i,J_{ij}\},\\
 &\text{broken}\qquad \{P_0,Q,K_i,D,C_a\} .
 \end{aligned}
 \label{eq:conf:breaking}
\end{equation}
The classical UV theory has sixteen symmetric generators. For a generic spatially homogeneous, time-dependent background, six generators remain unbroken and ten are spontaneously broken. However, seven of the resulting GBs are identified as redundant and eliminated via the inverse Higgs mechanism, leaving {\it three} true GBs (or three remaining coset coordinates) in the EFT.

The following subsections construct the general EFT for this breaking
pattern before imposing any microscopic matching conditions.  We use
$\tau=t+\chi$ and $\pi$ for the clock and internal fields as in Sec.~\ref{subsec:model:background}, and use $\sigma$ to denote the GB field of dilatation or dilaton. The fields $\tau$ and $\pi$ are spacetime
scalars of zero conformal weight, while $\sigma$ has an inhomogeneous
dilatation transformation. The Wilson coefficients are
initially arbitrary functions consistent with this nonlinear
realization. We subsequently examine matching to a theory containing a complex
scalar and a real scalar, and then to Eq.~\eqref{eq:conf:model}.
The two matching problems distinguish an independent dilaton from a
redundant field coordinate without identifying the general EFT with
either microscopic theory.

\subsection{Coset construction and inverse Higgs constraints}
\label{subsec:conf:coset}

The background identified above fixes the broken generators but does
not specify which coset coordinates are independent. We now construct
the conformal coset and impose the inverse Higgs constraints that
eliminate the boost and special conformal coordinates.

We follow the unitary-coordinate construction of
Sec.~\ref{subsec:model:unitary}.
In addition to the Lorentz commutators used in
Sec.~\ref{sec:unitary-coset}, we take
\begin{equation}
 \begin{aligned}
 \relax[D,P_a]&=iP_a, \quad  [D,C_a]=-iC_a,
\quad
[P_a,C_b]=2i(\eta_{ab}D-J_{ab}), \\
 [C_a,C_b]&=0,
 \quad [J_{ab},C_c]=i(\eta_{ac}C_b-\eta_{bc}C_a).
 \end{aligned}
 \label{eq:conf:algebra}
\end{equation}
After choosing the unitary gauge, the coset representative is
\begin{equation}
 \widetilde\Omega_{\rm C}
 =e^{i\pi Q}e^{i\sigma D}U_\xi U_b,
 \qquad
 U_\xi=e^{i\xi^iK_i},
 \qquad
 U_b=e^{ib^aC_a}.
 \label{eq:conf:coset}
\end{equation}

The coordinates $b^a$ have mass dimension one. We reserve
$\kappa_{ai}$ for the boost covariants of
Eq.~\eqref{eq:model:higher-covariants}. The phase convention
is the same as in Sec.~\ref{subsec:model:unitary}. The internal
MC one-form is $d\pi$.
 Denote the full Lorentz
connection of the boosted frame by $\widehat\omega_\mu{}^{ab}$,
defined through
\begin{equation}
 -iU_\xi^{-1}
 \left(\partial_\mu+\frac{i}{2}\omega_\mu{}^{ab}J_{ab}\right)
 U_\xi
 =\frac12\widehat\omega_\mu{}^{ab}J_{ab}.
 \label{eq:conf:boosted-connection}
\end{equation}
Its boost part gives
$\kappa_{ai}=\delta_{ij}E_a{}^\mu\widehat\omega_\mu{}^{0j}$,
with the conventions of Sec.~\ref{subsec:model:derivative-expansion}.

The gauged MC form is
\begin{align}
 -i\widetilde\Omega_{\rm C}^{-1}
 \left(\partial_\mu+ie_\mu{}^aP_a
       +\frac{i}{2}\omega_\mu{}^{ab}J_{ab}\right)
 \widetilde\Omega_{\rm C}
 ={}&E_{{\rm C}\mu}{}^aP_a+\partial_\mu\pi\,Q
      +\omega_{D\mu}D+\frac12\omega_{J\mu}{}^{ab}J_{ab}
      +\omega_{C\mu}{}^aC_a,
 \label{eq:conf:mc}
\end{align}
where
\begin{equation}
 \begin{aligned}
  E_{{\rm C}\mu}{}^a
  &=e^\sigma E_\mu{}^a, \qquad 
 \omega_{D\mu} =\partial_\mu\sigma-2E_{{\rm C}\mu}{}^a b_a,\\
 \omega_{J\mu}{}^{ab}
 &=\widehat\omega_\mu{}^{ab}
   +2(E_{{\rm C}\mu}{}^a b^b-E_{{\rm C}\mu}{}^b b^a),\\
 \omega_{C\mu}{}^a
 &=\partial_\mu b^a+\widehat\omega_\mu{}^a{}_b b^b
   +b^a\partial_\mu\sigma+b^2E_{{\rm C}\mu}{}^a
   -2b^a b_bE_{{\rm C}\mu}{}^b.
 \end{aligned}
 \label{eq:conf:mc-components}
\end{equation}
Here $b_a=\eta_{ab}b^b$, $b^2=\eta_{ab}b^a b^b$, and $E_{{\rm C}\mu}{}^a$ is the coset vielbein based on which we could get $E_{{\rm C}a}{}^\mu=e^{-\sigma}E_a{}^\mu$ and
$\det E_{\rm C}=e\,e^{4\sigma}$.

Following Eq.~\eqref{eq:coset-derivatives}, we project the
broken MC one-forms onto the conformal frame and define
\begin{equation}
 \begin{aligned}
 d_a^D
 &\equiv E_{{\rm C}a}{}^\mu\omega_{D\mu}, \qquad 
 \mathcal B_{ai}
 \equiv \delta_{ij}E_{{\rm C}a}{}^\mu \omega_{J\mu}{}^{0j}, \qquad 
 \mathcal C_{ab} \equiv \eta_{bc}E_{{\rm C}a}{}^\mu \omega_{C\mu}{}^c.
 \end{aligned}
 \label{eq:conf:mc-projections}
\end{equation}
These are the MC coefficients associated with the broken
generators $D$, $K_i=J_{0i}$, and $C_b$, respectively.

The unbroken nontranslational group is $\operatorname{SO}(3)$.
We denote its covariant derivative by $\mathcal D_a^{\rm C}$. For a rotation scalar $f$, a spatial vector $V_i$, and a
spatial tensor $W_{ij}$, the covariant derivative acts as
\begin{equation}
 \begin{aligned}
 \mathcal D_a^{\rm C}f
 &=E_{{\rm C}a}{}^\mu\partial_\mu f,\\
 \mathcal D_a^{\rm C}V_i
 &=E_{{\rm C}a}{}^\mu\partial_\mu V_i
   +\Gamma^{\rm C}_{ai}{}^jV_j,\\
 \mathcal D_a^{\rm C}W_{ij}
 &=E_{{\rm C}a}{}^\mu\partial_\mu W_{ij}
   +\Gamma^{\rm C}_{ai}{}^kW_{kj}
   +\Gamma^{\rm C}_{aj}{}^kW_{ik},
 \end{aligned}
\end{equation}
where
\begin{equation}
 \Gamma^{\rm C}_{ai}{}^j
 \equiv-E_{{\rm C}a}{}^\mu
          \delta_{ik}\omega_{J\mu}{}^{kj}.
\end{equation}

The commutators
$[P_i,K_j]=-i\delta_{ij}P_0$,
$[P_i,C_j]=-2i\delta_{ij}D-2iJ_{ij}$, and
$[P_i,C_0]=2iK_i$ allow following IHCs 
\begin{equation}
 \mathcal D_i^{\rm C}t=0,
 \qquad d_i^D=0,
 \qquad \delta^{ij}\mathcal B_{ij}=0.
 \label{eq:conf:ihc}
\end{equation}
Writing $t_a=e_a{}^\mu\partial_\mu t$, their solutions are
\begin{equation}
 \beta_i=\frac{t_i}{t_0},
 \qquad
 b_i=\frac12\mathcal D_i^{\rm C}\sigma,
 \qquad
 b_0=\frac16e^{-\sigma}\kappa_{ii},
 \label{eq:conf:ihc-solutions}
\end{equation}
The first constraint fixes the boost frame. The other two
constraints are algebraic in $b_a$ and remove the special conformal coordinates.
The constraints leave $\sigma$ independent.
$d_i^D=0$ determines $b_i$ from its spatial gradient,
and no condition has been imposed on $d_0^D$.

\subsection{The general conformal EFT through quadratic order}
\label{subsec:conf:action-modes}

The inverse Higgs constraints leave the clock, phase, and dilaton as
independent coordinates of the general construction. We next build a
strictly invariant density and expand it in ordinary derivatives and
field fluctuations, keeping its local representative fixed.

We restore the clock by replacing $t$ with $\tau=t+\chi$ in every
coefficient function and preferred-time tensor. After imposing the
IHCs, the remaining covariants are
\begin{equation}
 \begin{aligned}
 \mathcal D_0^{\rm C}\tau
 &=e^{-\sigma}\mathcal D_0\tau,
 &\mathcal D_0^{\rm C}\pi
 &=e^{-\sigma}\mathcal D_0\pi,\\
 \mathcal D_i^{\rm C}\pi
 &=e^{-\sigma}\mathcal D_i\pi,
 &d_0^D
 &=e^{-\sigma}\left(\mathcal D_0\sigma-\frac{\kappa_{ii}}3\right),\\
 \mathcal B_{0i}
 &=e^{-\sigma}(\kappa_{0i}-\mathcal D_i\sigma),
 &\mathcal B_{ij}
 &=e^{-\sigma}\left(\kappa_{ij}
                   -\frac{\delta_{ij}}3\kappa_{kk}\right).
 \end{aligned}
 \label{eq:conf:restored-blocks}
\end{equation}
Here $\mathcal D_0\tau=\sqrt{(\partial\tau)^2}>0$ and
$\mathcal B_{ii}=0$. We set the backgrond metric to $\eta_{\mu\nu}$
after restoration. Ordinary derivative order counts derivatives
acting on the fluctuations, with $\partial_0t=1$ assigned order
zero. Time and spatial derivatives have the same counting, and
neither integration by parts nor fluctuation equations are used to
reduce the operator set. 

The covariant $\mathcal D_0^{\rm C}\tau$ contains the
undifferentiated field $e^{-\sigma}$. An arbitrary function of this
covariant must therefore be kept before expanding in field order.
The quantities $\mathcal D_a^{\rm C}\pi$, $d_0^D$, and
$\mathcal B_{0i}$ start at one ordinary derivative, while
$\mathcal B_{ij}$ starts at two. Higher covariant derivatives also
contribute. The clock IHC gives
\begin{align}
 \mathcal D_i^{\rm C}\mathcal D_0^{\rm C}\tau
 &=\mathcal D_0^{\rm C}\tau\,\mathcal B_{0i},
 \nonumber\\
 \mathcal D_0^{\rm C}\mathcal D_0^{\rm C}\tau
 +\mathcal D_0^{\rm C}\tau\,d_0^D
 &=e^{-2\sigma}\left(
   \mathcal D_0\mathcal D_0\tau
   -\frac{\mathcal D_0\tau}{3}\kappa_{ii}\right)
 =\mathcal O(\partial^2).
 \label{eq:conf:clock-descendants}
\end{align}
Through two ordinary derivatives, the third clock derivatives and the scalar special conformal components reduce to operators already present. A single $\mathcal B_{ij}$ has zero trace, and its contraction with another nontrivial tensor starts above two derivatives. 

The part of a strictly invariant Lagrangian density containing at most two
ordinary derivatives can consequently be written as
\begin{align}
 \mathcal L^{\rm inv}_{\rm EFT}=&e^{4\sigma}\Bigl\{
 c_0+a_1\mathcal D_0^{\rm C}\pi+a_2d_0^D
 +\frac{c_1}{2}(\mathcal D_0^{\rm C}\pi)^2
 +c_2\mathcal D_0^{\rm C}\pi\,d_0^D
 +\frac{c_3}{2}(d_0^D)^2
+\frac{c_4}{2}\mathcal D_i^{\rm C}\pi\,
                      \mathcal D_i^{\rm C}\pi
 +c_5\mathcal D_i^{\rm C}\pi\,\mathcal B_{0i}
  \nonumber\\
 &+\frac{c_6}{2}\mathcal B_{0i}\mathcal B_{0i}
+g_1\left(\mathcal D_0^{\rm C}\mathcal D_0^{\rm C}\tau
            +\mathcal D_0^{\rm C}\tau\,d_0^D\right)
 +g_2\mathcal D_0^{\rm C}\mathcal D_0^{\rm C}\pi
 +g_3\mathcal D_i^{\rm C}\mathcal D_i^{\rm C}\pi
+g_4\mathcal D_0^{\rm C}d_0^D
 +g_5\mathcal D_i^{\rm C}\mathcal B_{0i}
 \Bigr\}\Big|_{\partial^2}
   \nonumber\\
 &+\mathcal O(\partial^3),
 \label{eq:conf:general-action}
\end{align}
where $\Big|_{\partial^2}$ denotes the expansion up to the quadratic order with respect to ordinary derivative. All Wilson functions depend on
$(\tau,\mathcal D_0^{\rm C}\tau)$. 

Using the ordinary derivative expansion, all
Wilson functions and their primes are evaluated at
$(\tau,\mathcal D_0^{\rm C}\tau)=(\tau,e^{-\sigma})$. Here, a prime on a Wilson function denotes a partial derivative with
respect to its second argument, taken before evaluating that argument. Writing
$\mathcal L^{\rm inv}_{\rm EFT}=\mathcal L_{[0]}+
\mathcal L_{[1]}+\mathcal L_{[2]}+\mathcal O(\partial^3)$,
one obtains
\begin{align}
 \mathcal L_{[0]}={}&e^{4\sigma}c_0,
 \label{eq:conf:ordinary-zero}\\
 \mathcal L_{[1]}={}&e^{3\sigma}
       \left(c_0'\dot\chi+a_1\dot\pi+a_2\dot\sigma\right),
 \label{eq:conf:ordinary-one}\\
 \mathcal L_{[2]}={}&e^{2\sigma}\Bigl[
 \frac{c_0''}{2}\dot\chi^2
 +a_1'\dot\chi\dot\pi+a_2'\dot\chi\dot\sigma
 +\frac{c_1}{2}\dot\pi^2
 +(c_2-g_2)\dot\pi\dot\sigma
 +\left(\frac{c_3}{2}-g_4\right)\dot\sigma^2
 \nonumber\\
 &\hspace{1.5em}
 +\frac{c_4}{2}(\boldsymbol\nabla\pi)^2
 +(g_3-c_5)\boldsymbol\nabla\pi\cdot\boldsymbol\nabla\sigma
 +\left(\frac{c_6}{2}-g_5\right)(\boldsymbol\nabla\sigma)^2
 \nonumber\\
 &\hspace{1.5em}
 +g_1\ddot\chi-\frac{g_1}{3}\boldsymbol\nabla^2\chi
 +g_2\ddot\pi+g_3\boldsymbol\nabla^2\pi
 +g_4\ddot\sigma-g_5\boldsymbol\nabla^2\sigma
 \Bigr]
 \nonumber\\
 &-e^{3\sigma}\Bigl[
 \frac{c_0'}{2}(\boldsymbol\nabla\chi)^2
 +a_1\boldsymbol\nabla\chi\cdot\boldsymbol\nabla\pi
 +a_2\boldsymbol\nabla\chi\cdot\boldsymbol\nabla\sigma
 +\frac{a_2}{3}\boldsymbol\nabla^2\chi
 \Bigr].
 \label{eq:conf:ordinary-density}
\end{align}
The full $\tau=t+\chi$ and $\sigma$ dependence of the Wilson
functions is still present. In particular, the appearances of
$g_2,g_3,g_4,g_5$ in the first-derivative products follow from the
nonlinear completion of the corresponding second covariant
derivatives.

We next expand each ordinary derivative order in the fields.
All coefficients below are evaluated at
$(\tau,\mathcal D_0^{\rm C}\tau)=(t,1)$.
Every Wilson function and every primed derivative is evaluated at
$(t,1)$ before a dot is applied. Thus
$\dot c_0'=d[c_0'(t,1)]/dt$, and similarly for higher derivatives.
Primes continue to denote partial derivatives with respect to the
second covariant argument. The superscript on the Lagrangian denotes
field order. At zero ordinary derivatives,
\begin{align}
 \mathcal L_{[0]}^{(0)}={}&c_0,
 \nonumber\\
 \mathcal L_{[0]}^{(1)}={}&
 \dot c_0\chi+(4c_0-c_0')\sigma,
 \nonumber\\
 \mathcal L_{[0]}^{(2)}={}&
 \frac12\ddot c_0\chi^2
 +(4\dot c_0-\dot c_0')\chi\sigma
 +\frac12(16c_0-7c_0'+c_0'')\sigma^2.
 \label{eq:conf:field-zero}
\end{align}
At one ordinary derivative,
\begin{align}
 \mathcal L_{[1]}^{(1)}={}&
 c_0'\dot\chi+a_1\dot\pi+a_2\dot\sigma,
 \nonumber\\
 \mathcal L_{[1]}^{(2)}={}&
 \dot c_0'\chi\dot\chi
 +\dot a_1\chi\dot\pi+\dot a_2\chi\dot\sigma
 +(3c_0'-c_0'')\sigma\dot\chi
+(3a_1-a_1')\sigma\dot\pi
 +(3a_2-a_2')\sigma\dot\sigma.
 \label{eq:conf:field-one}
\end{align}
The two-derivative terms are
\begin{align}
 \mathcal L_{[2]}^{(1)}={}&
 g_1\ddot\chi-\frac{a_2+g_1}{3}\boldsymbol\nabla^2\chi
 +g_2\ddot\pi+g_3\boldsymbol\nabla^2\pi
 +g_4\ddot\sigma-g_5\boldsymbol\nabla^2\sigma,
 \label{eq:conf:field-two-linear}\\
 \mathcal L_{[2]}^{(2)}={}&
 \frac{c_0''}{2}\dot\chi^2
 +a_1'\dot\chi\dot\pi+a_2'\dot\chi\dot\sigma
 +\frac{c_1}{2}\dot\pi^2
 +(c_2-g_2)\dot\pi\dot\sigma
 +\left(\frac{c_3}{2}-g_4\right)\dot\sigma^2
-\frac{c_0'}2(\boldsymbol\nabla\chi)^2
 -a_1\boldsymbol\nabla\chi\cdot\boldsymbol\nabla\pi
  \nonumber\\
 &-a_2\boldsymbol\nabla\chi\cdot\boldsymbol\nabla\sigma
 +\frac{c_4}{2}(\boldsymbol\nabla\pi)^2
+(g_3-c_5)\boldsymbol\nabla\pi\cdot\boldsymbol\nabla\sigma
 +\left(\frac{c_6}{2}-g_5\right)(\boldsymbol\nabla\sigma)^2
+\bigl[\dot g_1\chi+(2g_1-g_1')\sigma\bigr]\ddot\chi
  \nonumber\\
 &+\bigl[\dot g_2\chi+(2g_2-g_2')\sigma\bigr]\ddot\pi
+\bigl[\dot g_3\chi+(2g_3-g_3')\sigma\bigr]
             \boldsymbol\nabla^2\pi
 +\bigl[\dot g_4\chi+(2g_4-g_4')\sigma\bigr]\ddot\sigma
 \nonumber\\
 &-\bigl[\dot g_5\chi+(2g_5-g_5')\sigma\bigr]
             \boldsymbol\nabla^2\sigma
 -\frac{\dot a_2+\dot g_1}{3}\chi\boldsymbol\nabla^2\chi
-\frac{3a_2-a_2'+2g_1-g_1'}{3}
             \sigma\boldsymbol\nabla^2\chi.
 \label{eq:conf:field-two}
\end{align}
The quadratic EFT density is the sum of
Eqs.~\eqref{eq:conf:field-zero}, \eqref{eq:conf:field-one}, and
\eqref{eq:conf:field-two} at field order two. All coefficient
functions in that density depend on $t$, rather than $\tau$.
No microscopic background profile has been introduced.

The condition that $\chi=\pi=\sigma=0$ is a solution gives
\begin{equation}
 \dot c_0-\dot c_0'+\ddot g_1=0,
 \qquad -\dot a_1+\ddot g_2=0,
 \qquad 4c_0-c_0'-\dot a_2+\ddot g_4=0.
 \label{eq:conf:tadpoles}
\end{equation}
These equations follow by varying the terms linear in the fields,
with variations of compact support. A term $f(t)\boldsymbol\nabla^2\chi$
is a spatial divergence and gives no background equation. Its
coefficient need not vanish. The tadpole conditions establish that the chosen
background solves the EFT equations. The number and dispersion of
its excitations must then be determined from the complete quadratic
action.

At the operator level, this construction also recovers the EFT of Sec.~\ref{sec:model:clock-phase} by setting $\sigma=0$ after imposing the IHCs. The first-derivative covariants in Eq.~\eqref{eq:conf:restored-blocks}, the measure, and the rotation connection reduce to their counterparts in Sec.~\ref{sec:model:clock-phase}. All components of $\kappa_{ai}$ are recovered from $\mathcal B_{ai}$ and $d_0^D$, with the trace supplied by $d_0^D|_{\sigma=0}=-\kappa_{ii}/3$. The special conformal covariants become combinations of $\kappa_{ai}$ and its covariant derivatives. Once the higher-derivative extensions of Eq.~\eqref{eq:conf:general-action} are included, these relations establish the equivalence of the strictly invariant local operator expansions under this restriction, provided the same boundary terms are allowed on both sides. 

Now we have constructed the EFT with general Wilson coefficients. In the next subsection, we will match the EFT to specific models. This matching procedure determines the specific values or relations among the coefficients of the general EFT.

\subsection{Tree-level matching and local quadratic modes}
\label{subsec:conf:matching}
\subsubsection{Matching of a complex scalar and a real scalar field}
\label{subsec:conf:matching1}
The preceding subsection gives the strictly invariant conformal EFT
and its expansion about the homogeneous background. We now match this
expansion to a complex scalar $\rho e^{i\theta}$ and a real scalar $\varphi$. We consider this UV model first because it contains 3 degrees of freedom and is sufficient to match the 3 GB's in the EFT. 

Consider the microscopic theory
\begin{equation}
 \begin{aligned}
 \mathcal L_{\rm UV}
 &=\frac12(\partial\rho)^2
   +\frac12\rho^2(\partial\theta)^2
   +\frac12(\partial\varphi)^2-V(\rho,\varphi),\\
 V(\rho,\varphi)
 &=\frac{\lambda_1}{4}\rho^4
   +\frac{\lambda_2}{4}\varphi^4
   +\frac{\lambda_{12}}4\rho^2\varphi^2 \,,
 \end{aligned}
 \label{eq:conf:extended-potential}
\end{equation}
with only quartic interaction to keep the Lagrangian scale invariant.  To distinguish the transformation of
a local density from that of its integration measure, we perform an infinitesimal transformation 
\begin{equation}
 \begin{aligned}
 x'^\mu&=x^\mu-\xi^\mu(x),
 &\quad \partial_\mu\xi_\nu+\partial_\nu\xi_\mu
 &=2\alpha\,\eta_{\mu\nu},\\
 \quad \alpha&=\frac{1}{4}\partial_\mu\xi^\mu,
 &d^4x'&=(1-4\alpha)d^4x.
 \end{aligned}
 \label{eq:conf:matching-coordinate-transform}
\end{equation}
For a special
conformal transformation,
$\xi^\mu=2(b\cdot x)x^\mu-b^\mu x^2$ and $\alpha=2b\cdot x$,
so that $\Box\alpha=0$. The canonical UV integration density obeys
\begin{equation}
 \mathcal L'_{\rm UV}(x')d^4x'
 -\mathcal L_{\rm UV}(x)d^4x
 =\frac12\partial_\mu\left[
 (\rho^2+\varphi^2)\partial^\mu\alpha\right]d^4x.
 \label{eq:conf:uv-measure-variation}
\end{equation}
This boundary contribution comes entirely from the two radial
kinetic terms. The angular kinetic term and the quartic potential
have strictly invariant integration densities. With the appropriate
boundary conditions, the action is conformally invariant.
Consequently, matching its canonical local density requires a
representative that can reproduce
Eq.~\eqref{eq:conf:uv-measure-variation}. The strictly invariant
integration densities of Sec.~\ref{subsec:conf:action-modes} alone
do not supply this additional boundary contribution. Thus we will first construct the term that is invariant up to a total derivative under special conformal transformation.

Since the UV contribution arises at two derivatives, we begin with
the general EFT local Lorentz-scalar density at this order,
\begin{equation}
 \mathcal Q_F(x)
 =\frac12G_{IJ}(\sigma,\tau,\pi)
       \partial_\mu\phi^I\partial^\mu\phi^J
  +M_I(\sigma,\tau,\pi)\Box\phi^I,
 \qquad \phi^I=(\sigma,\tau,\pi),
 \label{eq:conf:general-quasi-density}
\end{equation}
where $G_{IJ}=G_{JI}$. Here two derivatives are counted on the
complete fields before setting $\tau=t+\chi$.
At corresponding points, their conformal transformations are
\begin{equation}
 \sigma'(x')=\sigma(x)+\alpha(x),
 \qquad \tau'(x')=\tau(x),
 \qquad \pi'(x')=\pi(x).
 \label{eq:conf:quasi-transformations}
\end{equation}
The internal $U(1)$ acts separately as $\pi\mapsto\pi+\epsilon$.
Requiring $\mathcal Q_F d^4x$ to be strictly invariant
under Poincare transformations, dilatations, and this internal shift
gives
\begin{equation}
 G_{IJ}=e^{2\sigma}\gamma_{IJ}(\tau),
 \qquad M_I=e^{2\sigma}m_I(\tau).
 \label{eq:conf:general-quasi-scaling}
\end{equation}
The absence of $\pi$ follows from the internal shift. The factor
$e^{2\sigma}$ follows from the scale equations
$\partial_\sigma G_{IJ}=2G_{IJ}$ and
$\partial_\sigma M_I=2M_I$.

Under a special conformal transformation, direct variation including
the measure gives
\begin{align}
 &\mathcal Q_F'(x')d^4x'
  -\mathcal Q_F(x)d^4x
 \nonumber\\
 &\quad=e^{2\sigma}\Bigl[
 (\gamma_{\sigma\sigma}-2m_\sigma)\partial^\mu\sigma
 +(\gamma_{\sigma\tau}-2m_\tau)\partial^\mu\tau
 +(\gamma_{\sigma\pi}-2m_\pi)\partial^\mu\pi
 \Bigr]\partial_\mu\alpha\,d^4x.
 \label{eq:conf:general-quasi-variation}
\end{align}
For arbitrary field configurations, this expression is a local total
derivative precisely when the field-space one-form multiplying
$\partial_\mu\alpha$ is locally a gradient. This requires
\begin{equation}
 \gamma_{\sigma\sigma}-2m_\sigma=F(\tau),
 \qquad
 \gamma_{\sigma\tau}-2m_\tau=\frac12F_\tau(\tau),
 \qquad
 \gamma_{\sigma\pi}-2m_\pi=0,
 \label{eq:conf:quasi-integrability}
\end{equation}
where $F_\tau=dF/d\tau$. Thus
\begin{equation}
 \mathcal Q_F
 =\frac12e^{2\sigma}\left[
 F(\tau)(\partial\sigma)^2
 +F_\tau(\tau)\partial_\mu\tau\partial^\mu\sigma\right],
 \label{eq:conf:quasi-kinetic}
\end{equation}
where
\begin{equation}
 \mathcal Q'_F(x')d^4x'-\mathcal Q_F(x)d^4x
 =\frac12\partial_\mu\left[
 e^{2\sigma}F(\tau)\partial^\mu\alpha\right]d^4x \,,
 \label{eq:conf:quasi-variation}
\end{equation}
and a total derivative for the infinitesimal special conformal transformation. 
The entire EFT Lagrangian density takes the following form
\begin{equation}
 \mathcal L_{\rm EFT}^{\rm total}
 =\mathcal L^{\rm inv}_{\rm EFT}+\mathcal Q_F,
 \label{eq:conf:extended-eft-density}
\end{equation}
where $\mathcal L^{\rm inv}_{\rm EFT}$ is the strictly invariant density in
Eq.~\eqref{eq:conf:general-action}. Its Wilson functions and $F$
are fixed together by matching. The extra term $\mathcal Q_F$ can match the total derivative term for special conformal transformation in \eqref{eq:conf:uv-measure-variation}.

We now expand the microscopic theory about the background solution
$(q(t),\theta_0(t),p(t))$. 
Potential derivatives below are evaluated at $(q,p)$. The local
field parametrization is
\begin{equation}
 \rho=e^\sigma q(\tau),\qquad
 \theta=\theta_0(\tau)+\pi,\qquad
 \varphi=e^\sigma p(\tau),\qquad \tau=t+\chi.
 \label{eq:conf:extended-physical-fields}
\end{equation}
Its linearization gives 
\begin{equation}
 \begin{pmatrix}\delta\rho\\\delta\theta\\\delta\varphi\end{pmatrix}
 =\begin{pmatrix}v&0&q\\\omega&1&0\\u&0&p\end{pmatrix}
  \begin{pmatrix}\chi\\\pi\\\sigma\end{pmatrix},
 \qquad
 \Delta\equiv vp-qu
 =-q^2\frac{d}{dt}\left(\frac pq\right).
 \label{eq:conf:extended-response-rank}
\end{equation}
Here $u\equiv \dot{p}$. We work on a patch with $q>0$ and $\Delta\ne0$, where all three
fluctuations are independent. 
Define
\begin{equation}
 \begin{aligned}
 K&=v^2+u^2+q^2\omega^2,
 &J&=q^2\omega,
 &R&=q^2+p^2,\\
 W&=qv+pu,
 &V_0&=V(q,p),
 &\mathcal L_0&=\frac K2-V_0.
 \end{aligned}
 \label{eq:conf:extended-coefficient-functions}
\end{equation}
Before expansion these functions are evaluated at $\tau$, with
$R_\tau=2W$. Direct substitution gives the exact density
\begin{align}
 \mathcal L_{\rm UV}=e^{2\sigma}\Bigl[
 &\frac K2(\partial\tau)^2
 +J\partial_\mu\tau\partial^\mu\pi
 +\frac{q^2}{2}(\partial\pi)^2
 +W\partial_\mu\tau\partial^\mu\sigma
 +\frac R2(\partial\sigma)^2\Bigr]-e^{4\sigma}V_0.
 \label{eq:conf:canonical-matched-density}
\end{align}
The last two kinetic terms are precisely $\mathcal Q_F$ when $F=\mathcal R$.

Next, we will expand the UV and EFT lagrangian density and perform the matching. At linear and quadratic order of fields respectively, the UV lagrangian density is expanded as
\begin{align}
 \mathcal L_{{\rm UV},[0]}^{(1)}
 &=\dot{\mathcal L}_0\chi+(K-4V_0)\sigma, \qquad 
 \mathcal L_{{\rm UV},[1]}^{(1)}
 =K\dot\chi+J\dot\pi+W\dot\sigma,
 \label{eq:conf:matched-linear}
\end{align}
and
\begin{align}
 \mathcal L_{{\rm UV},[0]}^{(2)}={}&
 \frac12\ddot{\mathcal L}_0\chi^2
 +(\dot K-4\dot V_0)\chi\sigma
 +(K-8V_0)\sigma^2,
 \nonumber\\
 \mathcal L_{{\rm UV},[1]}^{(2)}={}&
 (\dot K\chi+2K\sigma)\dot\chi
 +(\dot J\chi+2J\sigma)\dot\pi
 +(\dot W\chi+2W\sigma)\dot\sigma,
 \nonumber\\
 \mathcal L_{{\rm UV},[2]}^{(2)}={}&
 \frac K2(\partial\chi)^2
 +J\partial_\mu\chi\partial^\mu\pi
 +\frac{q^2}{2}(\partial\pi)^2
 +W\partial_\mu\chi\partial^\mu\sigma
 +\frac R2(\partial\sigma)^2.
 \label{eq:conf:exact-quadratic}
\end{align}
The expansion of the invariant EFT lagrangian density is given in Sec.~\ref{subsec:conf:action-modes} and the expansion of $\mathcal Q_F$ through two ordinary derivatives
of the fluctuations is
\begin{align}
 \mathcal Q_{F,[0]}&=0,
 \qquad \mathcal Q_{F,[1]}=\frac12e^{2\sigma}F_\tau\dot\sigma, \qquad 
 \mathcal Q_{F,[2]} =\frac12e^{2\sigma}\left[
 F(\partial\sigma)^2
 +F_\tau\partial_\mu\chi\partial^\mu\sigma\right].
 \label{eq:conf:quasi-ordinary-expansion}
\end{align}
Here the coefficient functions still depend on $\tau=t+\chi$.
Expanding them and $e^{2\sigma}$ to quadratic field order gives
\begin{align}
 \mathcal Q_F^{(1)}
 &=\frac12\dot F\dot\sigma, \qquad 
 \mathcal Q_F^{(2)}
 =\left(\frac12\ddot F\chi+\dot F\sigma\right)\dot\sigma
 +\frac F2(\partial\sigma)^2
 +\frac{\dot F}{2}\partial_\mu\chi\partial^\mu\sigma.
 \label{eq:conf:quasi-field-expansion}
\end{align}
All coefficients in the field expansion are evaluated at $t$. %The primes and dots keep their meanings from the preceding subsection.

Integrating only the linear terms by parts, matching their bulk
variations to the extended EFT gives
\begin{align}
 \dot c_0-\dot c_0'+\ddot g_1
 &=\dot{\mathcal L}_0-\dot K,
% \nonumber\\
 &-\dot a_1+\ddot g_2&=-\dot J,
 \nonumber\\
 4c_0-c_0'-\dot a_2-\frac12\ddot F+\ddot g_4
 &=K-4V_0-\dot W.
 \label{eq:conf:linear-matching}
\end{align}
Spatial Laplacians give no linear bulk variation on the homogeneous
background. The background equations and quartic homogeneity imply
\begin{equation}
 \dot{\mathcal L}_0-\dot K=0,\qquad
 \dot J=0,\qquad \dot W=K-4V_0.
 \label{eq:conf:matched-tadpoles}
\end{equation}
Next, by matching the quadratic terms, we obtain the following solution
\begin{equation}
 \begin{aligned}
 c_0&=\frac K2-V_0,
 &c_0'&=c_0''=K,
 &a_1&=a_1'=J, 
 &c_1&=-c_4=q^2,
 &F&=R, \\
 a_2&=a_2'=0,
 &c_2&=c_3=c_5=c_6=0,
 &g_r&=g_r'=0 
 &&(r=1,\ldots,5),
 \end{aligned}
 \label{eq:conf:extended-matching-conditions}
\end{equation}
and the zero- and one-derivative terms provide independent checks,
\begin{equation}
 \begin{aligned}
 4\dot c_0-\dot c_0'&=\dot K-4\dot V_0,
 &\frac{16c_0-7c_0'+c_0''}{2}&=K-8V_0, 
 &3c_0'-c_0''&=2K, \\
 3a_1-a_1'&=2J,
 &\frac12\dot F&=W,
 &\frac12\ddot F&=\dot W.
 \end{aligned}
 \label{eq:conf:quasi-coefficient-check}
\end{equation}

These identities reproduce every coefficient
in Eq.~\eqref{eq:conf:exact-quadratic}, including the temporal and spatial
mixed kinetic terms. A choice of Wilson functions realizing these relations is
\begin{equation}
 \begin{aligned}
 c_0(\tau,\mathcal D_0^{\rm C}\tau)&=\frac12K(\tau)(\mathcal D_0^{\rm C}\tau)^2-V_0(\tau),
 &a_1(\tau,\mathcal D_0^{\rm C}\tau)&=J(\tau)\mathcal D_0^{\rm C}\tau,
 &c_1(\tau,\mathcal D_0^{\rm C}\tau)&=q(\tau)^2, \\
 c_4(\tau,\mathcal D_0^{\rm C}\tau)&=-q(\tau)^2,
 &F(\tau)=&R(\tau),
 &a_2=c_2=c_3=&c_5=c_6=g_r=0.
 \end{aligned}
 \label{eq:conf:tree-wilson-functions}
\end{equation}
We next determine the local modes from the matched quadratic density.
Its kinetic matrix and determinant are
\begin{equation}
 \mathsf K=
 \begin{pmatrix}K&J&W\\J&q^2&0\\W&0&R\end{pmatrix},
 \qquad \det\mathsf K=q^2\Delta^2>0.
 \label{eq:conf:extended-kinetic-rank}
\end{equation}
The matrix is positive definite for $q>0$ and $\Delta\ne0$, being
the pullback of the positive microscopic kinetic metric under
Eq.~\eqref{eq:conf:extended-response-rank}.
At a reference time $t_*$, we use the same adiabatic projection as in
Sec.~\ref{subsec:model:local-modes} as follow,
\begin{equation}
 \begin{aligned}
 (q,p,\theta_0,v,u,\omega)&\longmapsto
 (q_*,p_*,\theta_{0*},v_*,u_*,\omega_*),\\
 \partial_t^nq,\quad\partial_t^np,\quad
 \partial_t^n\theta_0&\longmapsto0,
 \qquad n\geq2,
 \end{aligned}
 \label{eq:conf:background-freezing}
\end{equation}
where we don't simplify the coefficient by using the background equation of motion or integration by parts, since they are not commutable with adiabatc projection. In the stable regime of the local projection, the spectrum consists of one acoustic branch, $E_0^2(k)=c_s^2\,k^2+O(k^4)$ with $c_s$ depending on various Wilson coefficients and two gapped branches with $E_\pm^2(0)>0$.

\subsubsection{Matching of a complex scalar field (without an independent dilaton)}
\label{subsec:conf:matching2}
We now return to the matching of the single complex scalar theory of
Sec.~\ref{subsec:conf:background}. The real scalar is absent from the
theory. There are only 2 degrees of freedom in this UV model, so we anticipate one redundant degree of freedom for the general EFT with 3 GB's. Before matching, the redundant coordinate in
\begin{equation}
 \rho=e^\sigma q(\tau),
 \qquad \theta=\theta_0(\tau)+\pi
 \label{eq:conf:physical-fields}
\end{equation}
must be identified. There are only two microscopic fields, and the
three variations $(\chi,\pi,\sigma)$ enter them through
\begin{equation}
 \delta\rho=v\chi+q\sigma,
 \qquad \delta\theta=\omega\chi+\pi.
 \label{eq:conf:single-linear-map}
\end{equation}
More generally, the fields $\delta\rho$ and $\delta\theta$ have the following infinitesimal local
invariance
\begin{equation}
 \delta\chi=\epsilon(x),
 \qquad \delta\pi=-\omega(\tau)\epsilon(x),
 \qquad \delta\sigma=-\frac{v(\tau)}{q(\tau)}\epsilon(x).
 \label{eq:conf:matched-redundancy}
\end{equation}
This is a redundancy of the field parametrization, not an additional
microscopic gauge symmetry.

The corresponding dependence of the broken-generator responses can
be seen on the background. At fixed spacetime coordinates, the infinitesimal variations
under time translation, internal rotation, and dilatation are 
\begin{equation}
 \begin{aligned}
 \delta_{P_0} q(t)
 &=\epsilon_0\,\partial_0 q(t)=\epsilon_0\, v,
 &\delta_{P_0}\theta_0(t)
 &=\epsilon_0\,\partial_0\theta_0(t)=\epsilon_0\,\omega, \qquad
 &\delta_Q q(t)&=0,
 &\delta_Q\theta_0(t)&=\epsilon_Q,\\
 \delta_D q(t)&=\epsilon_D(t\,v+q),
 &\delta_D\theta_0(t)&=\epsilon_D\, t\,\omega.
 \end{aligned}
 \label{eq:conf:background-transformations}
\end{equation}
The term $q$ in $\delta_D q(t)$ follows from the conformal
weight of the radial field:
$\delta_D\rho=\epsilon_D(x^\mu\partial_\mu\rho+\rho)$,
whereas $\delta_D\theta=\epsilon_D x^\mu\partial_\mu\theta$.
On the branch $v\neq0$, define $\alpha_D(t)=t+q(t)/v(t)$ and $\beta_D(t)= q(t)\omega(t)/v(t)$,
Choosing
$\epsilon_0(x)=\alpha_D(t)\epsilon_D(x)$ and
$\epsilon_Q(x)=-\beta_D(t)\epsilon_D(x)$, then
\begin{equation}
 \begin{aligned}
 \delta_D q(t)
 &=\delta_{P_0} q(t)+\delta_Q q(t), \qquad
 \delta_D \theta_0(t) =\delta_{P_0} \theta_0(t)+\delta_Q \theta_0(t).
 \end{aligned}
 \label{eq:conf:dilatation-response}
\end{equation}
Thus a local dilatation produces a background fluctuation
that can already be generated by a local time translation
and an internal rotation. 

On a patch with $v\neq0$, one can choose
\begin{equation}
 \sigma=0,
 \qquad \tau=q^{-1}(\rho),
 \qquad \pi=\theta-\theta_0(\tau),
 \label{eq:conf:radial-clock}
\end{equation}
where $q^{-1}$ is a local inverse of the background profile.
This fixes the coordinate redundancy before either the matching or
the coefficient projection.

The choice $\sigma=0$ is locally equivalent to $\chi=0$ on a
background branch with $q>0$ and $v=\dot q\neq0$.
Denoting the fields in the gauge $\chi=0$ by
$(\widehat{\sigma},\widehat{\pi})$, the exact change of variables is
\begin{equation}
 \widehat{\sigma}=\ln\frac{q(t+\chi)}{q(t)},
 \qquad
 \widehat{\pi}=\pi+\theta_0(t+\chi)-\theta_0(t).
\end{equation}
At linear order, the physical perturbations
$r=\rho-q(t)$ and $\vartheta=\theta-\theta_0(t)$ satisfy
\begin{equation}
 r=v\chi=q\widehat{\sigma},
 \qquad
 \vartheta=\pi+\omega\chi=\widehat{\pi},
 \qquad
 \omega=\dot{\theta}_0.
\end{equation}
Both gauges therefore describe the same matched theory and give
equivalent exact linearized dynamics on a common background solution.
For a slowly varying background, a common adiabatic approximation
can be constructed in the regular perturbations $(r,\vartheta)$
and then expressed in either gauge, including the time dependence
of the field transformation.
In particular, the amplitude of $\chi=r/v$ contains the variation
of $1/v$, whose derivatives need not be small even when the
physical background coefficients vary slowly.
Freezing the coefficients of the two quadratic Lagrangians
independently can spoil cancellations associated with total
derivatives and need not implement the same approximation.
When the field transformation and the adiabatic expansion are
treated consistently, the two gauges give the same local physical
dispersion relation to the order considered.

In the $\sigma=0$ parametrization, the two remaining fields have the
exact canonical density
\begin{equation}
 \left.\mathcal L_{\rm UV}\right|_{\sigma=0}
 =\frac{K(\tau)}2(\partial\tau)^2
  +J(\tau)\partial_\mu\tau\,\partial^\mu\pi
  +\frac{q(\tau)^2}{2}(\partial\pi)^2-V_0(\tau),
 \label{eq:conf:single-gauge-density}
\end{equation}
with
\begin{equation}
 K=v^2+q^2\omega^2,
 \qquad J=q^2\omega,
 \qquad V_0=\frac\lambda4q^4,
 \qquad \mathcal L_0=\frac K2-V_0.
 \label{eq:conf:matching-functions}
\end{equation}
Its field expansion through two ordinary derivatives is
\begin{align}
 \left.\mathcal L_{\rm UV}^{(0)}\right|_{\sigma=0}
 & =\mathcal L_0, \quad \left.\mathcal L_{{\rm UV},[0]}^{(1)}\right|_{\sigma=0}=\dot{\mathcal L}_0\chi,
 \qquad \left.\mathcal L_{{\rm UV},[1]}^{(1)}\right|_{\sigma=0}
 =K\dot\chi+J\dot\pi,
 \qquad \left.\mathcal L_{{\rm UV},[2]}^{(1)}\right|_{\sigma=0}=0,
 \nonumber\\
 \left.\mathcal L_{{\rm UV},[0]}^{(2)}\right|_{\sigma=0}
 &=\frac12\ddot{\mathcal L}_0\chi^2,\; 
 \left.\mathcal L_{{\rm UV},[1]}^{(2)}\right|_{\sigma=0}
 =\dot K\chi\dot\chi+\dot J\chi\dot\pi, \; \left.\mathcal L_{{\rm UV},[2]}^{(2)}\right|_{\sigma=0}=\frac K2(\partial\chi)^2
  +J\partial_\mu\chi\,\partial^\mu\pi
  +\frac{q^2}{2}(\partial\pi)^2.
 \label{eq:conf:single-gauge-expansion}
\end{align}

We compare Eq.~\eqref{eq:conf:single-gauge-expansion} with
Eqs.~\eqref{eq:conf:field-zero}--\eqref{eq:conf:field-two}
restricted to $\sigma=0$. All monomials containing $\sigma$ or its
derivatives are then absent. Their coefficients in the reduced
two-field density can be assigned zero. This statement concerns the
restricted density and does not require their coefficients in an
independent three-field completion to vanish.
A choice that matches all surviving terms is
\begin{equation}
 \begin{aligned}
 c_0&=\frac12(v^2+q^2\omega^2)-\frac\lambda4q^4,
 &c_0'&=c_0''=v^2+q^2\omega^2,\\
 a_1&=a_1'=q^2\omega,
 &c_1&=q^2,
 &c_4&=-q^2,\\
 a_2&=a_2'=0,
 &g_1&=g_2=g_3=0.
 \end{aligned}
 \label{eq:conf:single-tree-wilson-functions}
\end{equation}
These equalities hold along $(\tau,\mathcal D_0^{\rm C}\tau)=(t,1)$.
The coefficients $c_2,c_3,c_5,c_6,g_4,g_5$ make no contribution to
this restricted density through two ordinary derivatives and may be
set to zero for the reduced description.

Applying Eq.~\eqref{eq:conf:background-freezing} to the matched
two-field quadratic density gives
\begin{align}
 \mathcal L_{\rm fr}^{(2)}={}&
 \frac{v^2+q^2\omega^2}{2}(\partial\chi)^2
 +q^2\omega\partial_\mu\chi\,\partial^\mu\pi
 +\frac{q^2}{2}(\partial\pi)^2 
 +2qv\omega^2\chi\dot\chi
 +2qv\omega\chi\dot\pi
 -\frac12v^2m^2\chi^2,
 \label{eq:conf:frozen-quadratic}
\end{align}
with $m^2=3\lambda q^2-\omega^2$.
Its kinetic determinant is $q^2v^2>0$. Direct variation gives the
physical characteristic equation
\begin{equation}
 (E^2-k^2)(E^2-k^2-m^2)-4\omega^2E^2=0.
 \label{eq:conf:characteristic}
\end{equation}
Writing $M^2=m^2+4\omega^2=3(\lambda q^2+\omega^2)$, the two
branches are
\begin{equation}
 E_\pm^2(k)=k^2+\frac{M^2}{2}
       \pm\frac12\sqrt{M^4+16\omega^2k^2},
 \label{eq:conf:local-modes}
\end{equation}
with small-momentum expansions, for $M^2>0$,
\begin{align}
 E_-^2(k)&=c_s^2k^2
   +\frac{(1-c_s^2)^2}{M^2}k^4+\mathcal O(k^6/M^4),
 \nonumber\\
 E_+^2(k)&=M^2+(2-c_s^2)k^2
   -\frac{(1-c_s^2)^2}{M^2}k^4+\mathcal O(k^6/M^4),
 \nonumber\\
 c_s^2&=\frac{3\lambda q^2-\omega^2}
             {3(\lambda q^2+\omega^2)}=\frac{1}{3} + \frac{2(\lambda q^2-\omega^2)}
             {3(\lambda q^2+\omega^2)} \approx \frac{1}{3},
 \label{eq:conf:sound-speed}
\end{align}
where in the last step, we have used the background equations of motion and taken the limit of $|\ddot{q}/q| \ll k^2$.
For $m^2>0$, both branches are stable in the frozen theory.
If $m^2<0$ with $M^2>0$, the lower branch is unstable for
$0<k^2<-m^2$. At $m^2=0$ with $\omega\neq0$, its leading term is
$E_-^2=k^4/(4\omega^2)$. The interpretation on an evolving solution
requires the same frequency window specified for the three-field
operator. There is no third physical branch in the theory with one complex
scalar, because the dilaton coordinate has already been removed
by an exact redundancy before matching.

\section{Application to multifield inflation}
\label{sec:inflation}

As an application, in this section we minimally couple the clock--phase EFT of Sec.~\ref{sec:model:clock-phase} to Einstein gravity and study its
inflationary observables. The motivation comes from multifield inflation. Ref.~\cite{Senatore:2010wk} constructed an EFT of multifield inflation by imposing shift symmetries on both the clock and phase fields. In our setup, we instead adopt the more general construction based on the Maurer--Cartan form and include non-derivative interactions. We will show that
these new terms, which are absent in Ref.~\cite{Senatore:2010wk}~\footnote{For the operators common to the clock--phase EFT and the multifield EFT of Ref.~\cite{Senatore:2010wk}, we find agreement after accounting for a few apparent typographical errors in Eq. (11) of Ref.~\cite{Senatore:2010wk}.}, contribute to cosmological observables including the bispectra.

Using the lowest-order covariant derivatives in Eq.~\eqref{eq:model:general-F},
we select a set of operators in the general EFT, motivated by the
hyperinflation model~\cite{Brown:2017osf}, in which the radial field
rolls while the phase field rotates. We use hyperinflation only as an
illustrative example of a possible UV model onto which the EFT can be matched.
We also discuss how an additional operator, absent in hyperinflation, can
change the cosmological observables while keeping the background and the
quadratic action fixed. This allows us to isolate the effect of the additional
interaction on the curvature bispectrum. All correlation functions in this
section are evaluated at tree level.

We consider the action
\begin{equation}
 S=\int d^4x\sqrt{-g}
 \left[-\frac{M_{\rm Pl}^2}{2}R+F(\tau,U,Y,Z)\right],
 \qquad \tau=t+\chi.
 \label{eq:gravity:action}
\end{equation}
We use the convention $R=-6(\dot H+2H^2)$ on a
spatially flat FRW background. For scalar perturbations about the homogeneous background
$\tau=t$ and $\pi=0$, we use the ADM decomposition in the
spatially flat gauge,
\begin{equation}
 \begin{aligned}
 ds^2&=\mathcal N^2dt^2-a^2(t)\delta_{ij}
 (dx^i+\mathcal N^i dt)(dx^j+\mathcal N^j dt),\\
 \mathcal N&=1+\alpha,\qquad
 \mathcal N^i=\frac{\delta^{ij}\partial_j\psi}{a^2}.
 \end{aligned}
 \label{eq:gravity:flat-gauge}
\end{equation}
Here $\mathcal N$ and $\mathcal N^i$ are the lapse and shift,
respectively, while $\alpha$ and $\psi$ parameterize their scalar
perturbations. We denote their first-order parts by $\alpha_1$ and
$\psi_1$. These variables have no independent dynamics and are
determined by the Hamiltonian and momentum constraints.

The covariant arguments in Eq.~\eqref{eq:gravity:action} are
\begin{equation}
 U=\sqrt{g^{\mu\nu}\partial_\mu\tau\partial_\nu\tau},
 \qquad
 Y=\frac{g^{\mu\nu}\partial_\mu\tau\partial_\nu\pi}{U},
 \qquad
 Z=Y^2-g^{\mu\nu}\partial_\mu\pi\partial_\nu\pi.
 \label{eq:gravity:invariants}
\end{equation}

We consider a particular family within the EFT of
Eq.~\eqref{eq:model:ordinary-density-three} in
Sec.~\ref{sec:model:clock-phase}
\begin{align}
 F&=F_0+\frac{c_1(\tau)}6(U-1)^3,
 \nonumber\\
 F_0&=\frac{K(\tau)}2U^2+J(\tau)UY
      +\frac{B(\tau)}2(Y^2-Z)-V(\tau),
 \label{eq:inflation:family}
\end{align}
which corresponds to the following relations among the Wilson coefficients:
\begin{equation}
 a_1=b_1=K,\qquad a_2=b_2=J,\qquad
 b_3=-b_4=B,\qquad c_0=\frac K2-V.
 \label{eq:inflation:matching}
\end{equation}
We impose such condition so that $F_0$ describes a $U(1)$-symmetric two-field
nonlinear sigma model with kinetic terms quadratic in first derivatives.
Keeping $c_1(\tau)$ arbitrary while setting all other independent
coefficients beyond $F_0$ to zero introduces the interaction
$c_1(\tau)(U-1)^3/6$, which modifies the cubic dynamics without changing
the background or quadratic action.

We first set $c_1=0$ and show how $F_0$ reduces to hyperinflation; we then
study the contribution of the interaction $c_1(\tau)(U-1)^3/6$ to the
bispectrum. The hyperinflation model has a hyperbolic field space, and its
Lagrangian is~\cite{Brown:2017osf}
\begin{equation}
 \mathcal L_0
 =\frac12(\partial\rho)^2
 +\frac12f(\rho)^2(\partial\theta)^2-V(\rho),
 \qquad f(\rho)=L\sinh(\rho/L),
 \label{eq:inflation:parent}
\end{equation}
in the variables $\rho=q(\tau)$ and
$\theta=\theta_0(\tau)+\pi$. Here $L$ is the curvature radius of
field space, and the internal shift symmetry is exact. Matching
gives
\begin{equation}
 K=\dot q^{\,2}+f^2\dot\theta_0^{\,2},
 \qquad J=f^2\dot\theta_0,\qquad B=f^2,
 \label{eq:inflation:parent-matching}
\end{equation}
with all functions evaluated at $\tau$ and $V(\tau)=V(q(\tau))$.
Thus $K$ is twice the background kinetic-energy density, $J$ is
the internal charge density, and $B$ normalizes the angular kinetic
term. The change of variables is locally invertible for $\dot q\ne0$,
so $F_0$ reproduces the dynamics of the original two-field model.

To study the bispectrum, we first need the curvature power spectrum. We work in the large-radius regime, $q\gg L$, at leading order in slow variation, as in Ref.~\cite{Brown:2017osf}, where the background satisfies
\begin{equation}
 \dot q\simeq-3HL,\qquad
 f\dot\theta_0\simeq HLh,\qquad
 K\simeq H^2L^2D_h,\qquad D_h\equiv9+h^2.
 \label{eq:inflation:hyper-background}
\end{equation}
Here $h\equiv\Omega/H\simeq3|J|/\sqrt{KB-J^2}$, where $\Omega$ is the rate at which the background trajectory turns in field space. In the leading-order mode equations we treat $H$ and $h$ as constants, assuming
$\epsilon_H\equiv-\dot H/H^2\ll1$ and $|\dot h|/(H|h|)\ll1$. The background
Einstein equations give $\epsilon_H\simeq L^2D_h/(2M_{\rm Pl}^2)$. Charge conservation requires $\dot J+3HJ=0$, so that $J\propto a^{-3}$, while $B\propto a^{-6}$ at this order. We retain this time dependence when expanding $F_0$; it generates interactions containing the undifferentiated
clock fluctuation $\chi$. Such interactions are allowed in the general single-field and multifield EFTs~\cite{Senatore:2010wk}: the slow evolution of $H$ does not by itself imply that the EFT coefficients are slowly varying.

After solving the linear Hamiltonian and momentum constraints for the lapse
and shift perturbations in the spatially flat gauge, we substitute their
solutions back into the action to obtain the coupled equations for the two
physical scalar modes. We impose initial conditions at
$k/a\gg\max(H,\Omega)$, where the oscillation timescale is much shorter than
both the Hubble time and the timescale of the background turn, so that the
vacuum is specified by positive-frequency Minkowski modes. We initialize two
independent solutions, normalized by the canonical commutation relations of
the quadratic theory and corresponding to the Bunch--Davies state, and evolve
both through horizon crossing until the entropy perturbation decays and the
curvature perturbation approaches a constant. The entropy mode temporarily
sources the adiabatic fluctuation and subsequently decays.

The radial perturbation is $r\equiv\delta\rho\simeq-3HL\chi$. In the
spatially flat gauge, the curvature perturbation is
$\zeta=-H(K\chi+J\pi)/K=r/(3L)-h\,\sigma_s/(3L\sqrt{D_h})$, where
$\sigma_s\equiv3\sqrt{B}\,\pi/\sqrt{D_h}$ is the canonically normalized
entropy perturbation. The second term decays after horizon exit, so at late
times $\zeta=r/(3L)=-H\chi$.  The mixing between the radial and phase modes is
fully included through the coupled evolution of $r$ and the sum over both
Bunch--Davies modes in the radial power spectrum. The curvature power
spectrum is then
\begin{equation}
 \mathcal P_\zeta(k)
 =\frac{H_k^2}{36\pi^2L^2}\,\mathcal A_r(h_k),
 \qquad
 \mathcal A_r(h_k)=\frac{2k^3P_r(k)}{H_k^2},
 \label{eq:inflation:power}
\end{equation}
where $P_r(k)$ is the late-time radial power spectrum, obtained by summing
over both normalized mode solutions. The subscript $k$ denotes evaluation at
horizon exit, $k=a_kH_k$. In the conventional normalization
$\mathcal P_\zeta=\mathcal A H_k^2/(8\pi^2\epsilon_{H,k}M_{\rm Pl}^2)$,
the amplification factor is $\mathcal A=(D_h/9)\mathcal A_r$ at this order.

For the closed-form expressions below, we take $q/L\gg1$, hold $H$ and $h$
constant during the mode evolution, and neglect $V_{,\rho\rho}$ in the
quadratic equations, as well as slow-variation and gravitational-constraint
corrections. The fast time dependence of the coefficients, $\dot J=-3HJ$ and
$\dot B=-6HB$, is retained. Both canonically normalized Bunch--Davies modes
are included, and the final time is taken in the adiabatic regime, after the
entropy mode has decayed. The analytic constant-turn mode
solutions~\cite{Huenupi:2026abj} then give
\begin{equation}
 \mathcal A_r(h_k) =\frac{9}{D_{h_k}}
 \left|
 \frac{
 \Gamma\!\left(\frac34-\frac{\nu_k}{2}\right)
 \Gamma\!\left(\frac34+\frac{\nu_k}{2}\right)}{
 \Gamma\!\left(\frac34-\frac{\nu_k}{2}+ih_k\right)
 \Gamma\!\left(\frac34+\frac{\nu_k}{2}+ih_k\right)}
 \right|^2,
 \label{eq:inflation:Ar-analytic}
\end{equation}
with $\nu_k\equiv\sqrt{9/4-2h_k^2}$ and $D_{h_k}=9+h_k^2$.
Here $\Gamma$ is the Euler gamma function, and the superhorizon entropy modes
scale as $a^{-3/2\pm\nu_k}$. The factor $9/D_{h_k}$ converts the amplification
of the canonically normalized adiabatic mode into the radial normalization of
Eq.~\eqref{eq:inflation:power}. For a slowly varying background, $H_k$ and
$h_k$ denote the values at horizon exit, which are treated as constants in
this leading-order approximation.

Since $\mathcal P_\zeta\propto H_k^2\,\mathcal A_r(h_k)$, the scalar spectral index is
\begin{equation}
 n_s-1\equiv\frac{d\ln\mathcal P_\zeta}{d\ln k}
 \simeq-2\epsilon_H+\frac{d\ln\mathcal A_r}{dh}\,\frac{\dot h}{H},
 \label{eq:inflation:ns}
\end{equation}
evaluated at horizon exit. The tensor modes are those of Einstein gravity,
$\mathcal P_t=2H_k^2/(\pi^2M_{\rm Pl}^2)$, so Eq.~\eqref{eq:inflation:power}
gives the tensor-to-scalar ratio
\begin{equation}
 r\equiv\frac{\mathcal P_t}{\mathcal P_\zeta}
 =\frac{72L^2}{M_{\rm Pl}^2\,\mathcal A_r(h_k)}
 =\frac{16\,\epsilon_H}{\mathcal A}.
 \label{eq:inflation:r}
\end{equation}
For constant $h$, Eq.~\eqref{eq:inflation:ns} reduces to
$n_s-1\simeq-2\epsilon_H=-L^2D_h/M_{\rm Pl}^2$. As an illustration, the
measured value $n_s\simeq0.965$~\cite{Planck:2018jri} then fixes
$\epsilon_H\simeq0.0175$, i.e.\ $L^2D_h/M_{\rm Pl}^2\simeq0.035$, which
relates $L$ to $h$. Since $\mathcal A=D_h\mathcal A_r/9\geq41.8$ for all $h$,
with the minimum at $h\simeq0.88$, this gives $r\lesssim7\times10^{-3}$,
below the current bound $r<0.056$~\cite{Planck:2018jri}.

We next compute the bispectrum from the cubic action of the same
two physical scalar modes.
We define
$\langle\zeta_{\mathbf k_1}\zeta_{\mathbf k_2}
\zeta_{\mathbf k_3}\rangle'=B_\zeta(k_1,k_2,k_3)$, where the
prime removes the momentum-conserving delta function, and use
\begin{equation}
 f_{\rm NL}(k_1,k_2,k_3)
 =\frac56\frac{B_\zeta(k_1,k_2,k_3)}
 {\sum_{\rm cyc}P_\zeta(k_i)P_\zeta(k_j)},
 \qquad
 P_\zeta(k)=\frac{2\pi^2}{k^3}\mathcal P_\zeta(k).
 \label{eq:inflation:fnl-definition}
\end{equation}
Here $\sum_{\rm cyc}P_\zeta(k_i)P_\zeta(k_j)=P_\zeta(k_1)P_\zeta(k_2)+P_\zeta(k_2)P_\zeta(k_3)
+P_\zeta(k_3)P_\zeta(k_1)$.

For the explicit cubic calculation we use the same approximation
as Eq.~\eqref{eq:inflation:Ar-analytic} and first study the bispectrum of $F_0^{(3)}$, which is the cubic expansion of $F_0$, and it takes the form
\begin{align}
F_0^{(3)}
 ={}&\dot J\chi\left(\dot\chi\dot\pi
       -\frac{\partial_i\chi\,\partial_i\pi}{a^2}\right)
 +\frac{\ddot J}{2}\chi^2\dot\pi
 +\frac{\dot B}{2}\chi\left(\dot\pi^2
       -\frac{(\partial_i\pi)^2}{a^2}\right)
 \nonumber\\
 ={}&-3HJ\chi\dot\chi\dot\pi
 -3HB\chi\dot\pi^2+\frac92H^2J\chi^2\dot\pi +\frac{3HJ}{a^2}\chi\,\partial_i\chi\,\partial_i\pi
 +\frac{3HB}{a^2}\chi(\partial_i\pi)^2 \,.
 \label{eq:inflation:leading-cubic}
\end{align}

Let $\chi_k^\lambda(t)$ and $\pi_k^\lambda(t)$, with $\lambda=1,2$, denote the
two normalized solutions of the quadratic theory, which is independent of
$c_1$, and let $z_k^\lambda\equiv-H\chi_k^\lambda(t_f)$ be their late-time
curvature components. The contractions between an external curvature mode
and a field at the interaction vertex are
\begin{align}
 X_i(t)&\equiv
 \langle\zeta_{\mathbf k_i}(t_f)\chi_{-\mathbf k_i}(t)\rangle'
 =\sum_{\lambda=1}^2z_{k_i}^\lambda
                   \chi_{k_i}^{\lambda *}(t),
 \nonumber\\
 Y_i(t)&\equiv
 \langle\zeta_{\mathbf k_i}(t_f)\pi_{-\mathbf k_i}(t)\rangle'
 =\sum_{\lambda=1}^2z_{k_i}^\lambda
                   \pi_{k_i}^{\lambda *}(t),
 \label{eq:inflation:external-propagators}
\end{align}
where a prime indicates that the factor
$(2\pi)^3\delta^3(\mathbf k+\mathbf k')$ has been removed and an asterisk
denotes complex conjugation. The constant-turn solutions give
\begin{align}
 z_{k_i}^{\lambda}
 &\to\frac{iH}{L\sqrt{2D_h k_i^3}}\,\mathcal C_\lambda(h)
 \qquad(t_f\to\infty),
 \label{eq:inflation:z-late}\\
 \pi_{k_i}^{\lambda}(t)
 &=-\frac{2iH\sqrt{D_h}}{3h\sqrt{2B(t)k_i^3}}\,x_i^2
 \int_0^\infty du\,g_\lambda(u)\,u(1+u)\,e^{ix_i(1+2u)},\\
 \chi_{k_i}^{\lambda}(t) &= -\frac{i}{L\sqrt{2D_h k_i^3}} \int_{0}^{\infty} du \, g_{\lambda}(u) \left[ 1 - i x_i (1 + 2u) - \frac{2}{3} x_i^2 u (1 + u) \right] e^{i x_i (1 + 2u)}.
 \label{eq:inflation:curvature-mode-explicit}
\end{align}
with
\begin{align}
 \mathcal C_\lambda(h)
 &=
 \frac{e^{\pi\varsigma_\lambda h/2}}{\sqrt{2\pi}}\,
 \Gamma\!\left(\frac12+\gamma_\lambda\right)
 \frac{
 \Gamma\!\left(\frac34-\frac{\nu}{2}\right)
 \Gamma\!\left(\frac34+\frac{\nu}{2}\right)}
 {
 \Gamma\!\left(\frac34-\frac{\nu}{2}+\gamma_\lambda\right)
 \Gamma\!\left(\frac34+\frac{\nu}{2}+\gamma_\lambda\right)
 },
 \label{eq:inflation:C-lambda}\\
 g_\lambda(u)
 &=\frac{e^{\pi\varsigma_\lambda h/2}}{\sqrt2\,\Gamma(\gamma_\lambda)}\,
 u^{\gamma_\lambda-1}(1+u)^{\nu-\gamma_\lambda-\frac32}\,
 {}_2F_1\!\left(\tfrac12-\nu,\,\tfrac12-\nu+2\gamma_\lambda;\,
 1+2\gamma_\lambda;\,\frac{u}{1+u}\right).
 \label{eq:inflation:late-mode-coefficient}
\end{align}
Here $x_i(t)\equiv k_i/(a(t)H)$, $\nu=\sqrt{\frac94-2h^2}$,
$\gamma_\lambda=i\varsigma_\lambda h$, $\varsigma_1=+1$, and $\varsigma_2=-1$;
at this order $h$ is the same constant for all three modes. The $u$ integral
is defined with $x_i\to x_i+i0^+$. ${}_2F_1(a,b;c;z)$ denotes the Gauss hypergeometric function.

At cubic order the interaction Hamiltonian is
$H_I^{(3)}=-\int d^3x\,a^3F_0^{(3)}$; this relation holds even for the
derivative vertices above. For the operator
$O(t_f)=\prod_{i=1}^3\zeta_{\mathbf k_i}(t_f)$, the connected tree-level
correlator follows from a single insertion of $H_I^{(3)}$ in the in-in
formula,
\begin{equation}
 \langle O(t_f)\rangle'_c
 =i\int_{t_i}^{t_f}dt\,
 \big\langle[H_I^{(3)}(t),O(t_f)]\big\rangle'_0,
 \label{eq:inflation:in-in-cubic}
\end{equation}
where the subscript $0$ denotes the free-theory expectation value in the
Bunch--Davies vacuum, selected by the usual $i\epsilon$ prescription as
$t_i\to-\infty$. By definition,
$\langle O(t_f)\rangle'_c=B_\zeta(k_1,k_2,k_3)$. Using the contractions in
Eq.~\eqref{eq:inflation:external-propagators}, the bispectrum for $c_1=0$,
which we denote by $B_\zeta^{(0)}$, is
\begin{align}
 B_\zeta^{(0)}(k_1,k_2,k_3)
 ={}&-2\,\operatorname{Im}
 \int_{t_i}^{t_f}dt\,a^3\sum_{\rm cyc}
 \Bigg[
 -3HJ\dot Y_i(X_j\dot X_k+\dot X_jX_k)
 -6HBX_i\dot Y_j\dot Y_k
 \nonumber\\
 &\hspace{22mm}
 +9H^2J\dot Y_iX_jX_k
 +\frac{3HJ}{a^2}k_i^2Y_iX_jX_k
 -\frac{6HB}{a^2}\mu_{jk}X_iY_jY_k
 \Bigg],
 \label{eq:inflation:baseline-bispectrum}
\end{align}
where the cyclic triples are $(i,j,k)=(1,2,3),(2,3,1),(3,1,2)$ and
$\mu_{jk}\equiv\mathbf k_j\cdot\mathbf k_k=(k_i^2-k_j^2-k_k^2)/2$. 

We now vary $c_1$ while keeping $K$, $J$, $B$, and $V$ fixed. Since $U=1$ on
the homogeneous background, $(U-1)^3$ starts at cubic order and changes
neither the background nor the quadratic action. In the spatially flat gauge,
$U-1=\dot\chi-\alpha_1$ at linear order, where $\alpha_1$ is fixed by the
linear momentum constraint, so that
\begin{equation}
 \alpha_1=\frac{K\chi+J\pi}{2M_{\rm Pl}^2H},
 \qquad
 \Delta\mathcal L^{(3)}
 =\frac{c_1(t)}6Q^3,
 \qquad Q\equiv\dot\chi-\alpha_1.
 \label{eq:inflation:cubic-deformation}
\end{equation}
Consequently, for the same initial state,
$\mathcal P_\zeta(k;c_1)=\mathcal P_\zeta(k;0)$ and
$\mathcal P_t(k;c_1)=\mathcal P_t(k;0)$ at tree level, and the scalar
spectral index and tensor-to-scalar ratio in
Eqs.~\eqref{eq:inflation:ns} and~\eqref{eq:inflation:r} are unchanged as well.
We parameterize the additional coefficient by
\begin{equation}
 c_1(\tau)=\beta H(\tau)^2L^2,
 \label{eq:inflation:beta}
\end{equation}
where $\beta$ is a constant. At the leading order used for the $c_1=0$
calculation, the vertex reduces to
$\Delta\mathcal L^{(3)}\simeq c_1\dot\chi^3/6=-\beta\dot r^3/(162HL)$.
Its contribution to the bispectrum again follows from a single in-in
insertion. Writing $\mathcal W_i(t)\equiv
\langle\zeta_{\mathbf k_i}(t_f)Q_{-\mathbf k_i}(t)\rangle'$, the linear
constraint and Eq.~\eqref{eq:inflation:external-propagators} give
\begin{equation}
 \mathcal W_i(t)
 =\dot X_i(t)-\frac{KX_i(t)+JY_i(t)}{2M_{\rm Pl}^2H},
 \label{eq:inflation:Q-propagator}
\end{equation}
and Eq.~\eqref{eq:inflation:in-in-cubic} then gives
\begin{align}
 B_\zeta&=B_\zeta^{(0)}+\beta B_{\zeta,1},
 \nonumber\\
 B_{\zeta,1}
 &=-2\,\operatorname{Im}
 \int_{t_i}^{t_f}dt\,a^3H^2L^2\,
 \mathcal W_1(t)\mathcal W_2(t)\mathcal W_3(t).
 \label{eq:inflation:general-response}
\end{align}
At the same leading order as Eq.~\eqref{eq:inflation:baseline-bispectrum},
the constraint correction in $Q$ is neglected, so $\mathcal W_i=\dot X_i$ and
\begin{equation}
 B_{\zeta,1}(k_1,k_2,k_3)
 =-2H^2L^2\,\operatorname{Im}
 \int_{t_i}^{t_f}dt\,a^3\dot X_1\dot X_2\dot X_3.
 \label{eq:inflation:leading-response}
\end{equation}
Equations~\eqref{eq:inflation:baseline-bispectrum}
and~\eqref{eq:inflation:leading-response} express the two contributions in
terms of the same two normalized mode solutions of the quadratic theory, with
the same $i\epsilon$ prescription. The factor $H^2L^2$ in the latter comes
from $c_1=\beta H^2L^2$, so $B_{\zeta,1}$ is independent of $\beta$. Since the
power spectra are unchanged, the nonlinearity parameter is linear in $\beta$,
$f_{\rm NL}=f_{\rm NL}^{(0)}+\beta\mathcal R_1$, where
$\mathcal R_1=(5/6)B_{\zeta,1}/\sum_{\rm cyc}P_\zeta(k_i)P_\zeta(k_j)$. This
relation holds at tree level, within the regime of validity of the EFT.

\begin{figure}[!thbp]
 \centering
 \includegraphics[width=0.49\linewidth]{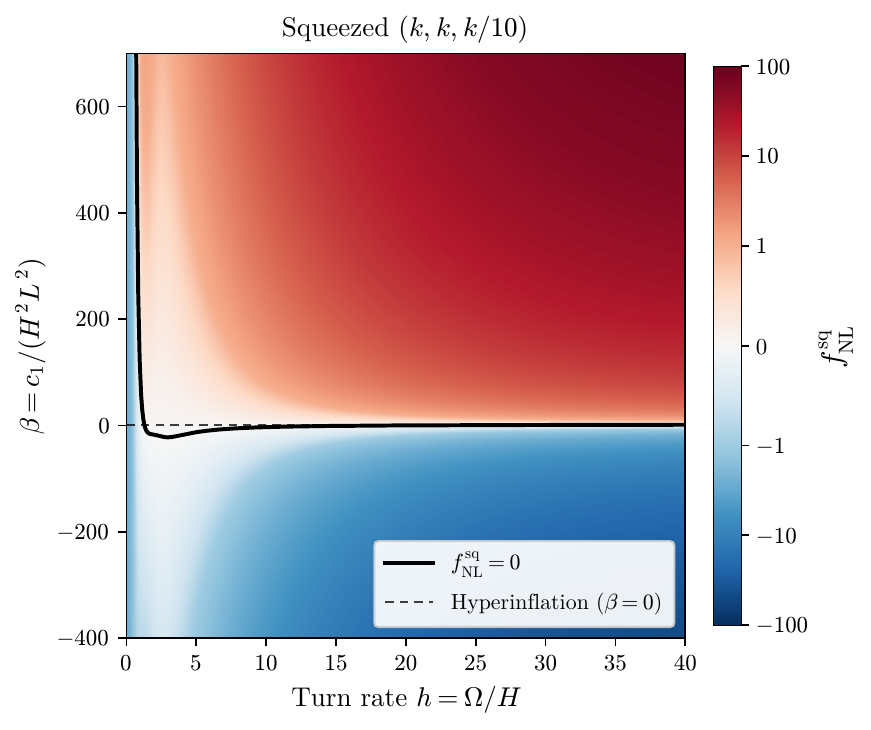}
 \hfill \includegraphics[width=0.49\linewidth]{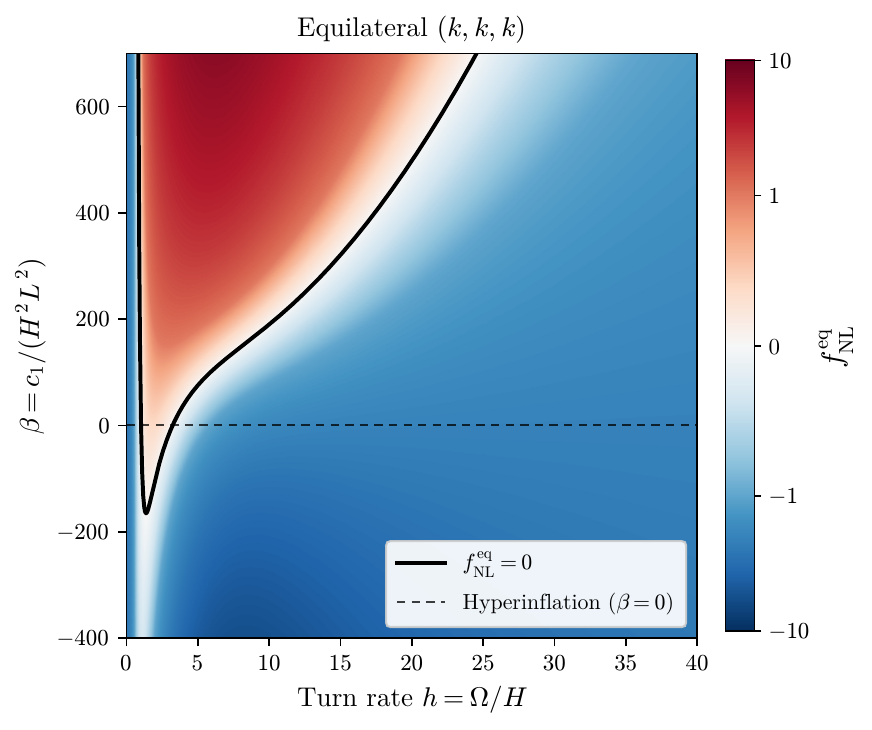}
 \caption{Nonlinearity parameter $f_{\rm NL}(h,\beta)$ in the squeezed
 configuration $(k,k,k/10)$ (left) and the equilateral configuration
 $(k,k,k)$ (right), with $h=\Omega/H$ and $\beta=c_1/(H^2L^2)$, evaluated at
 tree level in the leading constant-turn approximation described in the text. 
 The values shown are the late-time limit, $t_f\to\infty$, which is reached for $h\gtrsim0.4$; the $h=0$ edge
 denotes $h\to0^+$ taken after that limit and is not the single-field limit. The plotted range, $-400\leq\beta\leq700$, satisfies the perturbativity estimate of Eq.~\eqref{eq:inflation:beta-bound} for all $h$.
 }
 \label{fig:inflation:fnl-equilateral}
\end{figure}

Figure~\ref{fig:inflation:fnl-equilateral} shows $f_{\rm NL}$ as a function of
$h$ and $\beta$ in the squeezed configuration $(k,k,k/10)$ (left) and in the
equilateral configuration (right). The two panels have different structures.
In the squeezed configuration the hyperinflation contribution nearly vanishes,
as the single-clock consistency relation requires once the long mode is
adiabatic, so $f_{\rm NL}$ is controlled by the $c_1$ term: it follows the
sign of $\beta$, and its magnitude grows steadily with $h$, reaching about
$80$ at the upper right corner of the scan. The cancellation curve, on which
$f_{\rm NL}=0$, accordingly stays close to $\beta=0$ for $h\gtrsim2$. In the
equilateral configuration $|f_{\rm NL}|$ remains below about $6$ over the
whole scan. The hyperinflation contribution is positive only in the window
$1\lesssim h\lesssim3$ and tends to $f_{\rm NL}\simeq-2$ at large $h$, while
the response to $\beta$ peaks near $h\simeq7$ and then decreases. The
cancellation curve therefore dips to $\beta\simeq-165$ at $h\simeq1.4$,
crosses $\beta=0$ at $h\simeq3.2$, and rises until it leaves the scan at
$h\simeq25$, beyond which $f_{\rm NL}$ is negative and only weakly dependent
on $\beta$. Tuning $\beta$ to cancel the bispectrum in one configuration
therefore generally leaves it nonzero in the other. 

The left edge of the plots
requires care, because the limits $h\to0$ and $t_f\to\infty$ do not commute.
The figure takes $t_f\to\infty$ first. In that order $f_{\rm NL}\to-5/2$ in
every configuration as $h\to0^+$, because for any $h>0$ the phase fluctuation
is eventually converted into the curvature perturbation, which then becomes a
nonlinear function of the conserved charge perturbation. If instead $h\to0$ at
a fixed number $N_e$ of e-folds between horizon exit and $t_f$, the phase
decouples and $f_{\rm NL}\to0$, as in single-field inflation. The late-time
values shown are reached once the entropy mode has decayed,
$(3/2-\nu)N_e\gg1$, i.e.\ $h^2\gg3/(2N_e)$, which corresponds to
$h\gtrsim0.4$ for $N_e\simeq60$; for smaller $h$ the bispectrum depends on
$N_e$ and on how inflation ends.

The upper end of our $\beta$ scan is motivated by a perturbativity estimate
for the cubic interaction proportional to $c_1$. We require this interaction
to remain perturbative up to $E_{\max}=10\max(H,\Omega)$, with estimated loop
corrections smaller than $1\%$ of the corresponding tree-level contribution.
From $\Delta\mathcal L^{(3)}\simeq-\beta\dot r^3/(162HL)$, the dimensionless
effective coupling at energy $E$, including the symmetry factor $3!$, is
$g_{\rm eff}(E)=\beta E^2/(27HL)$. Using naive dimensional analysis, we impose
$g_{\rm eff}^2(E_{\max})/(16\pi^2)\leq0.01$, which gives
$|\beta|\lesssim10.8\pi HL/E_{\max}^2=0.108\pi L/[H\max(1,h)^2]$. Eliminating
$L/H$ with Eq.~\eqref{eq:inflation:power} and the observed scalar amplitude
$\mathcal P_\zeta\simeq2.1\times10^{-9}$ then yields
\begin{equation}
 |\beta|\lesssim
 \frac{0.018}{\max(1,h)^2}
 \sqrt{\frac{\mathcal A_r(h)}{\mathcal P_\zeta}}.
 \label{eq:inflation:beta-bound}
\end{equation}
The right-hand side attains its minimum over $h>0$, approximately $707$, at
$h\simeq3.09$.

Measurements of non-Gaussianity are sensitive to $\beta$ because the
tree-level bispectrum is linear in it: the full prediction is the $c_1=0$
bispectrum plus a term proportional to $\beta$. In unitary gauge
$U=\sqrt{g^{00}}$, so $(U-1)^3=(\delta g^{00})^3/8+\dots$, and the $c_1$ term
is the cubic operator $M_3^4(\delta g^{00})^3$ of the single-field
EFT~\cite{Cheung:2007st}, which is also contained in the multifield EFT of
Ref.~\cite{Senatore:2010wk}. There, however, the additional light
fields are in their vacuum at horizon crossing, whereas here the phase
carries a background charge density $J$, mixes with the clock at order one,
and has coefficients $J$ and $B$ that vary on a Hubble time; the same
operator therefore does not reproduce the single-field $\dot\pi^3$
bispectrum. The baseline $B_\zeta^{(0)}$, by contrast, comes entirely from
vertices with an undifferentiated $\chi$, which are absent when a shift
symmetry is imposed on the clock. A nonzero $c_1$ lies outside hyperinflation, which is a two-derivative sigma model with $F=F_0$ exactly, and must originate from higher-derivative interactions in the UV completion. Examples are a non-canonical kinetic function for the radial
field~\cite{Armendariz-Picon:1999hyi} and a Dirac–Born–Infeld (DBI) brane carrying angular momentum in a throat with a $U(1)$ isometry~\cite{Easson:2007dh,Langlois:2008qf}. Such
completions generically also shift $b_1$ away from $K$; we isolate $c_1$ as
the lowest-order deformation that leaves the background and the quadratic
action unchanged.

To compare this prediction with CMB measurements, both contributions must be
propagated through the radiation transfer functions and the angular
projection to obtain the temperature and polarization bispectra, and then
projected onto the observational templates with the normalization and
covariance weighting of the data analysis. These operations preserve the
linear dependence on $\beta$, so each template amplitude responds linearly to
it, and comparing the predicted amplitudes with the measurements would
constrain $\beta$ and, for the chosen background, the ratio $c_1/K$. As an
observational benchmark, the Planck PR4 temperature and polarization analysis
gives $f_{\rm NL}^{\rm local}=-0.1\pm5.0$ and  $f_{\rm NL}^{\rm equil}=6\pm46$ ($1\sigma$, with each primordial template
fitted independently)~\cite{Planck:2019kim,Jung:2025nss}, all consistent with zero.

\section{Discussion and conclusions}
\label{conclusions}
In this work, we used the coset construction to derive the clock--phase
EFT for fluctuations about a rolling and rotating complex scalar with
a general $U(1)$-invariant potential. For $q>0$ and $\dot q\ne0$, the
radial amplitude serves as a local clock. Since an internal rotation
leaves this amplitude invariant, the background breaks time translations
and the internal $U(1)$ symmetry independently in flat spacetime. We
recover the superfluid EFT for a timelike phase gradient when all
dependence on $\tau=t+\chi$ and its derivatives cancels at fixed phase
and metric. When the action is independent of $\pi$ and its derivatives,
coupling the clock to Einstein gravity on an inflating FRW background
gives the EFT of single-field inflation.

We matched the EFT at tree level to a canonical complex scalar and
derived the local dispersion relations of the two coupled modes. In
the stable regime $V''(q)>\omega^2$, with $\omega=\dot\theta_0$, we
found one gapless branch and one gapped branch at leading adiabatic
order. The gapless description requires a momentum range in which
$|\ddot q/q|\ll k^2$, the background coefficients vary slowly on
the time scale $(c_s k)^{-1}$, and the $k^2$ term in $E_-^2$
dominates the $k^4$ correction.

In the classically conformal theory with a quartic potential, the
inverse Higgs constraints leave a dilaton coordinate in addition to
the clock and phase. For a single complex scalar, this coordinate is
redundant because a local clock shift and a phase rotation can
reproduce the effect of a dilatation on the background. If we add a
real scalar with background value $p(t)$, the dilaton describes a
third independent fluctuation when the ratio $p/q$ varies with time,
i.e., $p\dot q-q\dot p\ne0$.

We then coupled the EFT to Einstein gravity and recovered
hyperinflation for a particular choice of Wilson coefficients. For
$q\gg L$, the field rolls inward by approximately $3L$ per e-fold
while its tangential speed $f(q)|\dot\theta_0|$ remains nearly
constant. The phase kinetic coefficient $B=f^2(q)$ scales as $a^{-6}$
at leading order, while the clock--phase mixing coefficient
$J=f^2(q)\dot\theta_0$ scales as $a^{-3}$ by charge conservation.
Expanding $B(t+\chi)$ and $J(t+\chi)$ generates cubic interactions
containing an undifferentiated $\chi$. These interactions contribute
to the curvature bispectrum at leading order even when the Hubble
rate varies slowly.

We also studied an independent cubic interaction with coefficient
$c_1=\beta H^2L^2$, which vanishes in hyperinflation. Varying $\beta$
changes the shape of the curvature bispectrum while keeping the
background and the tree-level power spectrum fixed. In particular,
the value of $\beta$ that cancels the equilateral bispectrum generally
differs from the one that cancels the bispectrum in the squeezed
configuration $(k,k,k/10)$.

Another application of our EFT would be to study isocurvature
perturbations when the complex scalar acts as a spectator during
inflation. On slices of uniform inflaton density, $\chi$ describes
a local time shift along the spectator trajectory, so the phase
fluctuation is $\delta\theta=\dot\theta_0\chi+\pi$ at linear order.
For a rotating PQ field, one could follow the fluctuations in the
phase and PQ charge density until the axion potential becomes
important and determine how both affect the final axion abundance.
For an Affleck--Dine condensate, the calculation would include the
explicit $U(1)$-breaking interaction that generates baryon number.
Once the yield $Y_i=n_i/s$ is conserved, the isocurvature
perturbation is $S_{i\gamma}=\delta\ln Y_i$, where $i$ denotes
axions or baryons and $s$ is the radiation entropy density.
In both cases, it would be interesting to determine when
clock--phase mixing appreciably changes the isocurvature spectrum
inferred from phase fluctuations alone.

\section*{Acknowledgment}
The work of YB and ZS is supported by the U.S. Department of Energy under the contract DE-SC0017647. The work of JB is supported by the U.S. National Science Foundation under Award No. 2413017. The authors used ChatGPT (OpenAI) and Claude Fable (Anthropic) for theoretical discussions, calculation checks, and manuscript preparation. They independently verified the scientific content and take full responsibility for the work.

%----------------------------------------------------------------
% References
%----------------------------------------------------------------
\setlength{\bibsep}{3pt}
\bibliographystyle{JHEP}
\bibliography{references}

\end{document}